\documentclass[12pt,a4paper]{article}

\usepackage[british]{babel}

\usepackage[a4paper,top=2cm,bottom=2cm,left=2.5cm,right=2.5cm,marginparwidth=1.75cm]{geometry}

\usepackage[numbers]{natbib}
\usepackage{multirow}
\usepackage{amsmath}
\usepackage{graphicx}
\usepackage[colorlinks=true, allcolors=blue]{hyperref}
\usepackage{hyperref}
\usepackage{multirow}
\usepackage[title]{appendix}
\usepackage{mathrsfs}
\usepackage{amsfonts}
\usepackage{booktabs} 
\usepackage{caption}  
\usepackage{threeparttable} 
\usepackage{algorithm}
\usepackage{algorithmicx}
\usepackage{algpseudocode}
\usepackage{listings}
\usepackage{enumitem}
\usepackage{chngcntr}
\usepackage{booktabs}
\usepackage{lipsum}
\usepackage{subcaption}
\usepackage{authblk}
\usepackage[T1]{fontenc}    
\usepackage{csquotes}       
\usepackage{diagbox}
\usepackage{subcaption}
\usepackage{graphicx}
\usepackage{float}
\usepackage{caption}
\usepackage{subcaption}
\usepackage{tikz}
\usepackage{amsmath}
\usepackage{color}
\usepackage{gensymb}

\usepackage[symbol]{footmisc}

\usepackage{setspace}
\usepackage{titlesec}
\titleformat{\section} 
  {\normalfont\Large\bfseries}{\thesection.}{1em}{}
  
\usepackage{lineno} 

\rightlinenumbers 

\usepackage{caption} 


\title{Sparse-sensing higher-order dynamic mode decomposition: matrix and tensor low-cost formulations for fluid and urban flows}

\author[1,*]{Arindam Sengupta}
\author[1]{Jose Miguel Perez}
\author[1,*]{Soledad Le Clainche}

\affil[1]{\small ETSI Aeronáutica y del Espacio, Universidad Politécnica de Madrid, Plaza Cardenal Cisneros, 3, Madrid, 28040, Spain}
\affil[*]{Corresponding authors: \texttt{a.sengupta@upm.es} (Arindam Sengupta), \texttt{soledad.leclainche@upm.es} (Soledad Le Clainche) \\

Co-authors:
\texttt{josemiguel.perez@upm.es}}

\date{}

\begin{document}
\maketitle

\begin{abstract}
Higher-order dynamic mode decomposition (HODMD) is a commonly used method for identifying the coherent structures and temporal dynamics of complex flows. However, it starts from a decomposition of the full data set, which becomes expensive as the grid resolution and the number of variables grow. This work introduces low-cost HODMD, a sparse-sensing framework that computes the decomposition from a small set of sensor points and then recovers the full-resolution modes by projection. Two versions are presented: a matrix-based version (lcHODMD), built on low-cost singular value decomposition (lcSVD), and a tensor-based version (lc-mdHODMD), built on low-cost higher-order singular value decomposition (lcHOSVD). To the authors' knowledge, this is the first time sparse sensing has been combined with HODMD. The bases obtained from the sensors are carried, and the DMD modes are then lifted back to the full domain by a single projection, so the spatial bases are never computed from the full field. The framework is tested on two flows of different nature, a laminar three-dimensional cylinder wake and a turbulent flow through a two-building street. The sensors cover about 6\% of the grid points in the cylinder case and 4\% in the two-building case, with compression ratios of $17\times$ and $25\times$, respectively. Both versions recover the leading modes and velocity fields of their full-data counterparts. lcHODMD runs about $21\times$ faster than HODMD for the cylinder and $27\times$ faster for the two buildings, whereas lc-mdHODMD gains only 1.5--1.7$\times$ over mdHODMD. However, the tensor version reduces each spatial direction independently, so it can handle directions with different noise levels or numbers of sensors, as in real monitoring networks.
\end{abstract}



\section{Introduction}
\label{sec:intro}

Reduced-order models (ROMs) have long been used to study complex fluid flows, capturing the essential behavior of a system with a small number of degrees of freedom while maintaining a high level of accuracy \cite{ref_rowley2004,ref_holmes1996}. They have been applied across aerospace, energy, environmental, and civil engineering, wherever the full dynamics are too large or too costly to handle directly \cite{ref_brunton2020}. The idea behind ROMs is to keep the flow structures that carry most of the physics, and discard the rest. This allows a compact model to stand in for its much heavier counterpart. The need for such models comes from the expense of resolving complex and natural fluid flows in the first place. Numerical simulations are one of the most preferred options, but they are expensive to run and produce very large datasets that are hard to store, move, and analyze \cite{ref_vinuesa2022}. The problem is sharpest for high-fidelity methods such as direct numerical simulation and large-eddy simulation, whose computational requirements climb steeply with increasing complexity \cite{ref_choi2012}. Urban flows make this worse still, since a single district can span length scales from a few meters at the street to hundreds of meters across the domain, and the resulting fields are three-dimensional, multi-variable, and time-resolved \cite{ref_blocken2015}. As data size and simulation scale keep growing, this cost turns into a practical problem. One common answer is high-performance computing, where large clusters and parallelization absorb the load of massive simulations. This helps, but the hardware is expensive, and the computational demand makes it a poor fit for real-time use and for routine large-scale industrial work. Dimensionality reduction is the more scalable route, replacing the full dataset at a fraction of the cost. 

Among the various ROM techniques, proper orthogonal decomposition (POD) and dynamic mode decomposition (DMD) are the most widely used in fluid dynamics. POD \cite{ref_lumley1967} is computed through the singular value decomposition (SVD) \cite{ref_golub1971,ref_sirovich1987}, which splits the data into a set of orthogonal spatial modes ranked by the energy they carry. A small number of these modes normally holds most of the energy of the flow, so POD is well suited to isolating the largest and most energetic structures and to building compact bases for reduced-order models \cite{ref_berkooz1993,ref_rowley2017}. Rather than ranking modes by energy, DMD~\cite{ref_schmid2010} associates each mode with a single frequency and growth rate~\cite{ref_tu2014}, which makes it well suited to identifying the coherent structures in unsteady flows. The method rests on a linear, Koopman-based description of the map between consecutive snapshots \cite{ref_rowley2009}. In the urban setting, both decompositions have already been used to pull the dominant wind patterns out of large-eddy simulations and to build fast reduced-order models of city airflow \cite{ref_liu2023,ref_xiao2019}. 

However, DMD may fail to accurately identify the relevant frequencies, particularly in the presence of noise or when the flow exhibits low spatial complexity but contains a large number of active frequencies. Higher-order dynamic mode decomposition (HODMD) removes this limitation by applying DMD to a set of time-lagged snapshots, which can be read as sliding-window DMD \cite{ref_vega2020, ref_leclainche2017hodmd}. Since its introduction the method has been applied across a wide span of problems, from transient wakes and flow-pattern extrapolation \cite{ref_leclainche2017pof}, noisy experimental jet data \cite{ref_leclainche2017jet}, reacting and combustion flows\cite{ref_corrochano2023}, urban flows around buildings \cite{ref_lazpita2022}, and even cardiac imaging \cite{ref_groun2022}. However, both HODMD and its multidimensional version, mdHODMD, start from a decomposition of the full dataset. For three-dimensional urban fields, this step involves tensor unfoldings whose size grows rapidly with the grid resolution and the number of variables \cite{ref_sengupta2026}. On the high-resolution CFD databases now common in urban studies, a single unfolding can already be too large to handle on modest hardware, which limits how often these methods can be used in practice.

Deep learning offers another route for flow reconstruction, repair, and prediction \cite{ref_fukami2021,ref_erichson2020,ref_vinuesa2022}. These models are powerful, but training them on large industrial or urban datasets is slow and memory-hungry, which again points to the need for cheaper alternatives. A way around this is to work from sparse measurements rather than the full field. These low-cost ROMs operate on a small fraction of the domain rather than the full field and are even faster than their traditional counterparts. In low-cost SVD (lcSVD) \cite{ref_hetherington2025}, the decomposition is applied to a reduced snapshot matrix built from a small set of sampled points, and the full-resolution modes and temporal coefficients are then recovered by projection. The sampled points can be placed at random, on an equidistant grid, or through optimal sensor-placement strategies \cite{ref_manohar2018,ref_desilva2021}. The low-cost route has also been carried into data assimilation. Pillai et al.~\cite{ref_pillai2025} used lcSVD to merge heterogeneous numerical and experimental combustion data, with speed-ups of up to about $10\times$ over the standard SVD, and errors below 1\% in the main species. Jeanney et al.~\cite{ref_jeanney2025} coupled reduced-resolution computations with an ensemble Kalman filter, and obtained a speed-up of $13.7\times$ and a 90.9\% reduction in memory use. Building on lcSVD, Sengupta et al.\ \cite{ref_sengupta2026} recently introduced the low-cost High-Order SVD (lcHOSVD), to join sparse sensing with HOSVD for field reconstruction. It keeps the tensor structure of the data and rebuilds three-dimensional velocity and pollutant fields from only 1-4\% of the grid points. Other sparse-sensing ideas have also grown quickly in the urban-flow setting. For example, hierarchical learning pipelines are used to rebuild wind fields from scattered sensor networks \cite{ref_nav2026}, and diffusion models have been paired with explainable sensor selection to reconstruct turbulent city flows \cite{ref_vishwasrao2025}.

In this work, low-cost higher-order dynamic mode decomposition (lcHODMD) is introduced. Based on the sparse-sensing idea behind lcSVD \cite{ref_hetherington2025} and lcHOSVD \cite{ref_sengupta2026}, the method computes the decomposition from a small set of sampled points and then recovers the full-resolution result by projection onto the original domain. Two forms are considered: a matrix form and a tensor form. In the matrix form, the sparse snapshot matrix feeds lcSVD, and in the tensor form, the sampled tensor feeds lcHOSVD. In both cases, the DMD modes are reconstructed from only a small fraction of the domain. This leads to reduced cost compared to conventional HODMD and mdHODMD while capturing the flow dynamics. To the authors' knowledge, this is the first method to join sparse sensing with HODMD. A direct comparison between the matrix- and tensor-based forms is carried out to show where each one is preferable. The framework is tested on two cases of increasing complexity, spanning laminar to turbulent flows. 

The rest of this article is organized as follows: Section~\ref{sec:methodology} describes the lcHODMD methodology and algorithm. Section~\ref{sec:datasets} details the datasets used for validation. Section~\ref{sec:results} presents the results, and Section~\ref{sec:conclusions} provides the main conclusions.

\section{Methodology}
\label{sec:methodology}

\begin{figure}[h!]
  \centering
  \includegraphics[width=0.9\linewidth]{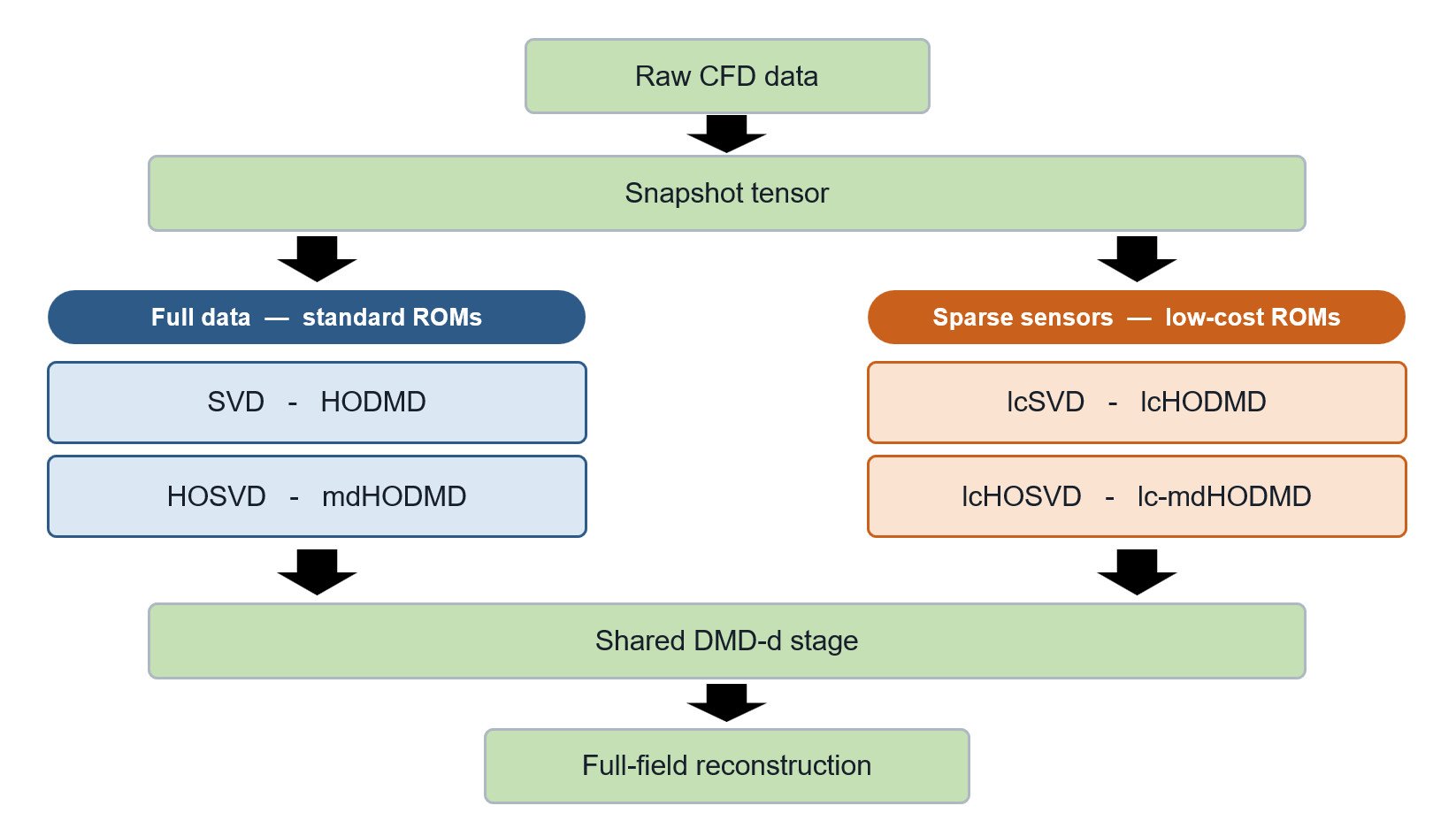}
  \caption{ Methodology pipeline. For full data (blue: SVD for HODMD, HOSVD for mdHODMD) or from sparse sensors (orange: lcSVD for lcHODMD, lcHOSVD for lc-mdHODMD).}
  \label{fig:pipeline}
\end{figure}

This section presents the four decomposition methods compared in this work and describes how each one is constructed. All four methods follow the same general pipeline, where the flow is represented as a sequence of snapshots, the dimensionality of the data is reduced, and the dynamics are subsequently extracted. The four methods differ mainly in how they reduce the data before HODMD is applied. Standard HODMD uses the SVD, and its multidimensional version, mdHODMD, uses HOSVD instead. The difference lies in how the data are handled: SVD flattens the field into a matrix, while HOSVD keeps its tensor structure. The two low-cost methods replace these full decompositions with lcSVD and lcHOSVD. These work on a small set of sensor points and recover the full-resolution result by projection. The velocity components are normalized before the decomposition. Figure~\ref{fig:pipeline} shows the complete pipeline. In this study, the snapshots have been reduced from both the full data (blue) and from sparse sensors (orange). In each branch, two options are available: a matrix decomposition, in which the snapshots are decomposed with HODMD and its low-cost version lcHODMD, and a tensor decomposition, in which the snapshots are reduced with mdHODMD and lc-mdHODMD. The choice depends on the database and on whether its spatial directions need to be treated separately. The reduced matrix is then passed to the shared DMD-$d$ stage for full-field reconstruction. All four methods have been studied on both databases.

\subsection{Dynamic mode decomposition (DMD)}

The data are arranged as a snapshot matrix following the classical approach,
\begin{equation}
  \mathbf{X} = \mathbf{V}_1^{K} =
  [\mathbf{v}_1,\mathbf{v}_2,\dots,\mathbf{v}_k,\dots,\mathbf{v}_K],
  \label{eq:snapshot}
\end{equation}
where $\mathbf{v}_k \in \mathbb{R}^{J}$ is the flow field at time $t_k$, $J$ is the number of degrees of freedom, that is, the number of variables times the number of grid points, and $K$ is the number of snapshots. The variables in each snapshot can be any measured or simulated quantity, such as velocity, pollutant concentration, or meteorological fields like temperature and pressure. For the databases used in this work, each snapshot contains the streamwise, normal, and spanwise components of the velocity. The notation $\mathbf{V}_a^{b}$ denotes the block of snapshots from $\mathbf{v}_a$ to $\mathbf{v}_b$. DMD \cite{ref_schmid2010} writes this sequence as a sum of modes, each carrying a single frequency and growth rate as,
\begin{equation}
  \mathbf{v}(\mathbf{x},t_k) \simeq
  \sum_{m=1}^{M} a_m\, \mathbf{u}_m(\mathbf{x})\,
  e^{(\delta_m + i\omega_m)\,t_k}, \qquad k = 1,\dots,K,
  \label{eq:dmd_expansion}
\end{equation}
where $\mathbf{u}_m$ are the DMD modes, $a_m$ their amplitudes, $\omega_m$ the frequencies, $\delta_m$ the growth rates and $M$ the number of retained modes. The method rests on a linear (Koopman) relation between consecutive snapshots,
\begin{equation}
  \mathbf{V}_2^{K} \simeq \mathbf{R}\, \mathbf{V}_1^{K-1},
  \label{eq:koopman}
\end{equation}
where $\mathbf{R}$ is the Koopman matrix. Its eigenvalues give the frequencies and growth rates, and the DMD modes are obtained by projecting the data onto its eigenvectors.

\subsection{Higher-order dynamic mode decomposition (HODMD)}

HODMD~\cite{ref_leclainche2017hodmd} relates $d$ time-lagged snapshots through a high-order Koopman assumption. The time-lagged snapshots add temporal information to the decomposition, which makes the method more robust to noise and able to identify flows with many active frequencies but a low spatial complexity~\cite{ref_vega2020, ref_leclainche2017hodmd}.
\begin{equation}
  \mathbf{V}_{d+1}^{K} \simeq
  \mathbf{R}_1 \mathbf{V}_1^{K-d} +
  \mathbf{R}_2 \mathbf{V}_2^{K-(d-1)} + \dots +
  \mathbf{R}_d \mathbf{V}_d^{K-1},
  \label{eq:hodmd_koopman}
\end{equation}
where $d$ is the number of time delays and $\mathbf{R}_1,\dots,\mathbf{R}_d$ are the associated Koopman matrices. The algorithm runs in a couple of steps. In the first, the dimensionality of the data is reduced by a truncated SVD of the snapshot matrix,
\begin{equation}
  \mathbf{V}_1^{K} \simeq \mathbf{W}\,\boldsymbol{\Sigma}\,\mathbf{T}^{\top}
  \equiv \mathbf{W}\,\hat{\mathbf{T}}_1^{K},
  \qquad
  \hat{\mathbf{T}}_1^{K} = \boldsymbol{\Sigma}\,\mathbf{T}^{\top},
  \label{eq:hodmd_svd}
\end{equation}
where $\mathbf{W} \in \mathbb{R}^{J \times N}$ holds the spatial modes, $\boldsymbol{\Sigma}$ is the diagonal matrix of singular values $\sigma_1 \geq \sigma_2 \geq \dots \geq \sigma_N$, with $N$ the number of retained SVD modes (singular values),$\mathbf{T}$ holds the temporal modes, and $\hat{\mathbf{T}}_1^{K} \in\mathbb{R}^{N \times K}$ is the reduced temporal matrix. The number of retained modes $N$, the spatial complexity, is set from the singular values through the tolerance $\varepsilon_1$ or through the decay. In the second step, the high-order Koopman assumption (Eq.~\eqref{eq:hodmd_koopman}) is applied to the reduced snapshots,
\begin{equation}
  {\hat{\mathbf{T}}_{d+1}^{K} \simeq
  \tilde{\mathbf{R}}_1 \hat{\mathbf{T}}_1^{K-d} + \dots +
  \tilde{\mathbf{R}}_d \hat{\mathbf{T}}_d^{K-1}},
  \label{eq:hodmd_dmdd}
\end{equation}
where $\hat{\mathbf{T}}_a^{b}$ denotes the block of columns $a$ to $b$ of the reduced temporal matrix $\hat{\mathbf{T}}_1^{K}$ defined in Eq.~\eqref{eq:hodmd_svd}. The operators $\tilde{\mathbf{R}}_1,\dots,\tilde{\mathbf{R}}_d \in \mathbb{R}^{N \times N}$ act on the reduced coordinates and are not the same matrices as $\mathbf{R}_1,\dots,\mathbf{R}_d \in \mathbb{R}^{J \times J}$ of Eq.~\eqref{eq:hodmd_koopman}, which act on the full space. The two sets are related through the spatial basis, so they share the same eigenvalues, and therefore the same frequencies and growth rates. The full-order modes are recovered as $\mathbf{u}_m = \mathbf{W}\hat{\mathbf{u}}_m$ from the eigenvectors $\hat{\mathbf{u}}_m$ of the reduced problem. This is what makes it possible to work entirely in the reduced coordinates. Then the resulting expansion (Eq.~\eqref{eq:dmd_expansion}) is truncated by retaining the $M$ modes with the largest amplitudes, such that

\begin{equation}
  a_{M+1} / a_1 < \varepsilon_2,
  \label{eq:amp_trunc}
\end{equation}
where the modes are sorted in decreasing order of amplitude, $a_1$ is the largest amplitude and $\varepsilon_2$ the amplitude tolerance. $M$ is the number of DMD modes retained after this truncation.
This second stage, applied to the reduced temporal matrix $\hat{\mathbf{T}}$, is referred to as the DMD-$d$ stage and is common to all four methods below. For $d = 1$, Eq.~\eqref{eq:hodmd_dmdd} reduces to standard DMD, Eq.~\eqref{eq:koopman}.

\subsection{Multi-dimensional HODMD (mdHODMD)}

Flattening the field into the snapshot matrix (Eq.~\eqref{eq:snapshot}) folds all spatial directions and variables into a single index. No information is lost in doing so, since the original arrangement can be recovered by reshaping. What is lost is the explicit multi-way structure during the decomposition. The SVD sees one long column and cannot treat the directions separately. Multi-dimensional HODMD (mdHODMD) retains that structure by replacing the SVD reduction (Eq.~\eqref{eq:hodmd_svd}) with the high-order SVD (HOSVD) \cite{ref_delathauwer2000,ref_modelflows}, while every other step, Eqs.~\eqref{eq:hodmd_koopman}, \eqref{eq:hodmd_dmdd} and \eqref{eq:amp_trunc}, stays exactly as above. The snapshots are stored in the fifth-order tensor $\mathcal{V} \in \mathbb{R}^{N_{\mathrm{var}} \times N_x \times N_y \times N_z \times K}$, whose indices $i$, $j_2$, $j_3$, $j_4$ and $k$ run over the variable, the streamwise ($x$), normal ($y$) and spanwise ($z$) directions, and time. HOSVD decomposes this tensor into a core tensor multiplied by one orthonormal factor matrix per mode,
\begin{equation}
  \mathcal{V}_{i\,j_2 j_3 j_4\,k} \simeq
  \sum_{p_1=1}^{P_1}\sum_{p_2=1}^{P_2}\sum_{p_3=1}^{P_3}
  \sum_{p_4=1}^{P_4}\sum_{n=1}^{N}
  \mathcal{G}_{p_1 p_2 p_3 p_4 n}\,
  U^{(\mathrm{var})}_{i p_1}\,
  U^{(1)}_{j_2 p_2}\,
  U^{(2)}_{j_3 p_3}\,
  U^{(3)}_{j_4 p_4}\,
  T_{k n},
  \label{eq:hosvd}
\end{equation}
where $G_{p_1p_2p_3p_4n}$ are the elements of the core tensor; $U^{(\mathrm{var})}_{ip_1}$, $U^{(1)}_{j_2p_2}$, $U^{(2)}_{j_3p_3}$ and $U^{(3)}_{j_4p_4}$ are the elements of the factor matrices along the variable and the three spatial directions. $T_{kn}$ holds the elements of the temporal factor matrix, which holds the temporal modes, and $P_1$, $P_2$, $P_3$, $P_4$ and $N$ are the ranks retained along each mode. The temporal rank $N$ plays the same role as the number of SVD modes $N$ in Eq.~(5). It is the number of temporal modes passed to the DMD-$d$ stage. The temporal factor matrix, with elements $T_{kn}$, and the singular values of the temporal unfolding give the reduced temporal matrix $\hat{\mathbf{T}}$, which enters the DMD-$d$ stage. The core tensor and the variable and spatial factor matrices are gathered into a single spatial basis used at reconstruction. Because each direction is truncated on its own, the ranks along the variable and the $x$, $y$, $z$ directions can be chosen independently. This is the practical gain of keeping the tensor form. Each direction is reduced mode-wise, with its own truncation rank set by how much structure that direction actually carries, so a direction with little variation can be truncated more strongly without affecting the others. The result is stored as a small core tensor plus one factor matrix per mode, which is far more compact than a single set of full-length spatial modes, and it lowers both the memory needed to hold the reduced model and the cost of the operations that follow.

\subsection{Low-cost HODMD (lcHODMD)}

The low-cost forms cut the cost by working from a small subset of the domain rather than the full field. In lcHODMD, the SVD (Eq.~\eqref{eq:hodmd_svd}) is replaced by low-cost SVD (lcSVD) \cite{ref_hetherington2025}. A reduced snapshot matrix is built by sampling $\bar{J} \ll J$ rows of the snapshot matrix, obtained from a uniform grid of sensor positions along each spatial direction, taken at every variable and at all $K$ snapshots,
\begin{equation}
  \bar{\mathbf{V}}_1^{K} \in \mathbb{R}^{\bar{J}\times K},
  \label{eq:lcsvd_reduced}
\end{equation}
and decomposed as
\begin{equation}
  \bar{\mathbf{V}}_1^{K} \approx
  \bar{\mathbf{U}}\,\bar{\boldsymbol{\Sigma}}\,\bar{\mathbf{T}}^{\top},
  \qquad
  \bar{\sigma}_{\bar{N}+1}/\bar{\sigma}_1 \leq \varepsilon_1,
  \label{eq:lcsvd}
\end{equation}
where $\bar{\mathbf{U}} \in \mathbb{R}^{\bar{J} \times \bar{N}}$ holds the spatial modes at the sensor positions, $\bar{\boldsymbol{\Sigma}}$ the diagonal matrix of the sensor singular values $\bar{\sigma}_1 \geq \bar{\sigma}_2 \geq \dots \geq \bar{\sigma}_{\bar{N}}$, $\bar{\mathbf{T}} \in \mathbb{R}^{K\times\bar{N}}$ the temporal modes, and $\bar{N}$ the number of retained SVD modes, fixed by the tolerance $\varepsilon_1$ or decay of Eq.~\eqref{eq:hodmd_svd}. Instead of using the tolerance, a fixed number of modes can also be used, depending on the case under study. Both reduced bases are re-conditioned by a QR factorization. The spatial modes are recovered at full resolution by projecting the complete snapshot matrix onto the reduced temporal basis,
\begin{equation}
  \mathbf{U}^{\mathrm{rec}} =
  \mathbf{V}_1^{K}\,\bar{\mathbf{T}}\,\bar{\boldsymbol{\Sigma}}^{-1}
  \in \mathbb{R}^{J \times \bar{N}},
  \label{eq:lcsvd_urec}
\end{equation}
and the reduced temporal matrix passed to the DMD-$d$ stage is
\begin{equation}
  \hat{\mathbf{T}} =
  \bar{\boldsymbol{\Sigma}}\,\bar{\mathbf{T}}^{\top}
  \in \mathbb{R}^{\bar{N}\times K}.
  \label{eq:lcsvd_hatT}
\end{equation}
The matrix $\mathbf{U}^{\mathrm{rec}}$ serves as the full-resolution spatial basis for reconstruction, and the DMD-$d$ stage proceeds exactly as in Eqs.~\eqref{eq:hodmd_koopman} to \eqref{eq:amp_trunc}. Only the $\bar{J}$ sensor rows are needed to compute the decomposition; the full matrix enters once, in the single projection of Eq.~\eqref{eq:lcsvd_urec}.

The coupling to lcSVD \cite{ref_hetherington2025} is simple, and the DMD-$d$ stage itself is unchanged. The reduced temporal matrix (Eq.~\eqref{eq:lcsvd_hatT}) is built from the singular values and right singular vectors of the sensed matrix $\bar{\mathbf{V}}_1^{K}$, not of the full one. The time-delayed Koopman problem is therefore solved in a temporal subspace estimated from the sensors alone. The eigenvalues it returns, with them the frequencies, growth rates and amplitudes, are those of that sensed subspace. The full-resolution modes are then obtained by lifting, $\mathbf{u}_m = \mathbf{U}^{\mathrm{rec}}\hat{\mathbf{u}}_m$, and no decomposition of the full field is performed at any stage. The full matrix enters once, in the projection (Eq.~\eqref{eq:lcsvd_urec}). 

\subsection{Low-cost multi-dimensional HODMD (lc-mdHODMD)}
\label{sec:lcmdhodmd}

The tensor counterpart, lc-mdHODMD, applies the same sparse-sensing idea to mdHODMD by replacing the HOSVD (Eq.~\eqref{eq:hosvd}) with low-cost HOSVD (lcHOSVD) \cite{ref_sengupta2026}. Sensor locations are selected independently along each spatial axis on a uniform grid, with index sets
\begin{equation}
  I_\alpha \subset \{1,\dots,N_\alpha\}, \quad
  |I_\alpha| = \bar{N}_\alpha, \quad
  \alpha \in \{x,y,z\},
  \label{eq:lchosvd_index}
\end{equation}
where $N_\alpha$ is the number of grid points along direction $\alpha$ and $\bar{N}_\alpha$ the number of sensors on that axis. For each spatial mode the sensor-restricted unfolding $\bar{\mathbf{V}}_{(\alpha)} \in \mathbb{R}^{\bar{N}_\alpha\times (J K / N_\alpha)}$, formed from the rows of the mode-$\alpha$ unfolding $\mathbf{V}_{(\alpha)}$ at the indices $I_\alpha$, is decomposed by SVD,
\begin{equation}
  \bar{\mathbf{V}}_{(\alpha)} \approx
  \bar{\mathbf{U}}_\alpha\,\bar{\boldsymbol{\Sigma}}_\alpha\,
  \bar{\mathbf{T}}_\alpha^{\top},
  \label{eq:lchosvd_svd}
\end{equation}
where $\bar{\mathbf{U}}_\alpha$, $\bar{\boldsymbol{\Sigma}}_\alpha$ and $\bar{\mathbf{T}}_\alpha$ are the left singular vectors, the singular values and the right singular vectors of the sensed unfolding. The number of modes $P_\alpha$ kept along each spatial direction is chosen directly instead of being set by a tolerance, and it cannot exceed the numerical rank of $\bar{\mathbf{V}}_{(\alpha)}$. Each direction also needs at least as many sensors as modes, $\bar{N}_\alpha \geq P_\alpha$, so that the sensed rows are enough to describe the modes that are kept. The full-resolution factor matrix is then lifted by projecting the full unfolding $\mathbf{V}_{(\alpha)}$ onto the reduced right singular basis,
\begin{equation}
  \mathbf{U}^{\mathrm{rec}}_\alpha =
  \mathbf{V}_{(\alpha)}\,\bar{\mathbf{T}}_\alpha\,
  \big(\bar{\boldsymbol{\Sigma}}_\alpha\big)^{-1}
  \in \mathbb{R}^{N_\alpha \times P_\alpha},
  \label{eq:lchosvd_lift}
\end{equation}
and orthonormalized by a QR factorization, since the core projection that follows assumes orthonormal factors. The variable and temporal factor matrices, $\mathbf{U}_{\mathrm{var}}$ and $\mathbf{U}_t$, are computed from the SVD of the full unfoldings. The temporal rank $N$ is the only one set by a tolerance, taken as the smallest rank whose neglected energy falls below $\varepsilon_1$. The core tensor is obtained by projecting the original tensor onto the five factor matrices,
\begin{equation}
  \mathcal{G}_{p_1 p_2 p_3 p_4 p_5} =
  \sum_{i,j,k,l,m}
  \mathcal{V}_{ijklm}\,
  (\mathbf{U}_{\mathrm{var}})_{i p_1}
  (\mathbf{U}^{\mathrm{rec}}_{x})_{j p_2}
  (\mathbf{U}^{\mathrm{rec}}_{y})_{k p_3}
  (\mathbf{U}^{\mathrm{rec}}_{z})_{l p_4}
  (\mathbf{U}_{t})_{m p_5},
  \label{eq:lchosvd_core}
\end{equation}
where $p_1,\dots,p_5$ index the retained ranks along the five modes.
\begin{equation}
  \mathcal{P} = \mathcal{G}
  \times_1 \mathbf{U}_{\mathrm{var}}
  \times_2 \mathbf{U}^{\mathrm{rec}}_{x}
  \times_3 \mathbf{U}^{\mathrm{rec}}_{y}
  \times_4 \mathbf{U}^{\mathrm{rec}}_{z},
  \label{eq:lchosvd_contract}
\end{equation}
where $\times_n$ denotes the $n$-mode product, and unfolding $\mathcal{P}$ along the temporal mode gives the spatial operator and the reduced temporal matrix,
\begin{equation}
  \mathbf{U}_{\mathrm{spat}} =
  \mathbf{P}_{(t)}^{\top}\,\boldsymbol{\Sigma}_t^{-1}
  \in \mathbb{R}^{J \times N},
  \qquad
  \hat{\mathbf{T}} =
  \boldsymbol{\Sigma}_t\,\mathbf{U}_t^{\top}
  \in \mathbb{R}^{N \times K},
  \label{eq:lchosvd_hatT}
\end{equation}
where $\mathbf{P}_{(t)}$ is the mode-$t$ unfolding of $\mathcal{P}$ and $\boldsymbol{\Sigma}_t$ holds the $N$ retained singular values of the temporal unfolding, so that $\mathbf{V}_1^{K} \approx \mathbf{U}_{\mathrm{spat}}\hat{\mathbf{T}}$. The reduced
temporal matrix is passed to the DMD-$d$ stage and $\mathbf{U}_{\mathrm{spat}}$ is used at reconstruction, mirroring the roles of $\mathbf{U}^{\mathrm{rec}}$ and $\hat{\mathbf{T}}$ in lcHODMD. As in mdHODMD, keeping a separate basis per direction means each axis is truncated on its own, which is the property that lets the method cope with uneven sensor coverage.

One consequence of this construction should be made explicit, because it sets lc-mdHODMD apart from lcHODMD. Sparse sensing is applied to the three spatial modes only, while the variable and temporal factor matrices are computed from the full unfoldings. For both low-cost methods, all $K$ snapshots are kept, so $\hat{\mathbf{T}}$ has the same temporal resolution as the original data. Sampling in time instead would lower that resolution and could introduce aliasing. HODMD would then identify frequencies that do not represent the physics of the flow. The reduced temporal matrix $\hat{\mathbf{T}}$ is therefore identical to the one that full mdHODMD passes to the DMD-$d$ stage. The two methods consequently return the same eigenvalues, and with them the same frequencies, growth rates and amplitudes, and the same number of DMD modes after the truncation of Eq.~\eqref{eq:amp_trunc}.

\begin{figure}[h!]
  \centering
  \includegraphics[width=\linewidth]{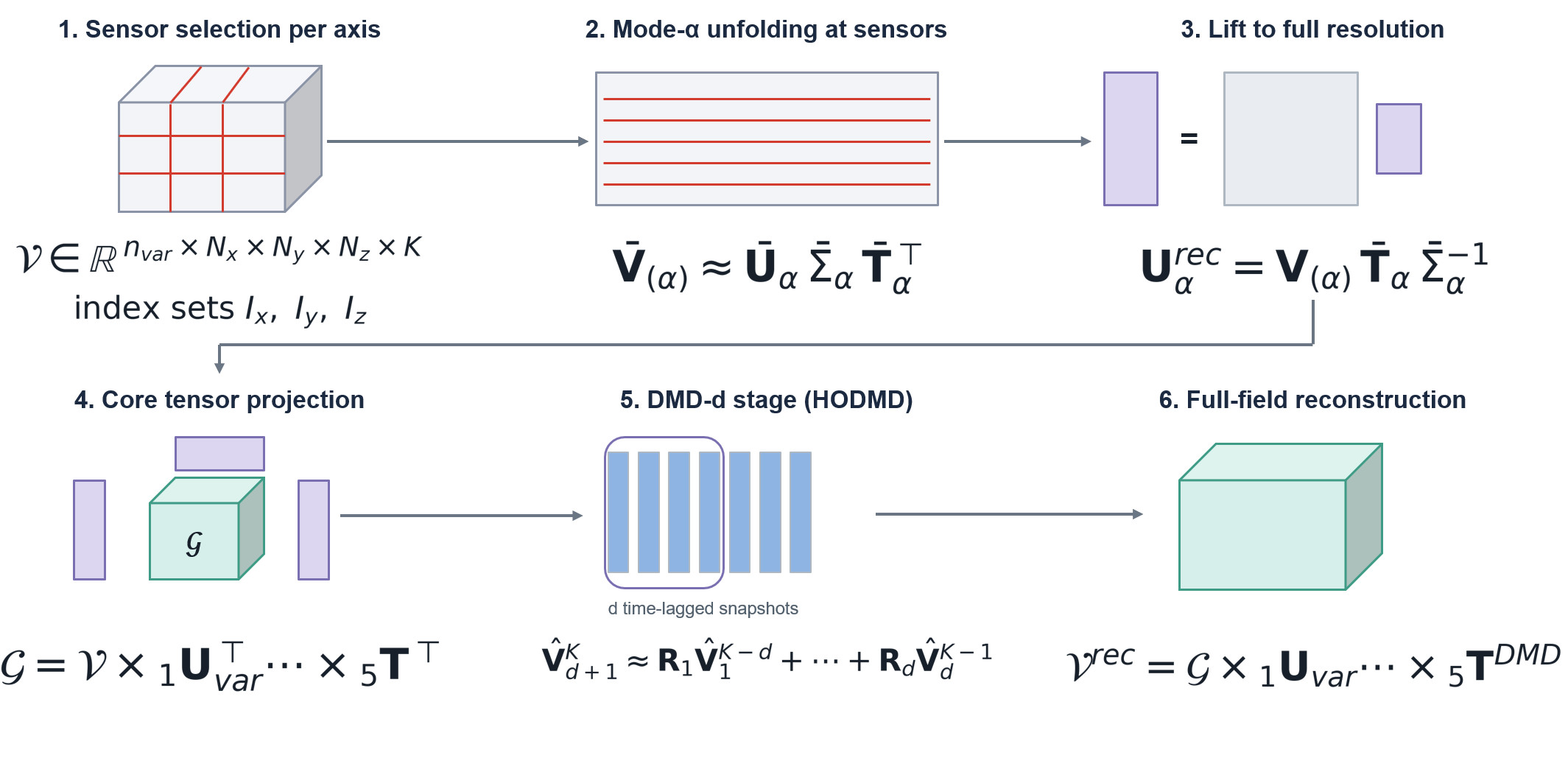}
  \caption{Schematic overview of the steps in the lc-mdHODMD methodology.}
  \label{fig:lcmdhodmd_steps}
\end{figure}

Figure~\ref{fig:lcmdhodmd_steps} presents the steps of the lc-mdHODMD methodology. The steps are as follows: (1) sensor planes are selected along each spatial axis; (2) the mode-$\alpha$ unfoldings are restricted to the sensor planes and decomposed by SVD; (3) the factor matrices are lifted to full resolution and orthonormalized; (4) the core tensor is obtained by projecting the data onto the factor matrices; (5) the reduced temporal matrix is passed to the DMD-$d$ stage (HODMD); and (6) the full-resolution field is reconstructed with $\mathbf{U}_{\mathrm{spat}}$. lcHODMD follows the same steps, except that the matrix lcSVD replaces the tensor decomposition before the shared DMD-$d$ stage and reconstruction.

\subsection{Normalisation}

The velocity vector $\mathbf{u}$ has streamwise ($u$), normal ($v$) and spanwise ($w$) components along the $x$, $y$ and $z$ directions. In urban flows, $u$ is much larger than $v$ and $w$. Since SVD ranks the modes by energy, an unscaled decomposition would be driven almost entirely by $u$, and the structures in $v$ and $w$ could be lost in the truncation. To avoid this, each velocity component $\phi_i$ is divided by its standard deviation $\sigma_{\phi_i}$, computed over the fluid cells,
\begin{equation}
\tilde{\phi}_i = \frac{\phi_i}{\sigma_{\phi_i}},
\end{equation}
and the scaling is undone after the reconstruction. This scaling gives every component the same variance, so the fluctuations of $v$ and $w$ carry the same weight in the decomposition as those of $u$. It is also computed from all the data in each component, which makes it less sensitive to isolated extreme values. Other common choices are less suited to this problem. Scaling all components by a single velocity, such as $U_\infty$, would keep the large difference in size between them, so $u$ would still dominate. Min-max scaling, in turn, depends only on the extreme values of each component, which in a turbulent field are isolated peaks~\cite{parente2013principal, van2006centering}. The temporal mean is not subtracted, so the mean flow is kept and appears as the zero-frequency DMD mode.

\subsection{Performance metrics}

Three quantities are used to assess the reconstructions. The sampling ratio (SR) measures sensor network size; the relative root mean square error (RRMSE) measures accuracy; and a frequency comparison measures dynamics. The SR is the fraction of grid points that carry a sensor,
\begin{equation}
  {\mathrm{SR} = \frac{N_{\mathrm{sensors}}}{N_x N_y N_z},
  \qquad
  \mathrm{CR} = \frac{N_x N_y N_z}{N_{\mathrm{sensors}}} = \frac{1}{\mathrm{SR}},
  \qquad
  C(\%) = \left(1 - \mathrm{SR}\right)\times 100\%,}
  \label{eq:cf}
\end{equation}
where $\mathrm{CR}$ is the compression ratio, the inverse of the sampling ratio, and $C(\%)$ is the corresponding percentage reduction in spatial degrees of freedom. The three carry the same information in different forms: a small SR means strong data reduction, and the same situation gives a large CR. The RRMSE measures the pointwise agreement between the reconstructed field and the reference,
\begin{equation}
\mathrm{RRMSE} = \frac{\sqrt{\dfrac{1}{Q}\displaystyle\sum_{q=1}^{Q}\left(V_q - V_q^{\mathrm{rec}}\right)^2}}{\sqrt{\dfrac{1}{Q}\displaystyle\sum_{q=1}^{Q} V_q^2}},
\label{eq:rrmse}
\end{equation}
where $V_q$ are the reference values, $V_q^{\mathrm{rec}}$ the reconstructed ones and $Q$ the number of values compared.

\section{Datasets}
\label{sec:datasets}

Two flows of different nature and complexity are used to test the low-cost methods. The first is the laminar wake of a three-dimensional cylinder, and the second is the turbulent flow through a two-building street.

\subsection{Three-dimensional cylinder wake}

The flow past a circular cylinder is a benchmark case for validating numerical methods and data-driven techniques. Its behavior is governed by the Reynolds number, $Re = U D / \nu$, based on the cylinder diameter $D$. At low Reynolds numbers, the wake remains steady. Beyond a critical Reynolds number, it becomes unstable and develops periodic vortex shedding. The characteristic shedding frequency is described in terms of the Strouhal number, $St = fD/U$, whose dependence on Reynolds number is well documented \cite{le2018spatio}.

For an incompressible Newtonian fluid, the motion follows the Navier-Stokes equations,
\begin{equation}
  \frac{\partial \mathbf{u}}{\partial t}
  + (\mathbf{u} \cdot \nabla)\mathbf{u}
  = -\frac{1}{\rho}\nabla p + \nu \nabla^2 \mathbf{u},
  \label{eq:mon}
\end{equation}
\begin{equation}
  \nabla \cdot \mathbf{u} = 0,
  \label{eq:incomp}
\end{equation}
where $\mathbf{u}$ is the velocity field, $p$ the pressure, $\rho$ the density and $\nu$ the kinematic viscosity. Here, Eq.~\eqref{eq:mon} expresses the conservation of momentum, and Eq.~\eqref{eq:incomp} the conservation of mass for an incompressible flow of constant density.

In two dimensions, the wake first loses stability through a Hopf bifurcation near $Re = 46$, which sets up the periodic von K\'arm\'an street. A second bifurcation past $Re \approx 189$ breaks the spanwise symmetry and makes the wake three-dimensional at selected spanwise wavelengths. The case used here is this three-dimensional wake at $Re = 280$, taken from the dataset of Le Clainche et al.~\cite{le2018spatio}, which is publicly available in the ModelFLOWs-app database~\cite{modelflows_db}. It keeps the three velocity components, $n_{var} = 3$ ($u, v, w$), on a grid of $N_x = 100$, $N_y = 40$ and $N_z = 64$ points, with a time step $\Delta t = 1$. The simulation was run with the open-source spectral-element solver Nek5000~\cite{nek5000}.

\begin{figure}[h!]
  \centering
  \begin{subfigure}{\linewidth}
    \centering
    \includegraphics[width=0.9\linewidth]{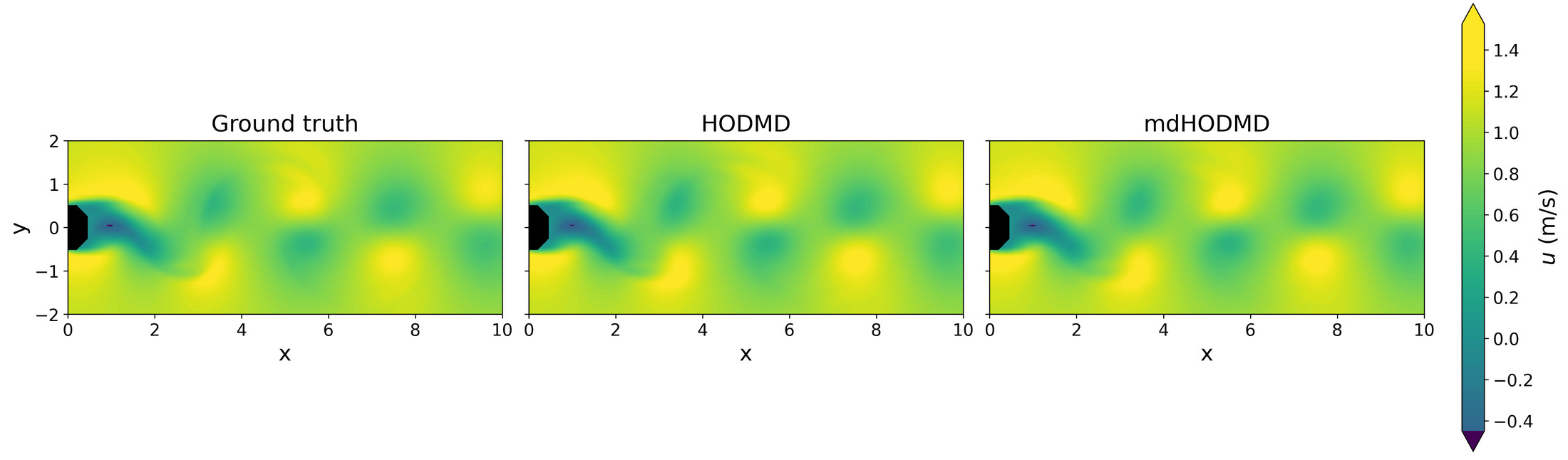}
    \caption{Streamwise velocity $u$}
  \end{subfigure}\\[4pt]
  \begin{subfigure}{\linewidth}
    \centering
    \includegraphics[width=0.9\linewidth]{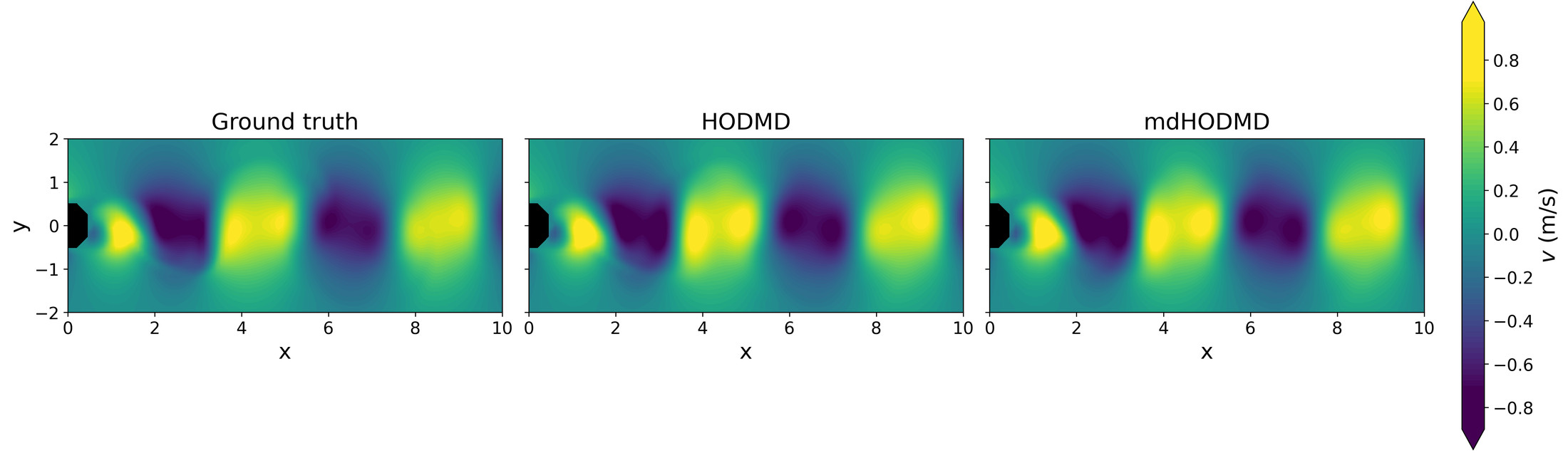}
    \caption{Normal velocity $v$}
  \end{subfigure}\\[4pt]
  \begin{subfigure}{\linewidth}
    \centering
    \includegraphics[width=0.9\linewidth]{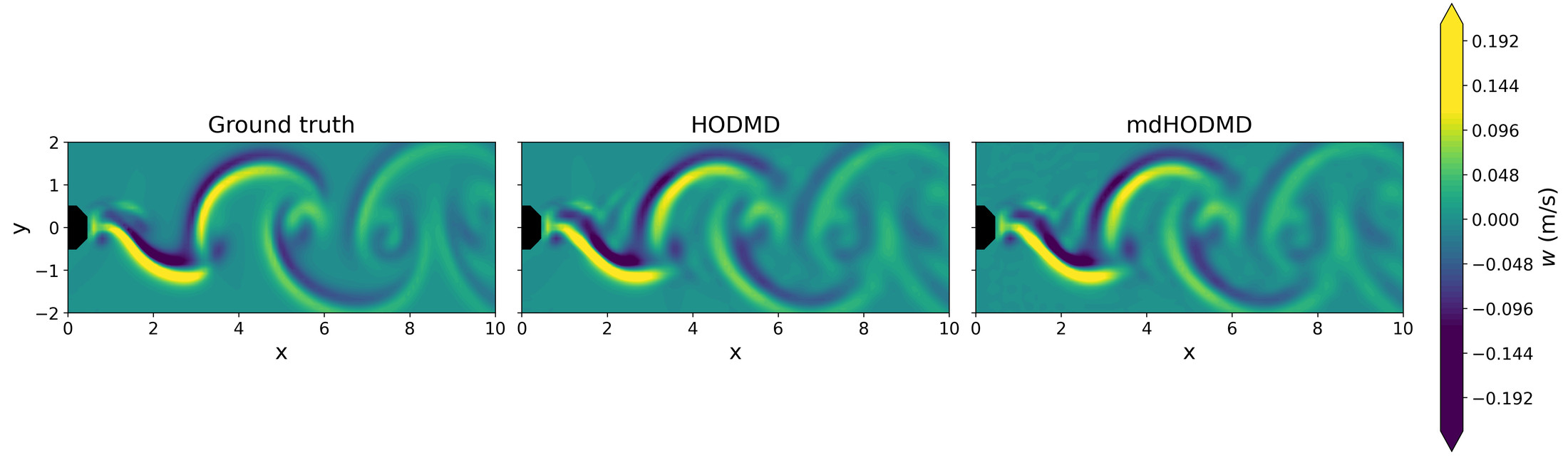}
    \caption{Spanwise velocity $w$}
  \end{subfigure}
  \caption{Representative snapshot of the velocity field of the three-dimensional cylinder wake and its reconstructions. From left to right, reference ground-truth data, HODMD, and mdHODMD. From top to bottom, (a) streamwise velocity $u$, (b) normal velocity $v$ and (c) spanwise velocity $w$.}
  \label{fig:cylinder3d_gt}
\end{figure}

What makes this case demanding is that the dynamics are coupled across all three directions and the flow is still in transition. The spanwise component only starts to grow around $t = 300$~\cite{sengupta2026hybrid}. For this reason, 300 snapshots from $t = 300$ to $t = 599$ are used, so the data cover the period in which the three-dimensional wake forms in the spanwise direction. This weak, late-appearing structure is a good test of how far the low-cost reconstruction can be pushed. A representative snapshot and the reconstructions of the three velocity components are shown in Fig.~\ref{fig:cylinder3d_gt}.

\subsection{Two-building urban flow}

\begin{figure}[h!]
  \centering
  \begin{subfigure}{\linewidth}
    \centering
    \includegraphics[width=0.9\linewidth]{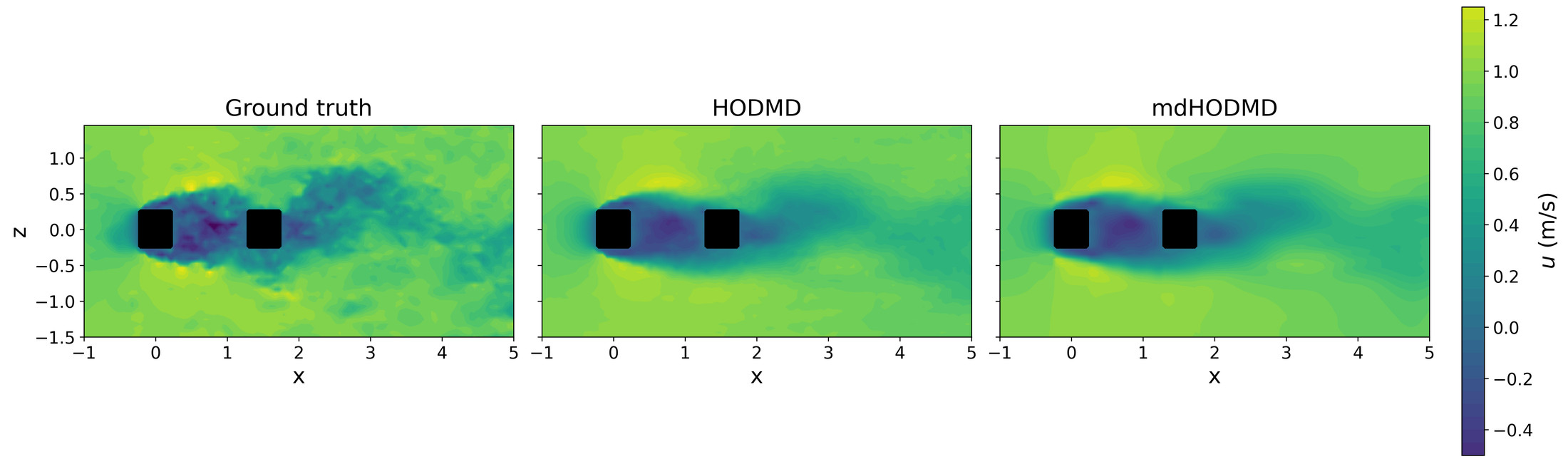}
    \caption{Streamwise velocity $u$}
  \end{subfigure}\\[4pt]
  \begin{subfigure}{\linewidth}
    \centering
    \includegraphics[width=0.9\linewidth]{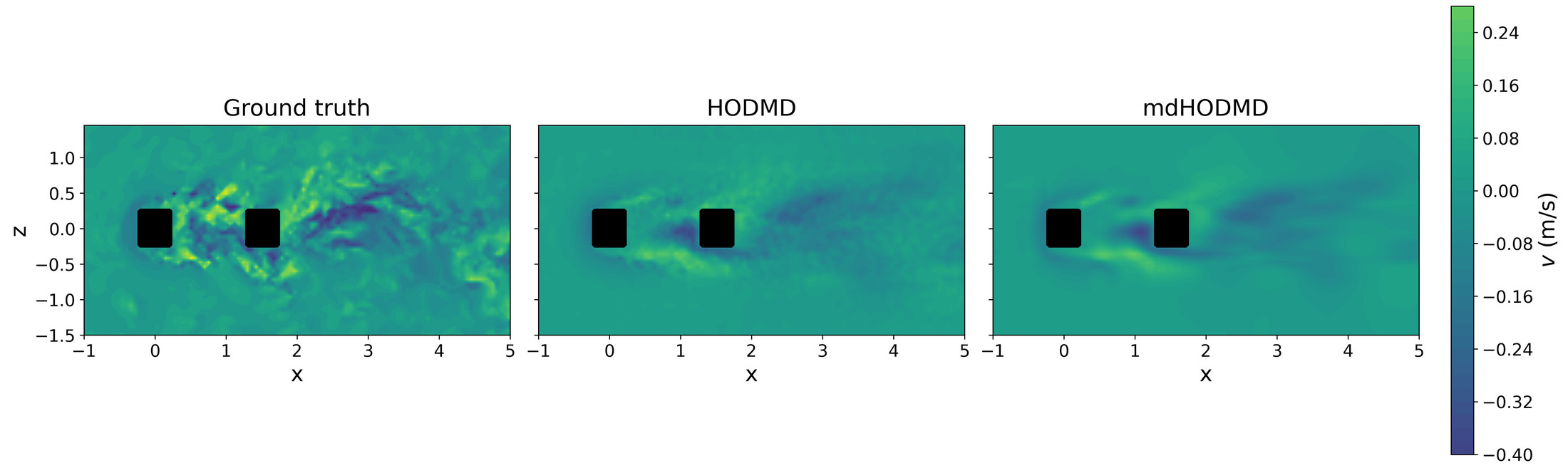}
    \caption{Normal velocity $v$}
  \end{subfigure}\\[4pt]
  \begin{subfigure}{\linewidth}
    \centering
    \includegraphics[width=0.9\linewidth]{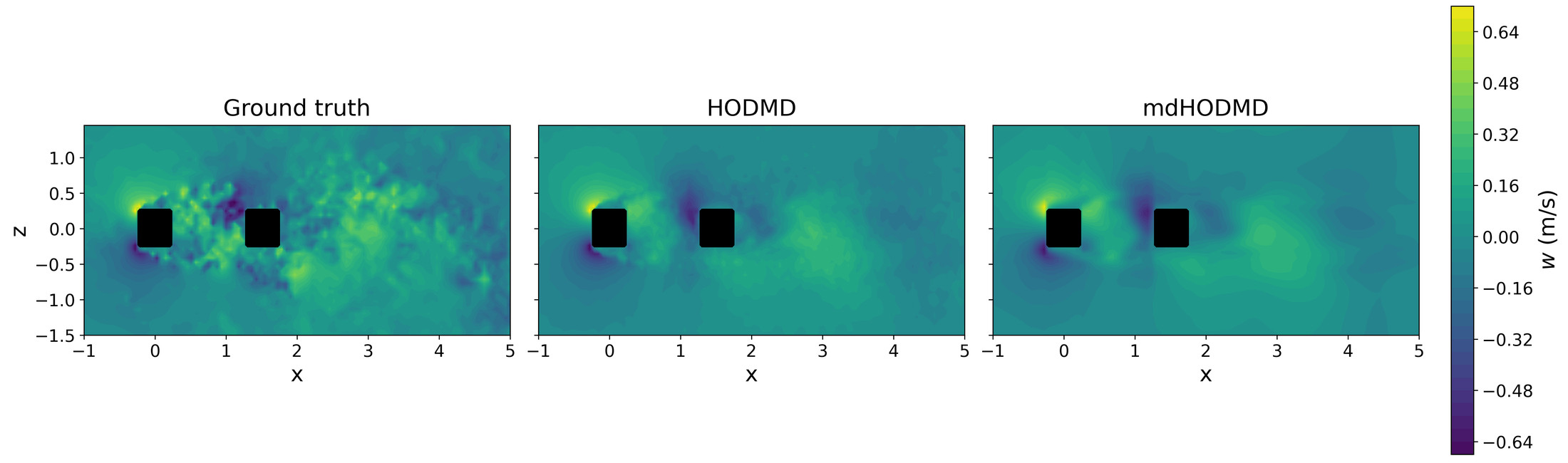}
    \caption{Spanwise velocity $w$}
  \end{subfigure}
  \caption{Representative snapshot of the velocity field for the two-building case and its reconstructions. From left to right, reference ground-truth data, HODMD, and mdHODMD. From top to bottom, (a) streamwise velocity $u$, (b) normal velocity $v$ and (c) spanwise velocity $w$.}
  \label{fig:twobuilding_compare}
\end{figure}

The second case is a simplified urban street with the flow around two identical wall-mounted obstacles, presented by Mart\'inez-S\'anchez et al.~\cite{martinezsanchez2023}. The simulation was carried out with the spectral-element solver Nek5000~\cite{nek5000} at a Reynolds number $Re_h = 10{,}000$, based on the obstacle height $h$ and the free-stream velocity $U_\infty$. Both obstacles have height $h$, streamwise length $w_b$, and spanwise width $b$, with $w_b/h = b/h = 0.5$, and are separated in the streamwise direction by a gap $\ell$. The three gaps $\ell/h = 1, 2, 4$ give the skimming-flow, wake-interference, and isolated-roughness regimes. The case used here is the skimming-flow one, $\ell/h = 1$. The incoming boundary layer is tripped upstream and reaches a fully turbulent state ($Re_\tau \approx 175$\footnote{$Re_\tau = u_\tau \delta / \nu$ is the friction Reynolds number, based on the friction velocity $u_\tau = \sqrt{\tau_w/\rho}$, the boundary-layer thickness $\delta$ and the kinematic viscosity $\nu$, with $\tau_w$ the mean wall shear stress.}) before it meets the first obstacle. The field keeps the three velocity components on a grid of $N_x = 100$, $N_y = 125$ and $N_z = 50$ points, with a time step $\Delta t = 0.35$. A total of 224 snapshots are used, which cover about 79 time units. Figure~\ref{fig:twobuilding_compare} shows a representative snapshot of the original data, together with its HODMD and mdHODMD reconstructions. The wake between and behind the buildings is turbulent and carries a broad range of scales, so it tests how the low-cost methods hold up when the flow is strongly three-dimensional and unsteady.

HODMD builds a reduced-order model from the DMD modes with the largest amplitudes. The model keeps the main patterns of the flow but not the small scales of the turbulent motion. For this reason, lcHODMD and lc-mdHODMD are compared with the full-data HODMD and mdHODMD reconstructions, computed with the same parameters. A comparison with the ground-truth reference would give large errors, since none of the HODMD models represent these small-scale turbulent features. A small reconstruction error is also not enough on its own, as the modes must be robust and represent the physics of the flow. The main parameters of both the cases are summarised in Table~\ref{tab:datasets}.

\begin{table}[h!]
  \centering
  \begin{tabular}{lcccc}
    \hline
    Dataset       & Tensor shape     & Variables   & $N_t$ & $\Delta t$ \\
    \hline
    3D cylinder   & $3 \times 100 \times 40  \times 64 \times 300$ & $u, v, w$ & 300 & 1 \\
    Two-building  & $3 \times 100 \times 125 \times 50 \times 224$ & $u, v, w$ & 224 & 0.35 \\
    \hline
  \end{tabular}
  \caption{The two datasets used in this study. The tensor shape follows $(n_{var} \times N_x \times N_y \times N_z \times N_t)$.}
  \label{tab:datasets}
\end{table}

\section{Results}
\label{sec:results}
The reconstructions obtained with the four methods are now reported for the datasets. For each case, the retained modes and the sensor network are fixed first from the singular-value decay, and the reconstruction is then assessed. All errors are measured with the RRMSE (Eq.~\eqref{eq:rrmse}), and the size of the sensor network is reported with the sampling ratio and the compression ratio (Eq.~\eqref{eq:cf}).

\subsection{Selection of modes, sensors and HODMD parameters}
\label{sec:Mode and sensor selection}

\begin{figure}[h!]
  \centering
  \includegraphics[width=0.75\linewidth]{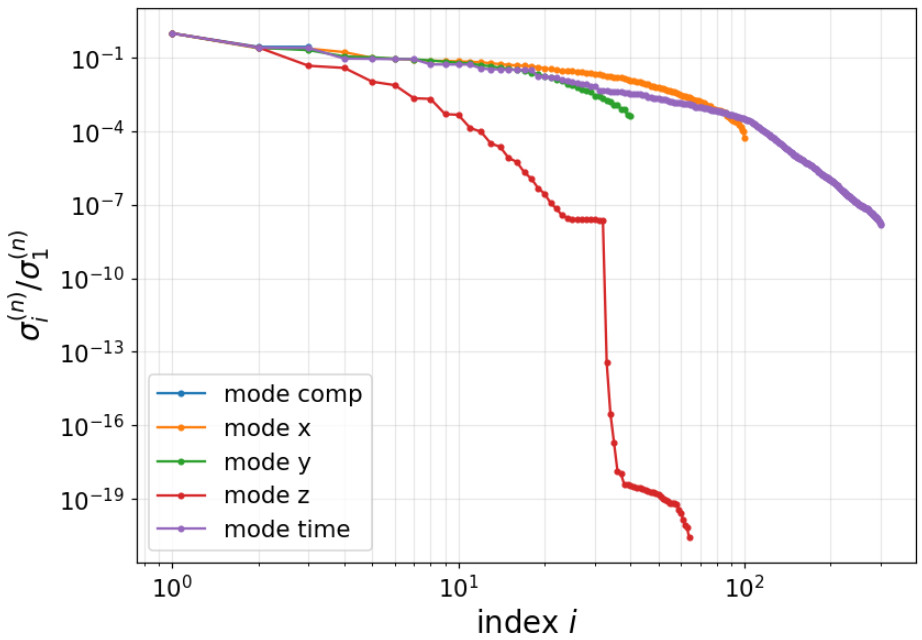}
  \caption{Singular-value decay $\sigma_k/\sigma_0$ for the three-dimensional cylinder wake. Each curve corresponds to one unfolding of the data tensor, along the velocity components (comp), the spatial directions $x$ (mode x), $y$ (mode y) and $z$ (mode z), and time (mode time).}
  \label{fig:sv_decay_cyl}
\end{figure}

For the three-dimensional cylinder wake, the number of retained modes is read from the singular-value decay shown in Fig.~\ref{fig:sv_decay_cyl}. Each curve gives the decay of the singular values along one direction of the data tensor. The temporal curve is the same as the singular-value decay of the snapshot matrix used by the SVD in HODMD, since both unfoldings have the same singular values. The number of modes kept along $x$, $y$, and $z$ is the number of singular values at the $10^{-2}$ threshold. Following this decay, the HOSVD reduction in mdHODMD and its low-cost form lc-mdHODMD keeps $r_x = 40$, $r_y = 23$ and $r_z = 10$ modes along $x$, $y$ and $z$. These three values are referred to below as the retained modes or ranks. In the tensor formulation, each direction needs at least as many sensors as the modes kept along it. This is because the modes for that direction are computed from the sampled planes only. If there are fewer planes than modes, the sampled data cannot provide enough independent rows. Then the missing modes cannot be recovered. The retained modes therefore fix the minimum admissible sensor counts along each axis. Each direction can be taken down to this floor, adding only a small margin on $y$ and $z$ to stay clear of the exact rank limit, which gives a network of $40 \times 25 \times 15$ sensors. This is about the smallest network the chosen modes allow, so it keeps the compression as high as possible. A total of $15{,}000$ spatial locations out of the $256{,}000$ grid points is retained, that is a sampling ratio $\mathrm{SR} \approx 0.059$, about $6\%$ of the domain, a reduction of $C \approx 94.1\%$ in spatial degrees of freedom and a compression ratio $\mathrm{CR} \approx 17\times$.

In the matrix methods, the number of SVD modes can be set with a tolerance $\varepsilon_1$, but here it is fixed at 10 for the three-dimensional cylinder, following Ref.~\cite{sengupta2026hybrid}. A tolerance of $10^{-1}$ keeps only about six modes, which leaves out part of the dominant shedding dynamics and the weaker spanwise structures. A tolerance of $10^{-2}$ keeps about 25 modes, but the trailing modes in this range carry little energy. Retaining 10 modes, lies between these two limits and keeps the modes that carry the dynamics while discarding the noisy tail. A tolerance acts on the sensor spectrum in the low-cost methods and on the full spectrum in the reference. Fixing the modes gives HODMD and lcHODMD reduced models of the same size, so any difference between them comes from the sensors alone. For the same reason, the number of modes along $x$, $y$ and $z$ in the tensor methods is chosen from the singular-value decay (Fig.~\ref{fig:sv_decay_cyl}) and kept the same in mdHODMD and lc-mdHODMD. This allows for a fairer comparison between the two low-cost methods. It also matches real deployments, where the sensors are fixed in advance.

To check how this choice behaves under uneven sampling, the number of sensor planes along $x$ is swept while the $y$ and $z$ counts are held fixed. Table~\ref{tab:sweep_x} shows the RRMSE of lc-mdHODMD relative to the full mdHODMD reconstruction as the $x$-count is reduced from 60 down to 40. Across the whole range, the error stays low, between about $0.92\%$ and $1.19\%$, so the reconstruction stays close to the full-data mdHODMD. The error is lowest at 40 sensors and slightly higher at 50 and 60. Using more than 40 sensors would therefore increase the cost without any gain in accuracy.

\begin{table}[h!]
  \centering
  \begin{tabular}{cc}
    \hline
    Sensor planes along $x$ & RRMSE \\
    \hline
    40 & $0.92\%$ \\
    50 & $1.13\%$ \\
    60 & $1.19\%$ \\
    \hline
  \end{tabular}
  \caption{Sensor-anisotropy sweep for the three-dimensional cylinder wake. RRMSE of lc-mdHODMD relative to the full mdHODMD reconstruction as the number of sensor planes along $x$ is varied, with the $y$ and $z$ counts held fixed.}
  \label{tab:sweep_x}
\end{table}

\begin{figure}[h!]
  \centering
  \begin{subfigure}[b]{0.49\linewidth}
    \centering
    \includegraphics[width=\linewidth]{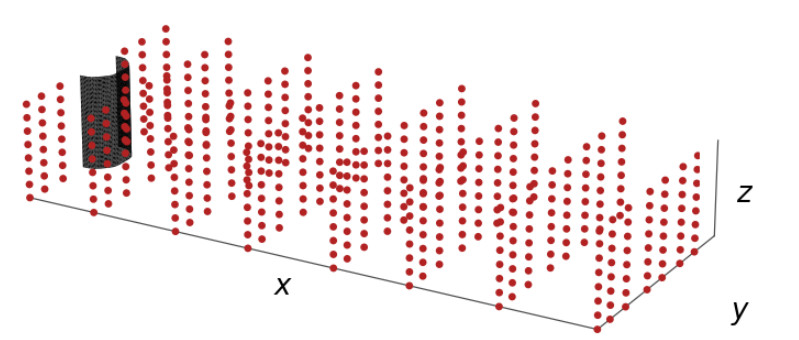}
    \caption{3D cylinder.}
    \label{fig:sensors_cylinder}
  \end{subfigure}
  \hfill
  \begin{subfigure}[b]{0.49\linewidth}
    \centering
    \includegraphics[width=\linewidth]{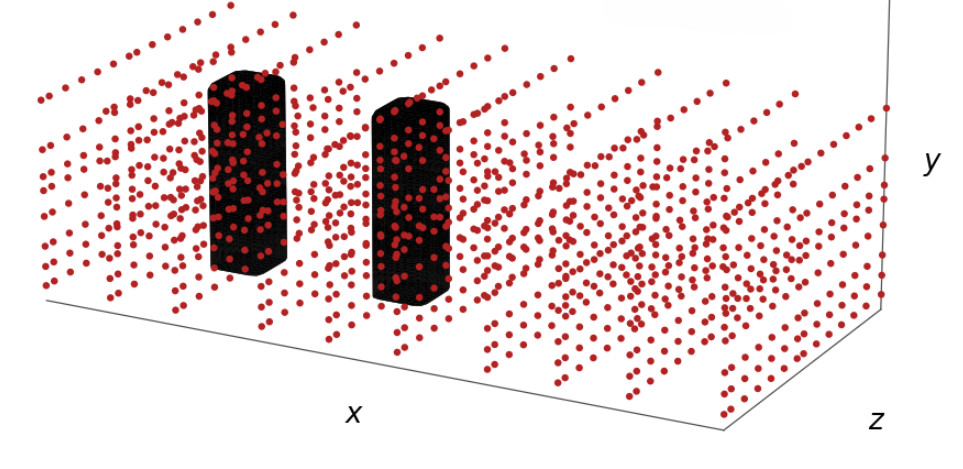}
    \caption{Two-building case.}
    \label{fig:sensors_twobldg}
  \end{subfigure}
  \caption{Representative sensor positions in the two domains. Red markers are sensors, and the solid body is shown in black.}
  \label{fig:sensor_placement}
\end{figure}

For the two-building case, the same dataset and the same mode and sensor selection as in Sengupta et al.~\cite{ref_sengupta2026} are used, where this configuration was studied in detail. There, the singular-value decay gives 19, 14 and 15 modes along $x$, $y$, and $z$, and a sensor network of $40 \times 25 \times 25$ ($25{,}000$ points out of $625{,}000$, that is $\mathrm{SR} = 0.04$, about $4\%$ of the grid, and $\mathrm{CR} = 25\times$). Figure~\ref{fig:sensor_placement} shows the sensor positions in the two domains. The figure is representative, where only a coarse subset of the sensor grid is drawn.

\begin{figure}[h!]
  \centering
  \begin{subfigure}[b]{\linewidth}
    \centering
    \includegraphics[width=\linewidth, height=0.2\textheight, keepaspectratio=false]{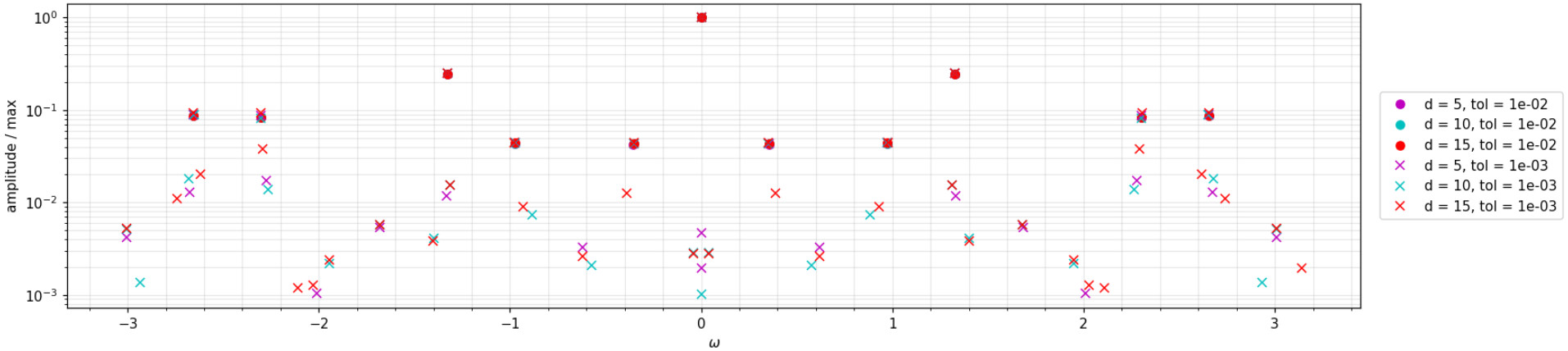}
    \caption{Three-dimensional cylinder wake, $d = 5$, 10 and 15.}
    \label{fig:calib_cyl}
  \end{subfigure}

  \vspace{0.3cm}
  \begin{subfigure}[b]{\linewidth}
    \centering
    \includegraphics[width=\linewidth, height=0.2\textheight, keepaspectratio=false]{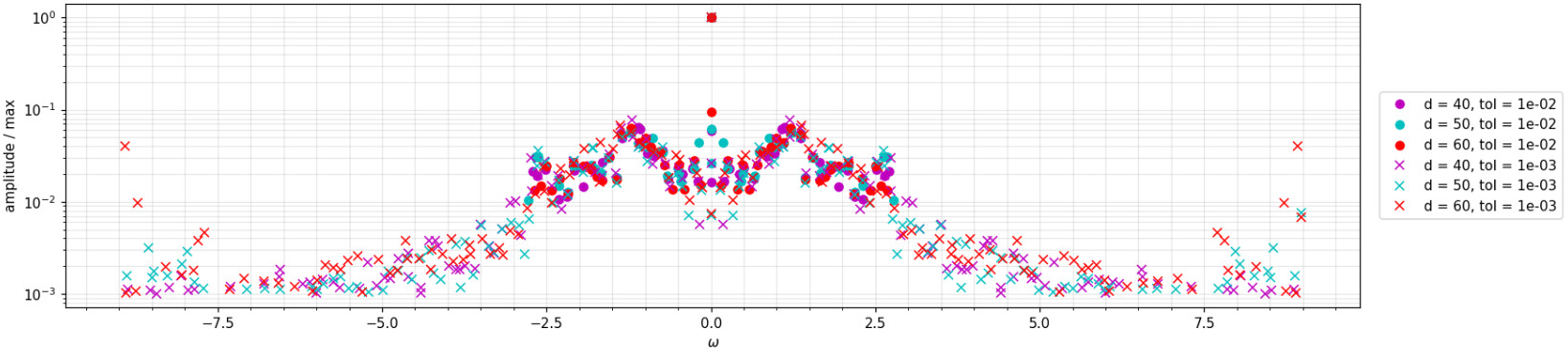}
    \caption{Two-building case, $d = 40$, 50 and 60.}
    \label{fig:calib_2b}
  \end{subfigure}
  \caption{Calibration of the DMD-$d$ stage. DMD spectra, amplitude normalized by its maximum against frequency, for different values of $d$ (colors) and for tolerances $10^{-2}$ (filled circles) and $10^{-3}$ (crosses).}
  \label{fig:calib}
\end{figure}

For the DMD-$d$ stage, two parameters control it: the number of time delays $d$ and the tolerances. There is no single optimal value of $d$, and robust results are usually obtained over a range of values~\cite{ref_leclainche2017hodmd, ref_modelflows}. The tolerances should be of the order of the uncertainty in the data~\cite{ref_modelflows}. Figure~\ref{fig:calib} shows the DMD spectra for both cases, with filled circles for a tolerance of $10^{-2}$ and crosses for $10^{-3}$. The cylinder wake was analyzed with HODMD by Le Clainche et al.~\cite{le2018spatio}. They set both tolerances to $0.01$, of the order of the spanwise velocity, and found the same results for $1 \leq d \leq 20$. Figure~\ref{fig:calib_cyl} shows the spectra obtained here for $d = 5$, 10 and 15. With a tolerance of $10^{-2}$, the three values of $d$ give the same modes, with the same frequencies and amplitudes. The values $d = 10$ and $\varepsilon_2 = 10^{-2}$ are therefore used, which lie inside the range and match the tolerance of Ref.~\cite{le2018spatio}.

For the two-building case, Hetherington et al.~\cite{ref_modelflows} used $d = 50$ on 224 snapshots. For $K = 224$ snapshots, the guideline $K/10 < d < K/2$~\cite{ref_leclainche2017hodmd} gives approximately $22 < d < 112$. Figure~\ref{fig:calib_2b} shows the spectra for $d = 40$, 50 and 60. With a tolerance of $10^{-2}$, $d = 40$ and $d = 50$ give the same spectrum, as expected for two values inside the range. The dominant modes form a band around $\omega \approx 1.1$--$1.3$, and a second, weaker band appears near $\omega \approx 2.6$. The value $d = 60$ gives a different spectrum, with a higher amplitude mode at $\omega = 0$. After applying a tolerance of $10^{-3}$, many weak modes appear across the whole frequency range, and their frequencies change with $d$. These modes are not robust, so the tolerance is set to $10^{-2}$, while the modes that carry the dynamics are found with both. In this case, $d = 40$ is used, as it retains fewer spurious modes compared to $d = 50.$

\subsection{Quantitative Comparison}
\label{sec:Quantitative Comparison}

The reconstruction errors and runtimes are given in Tab.~\ref{tab:matrix} for the matrix formulation and in Tab.~\ref{tab:tensor} for the tensor formulation. For the cylinder wake, lcHODMD runs in $0.59$~s against $12.32$~s for the full HODMD, a speed-up of about $21\times$. This is achieved using a sensor network that covers only $6\%$ of the domain ($\mathrm{CR} \approx 17\times$). Its RRMSE with respect to HODMD is $1.02\%$. lc-mdHODMD reaches a slightly lower RRMSE of $0.92\%$ with respect to mdHODMD, but it needs $45.08$~s against $68.28$~s for mdHODMD, a speed-up of only $1.5\times$. The two-building case follows the same trend at higher error, with a $\mathrm{CR}$ of $25\times$. lcHODMD is again about $26.6\times$ faster than HODMD, with an RRMSE of $5.66\%$, while lc-mdHODMD reaches $3.5\%$ at a speed-up of about $1.7\times$. In both cases, the tensor formulation gains little in accuracy, while the matrix formulation is more than an order of magnitude faster. The larger errors in the two-building case reflect the broad range of turbulent scales in the wake between and behind the buildings, which the low-cost step recovers less cleanly than the smooth cylinder wake.

The matrix methods are clearly the faster ones. In lcHODMD, the SVD is applied once, to a single small subsampled matrix, whereas lc-mdHODMD computes one SVD per spatial direction and then projects the core tensor, so the tensor route gives a much smaller speed-up. The two formulations are also truncated differently. The matrix methods keep a fixed number of global modes, and sensor sampling is then the main source of the low-cost error. The tensor methods truncate each spatial direction separately, which gives a more flexible spatial basis and likely explains the slightly lower error of lc-mdHODMD. This gain is small, however, compared with the difference in cost.

\begin{table}[h!]
  \centering
  \begin{tabular}{llcccc}
    \hline
    Case & Model & Runtime (s) & Speed-up & RRMSE  \\
    \hline
    \multirow{2}{*}{3D cylinder}
      & HODMD  & 12.32  & $1.00\times$  & $2 (GT)\%$       \\
      & lcHODMD      & 0.59  & $20.8\times$ & $1.02\%$  \\
    \hline
    \multirow{2}{*}{Two buildings}
      & HODMD  & 23.28 & $1.00\times$  & $19(GT)\% $       \\
      & lcHODMD      & 0.88  & $26.57\times$  & $5.66\%$  \\
    \hline
  \end{tabular}
  \caption{RRMSE, time, and speed-up values for the matrix formulation. The RRMSE of lcHODMD is measured with respect to the full-data HODMD reconstruction. GT refers to the RRMSE value compared to the ground-truth reference values.}
  \label{tab:matrix}
\end{table}

\begin{table}[h!]
  \centering
  \begin{tabular}{llcccc}
    \hline
    Case & Model & Runtime (s) & Speed-up & RRMSE  \\
    \hline
    \multirow{2}{*}{3D cylinder}
      & mdHODMD  & 68.28 & $1.00\times$ & $2 (GT)\%$       \\
      & lc-mdHODMD     & 45.08 & $1.51\times$ & $0.92\%$ \\
    \hline
    \multirow{2}{*}{Two buildings}
      & mdHODMD  & 133.81 & $1.00\times$ & $19(GT)\% $         \\
      & lc-mdHODMD     & 79.96 & $1.7\times$ & $3.5\%$  \\
    \hline
  \end{tabular}
  \caption{RRMSE, time, and speed-up values for the tensor formulation. The RRMSE of lc-mdHODMD is measured with respect to the full-data mdHODMD reconstruction. GT refers to the RRMSE value compared to the ground-truth reference values.}
  \label{tab:tensor}
\end{table}

\subsection{{Recovered dynamics: DMD spectra and time signals}}
\label{sec:dynamics}

The errors in Tab.~\ref{tab:matrix} and~\ref{tab:tensor} measure how close the reconstructed fields are, but not whether the low-cost methods find the same dynamics. Two further checks are made here. The first compares the DMD spectra, that is, the frequencies and amplitudes of the modes found by each method. The second follows the three velocity components in time at a random single point in the wake, called the tracer point.

\begin{figure}[h!]
  \centering
  \begin{subfigure}{\linewidth}
    \centering
    \includegraphics[width=0.6\linewidth]{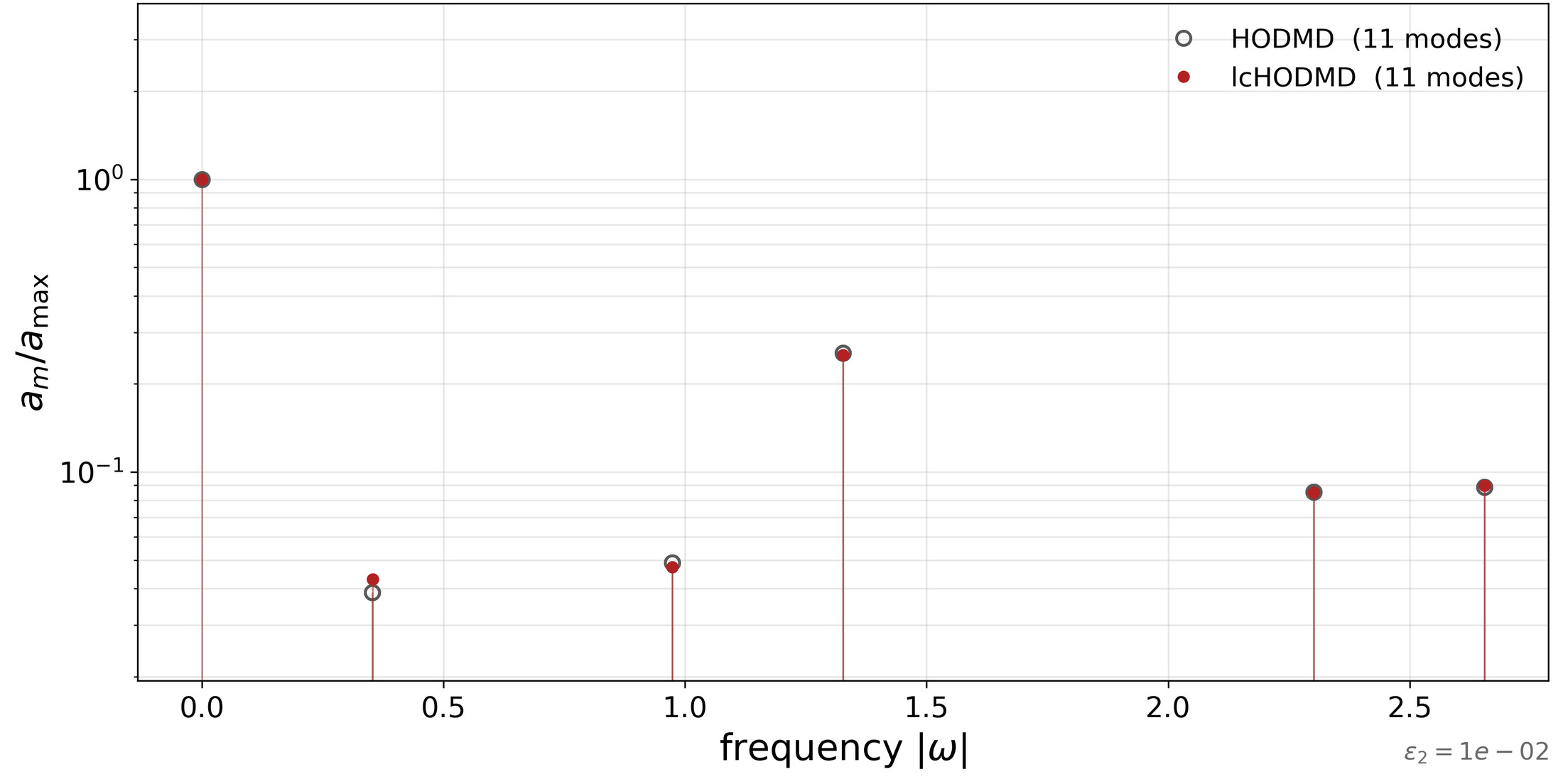}
    \caption{Matrix formulation.}
  \end{subfigure}\\[4pt]
  \begin{subfigure}{\linewidth}
    \centering
    \includegraphics[width=0.6\linewidth]{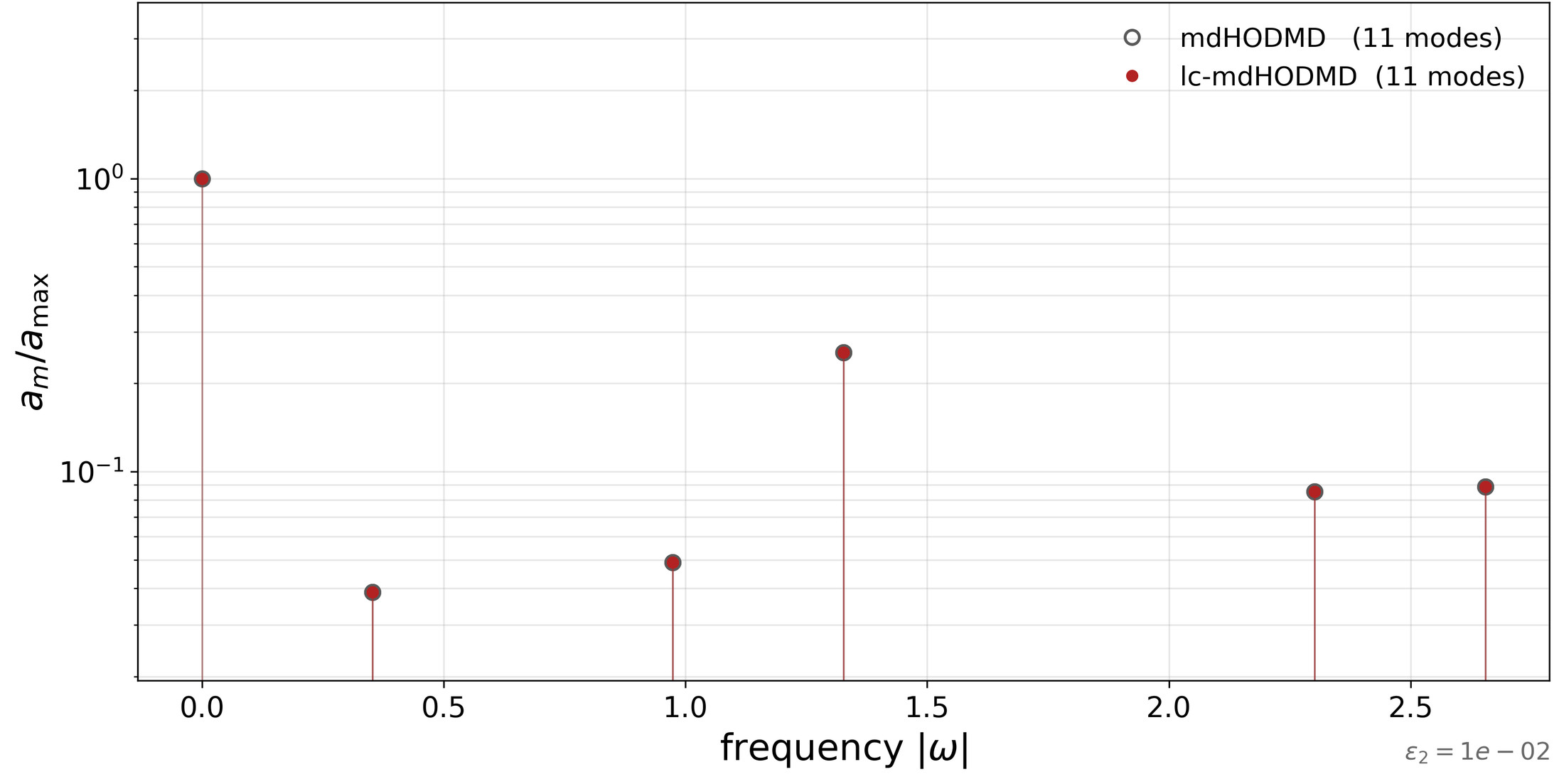}
    \caption{Tensor formulation.}
  \end{subfigure}
  \caption{DMD spectra of the full-data (open circles) and low-cost (filled circles) methods for the three-dimensional cylinder wake, with $d = 10$ and $\varepsilon_2 = 10^{-2}$. Amplitudes are normalised by the largest one.}
  \label{fig:spec_cyl}
\end{figure}

Figure~\ref{fig:spec_cyl} shows the spectra for the cylinder wake. All four methods keep 11 modes, the mean flow and five pairs of complex conjugate modes. In the tensor formulation, the spectra of mdHODMD and lc-mdHODMD are identical. This is expected, since both methods pass the same temporal matrix to the DMD-$d$ stage (Sec.~\ref{sec:lcmdhodmd}). In the matrix formulation, lcHODMD finds the same frequencies as HODMD, at $\omega \approx 0.35$, $0.97$, $1.33$, $2.30$ and $2.65$, with nearly the same amplitudes. The only small differences are in the two weakest modes, at $\omega \approx 0.35$ and $0.97$.

\begin{figure}[h!]
  \centering
  \begin{subfigure}{\linewidth}
    \centering
    \includegraphics[width=0.6\linewidth]{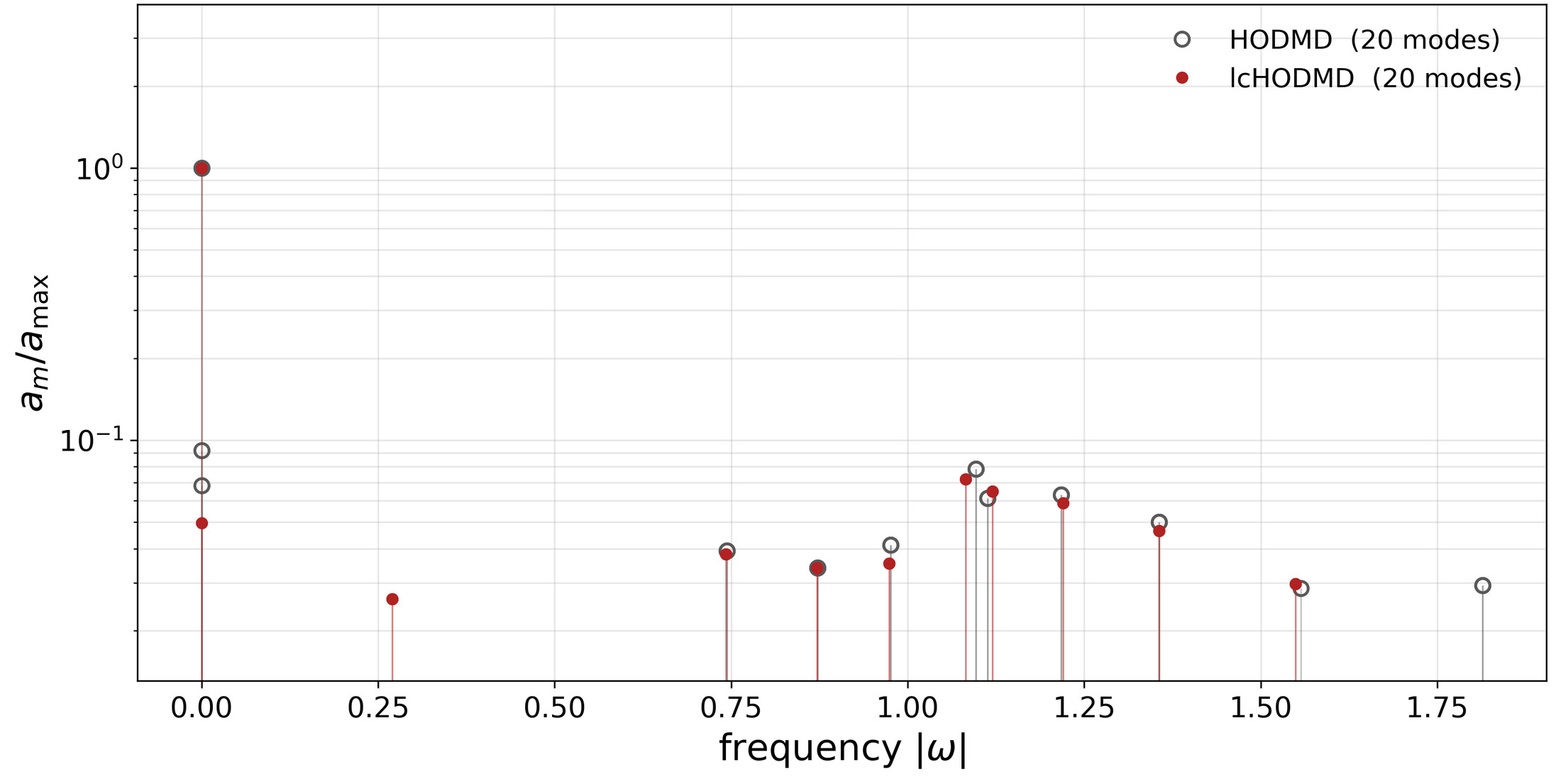}
    \caption{Matrix formulation.}
  \end{subfigure}\\[4pt]
  \begin{subfigure}{\linewidth}
    \centering
    \includegraphics[width=0.6\linewidth]{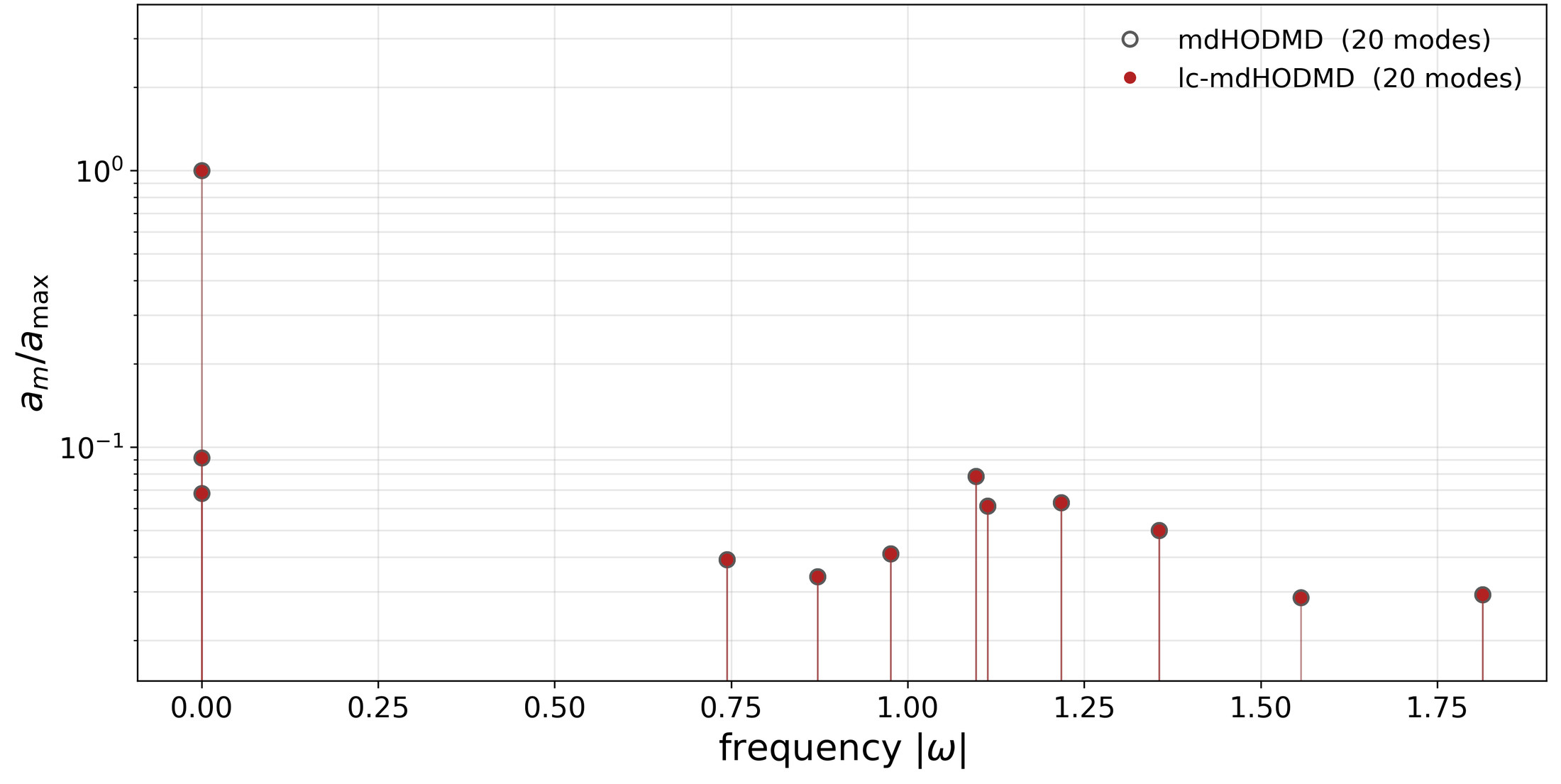}
    \caption{Tensor formulation.}
  \end{subfigure}
  \caption{DMD spectra of the full-data (open circles) and low-cost (filled circles) methods for the two-building case, with $d = 40$ and $\varepsilon_2 = 10^{-2}$. Amplitudes are normalised by the largest one.}
  \label{fig:spec_bld}
\end{figure}

The spectra of the two-building case are shown in Fig.~\ref{fig:spec_bld}. Again the two tensor methods give identical spectra. lcHODMD recovers most of the HODMD modes, including the dominant band around $\omega \approx 1.1$, and the modes at $\omega \approx 0.75$, $0.87$, $0.98$, $1.22$, $1.36$ and $1.55$. The differences are in the weakest modes. These modes have amplitudes below 10\% of the largest one, so they have little effect on the reconstruction.

\begin{figure}[h!]
  \centering
  \begin{subfigure}{\linewidth}
    \centering
    \includegraphics[width=0.85\linewidth]{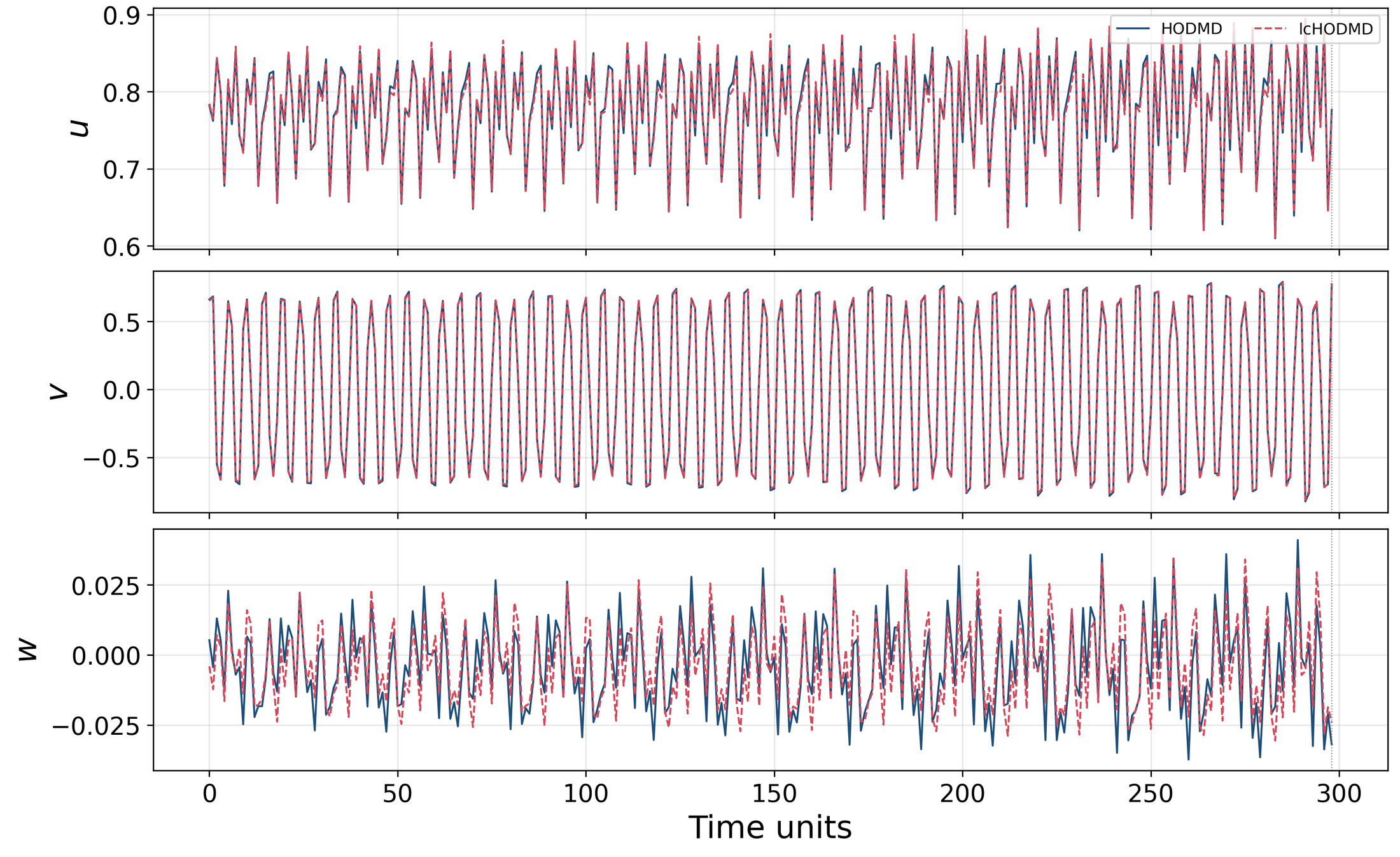}
    \caption{Matrix formulation: HODMD and lcHODMD.}
  \end{subfigure}\\[4pt]
  \begin{subfigure}{\linewidth}
    \centering
    \includegraphics[width=0.85\linewidth]{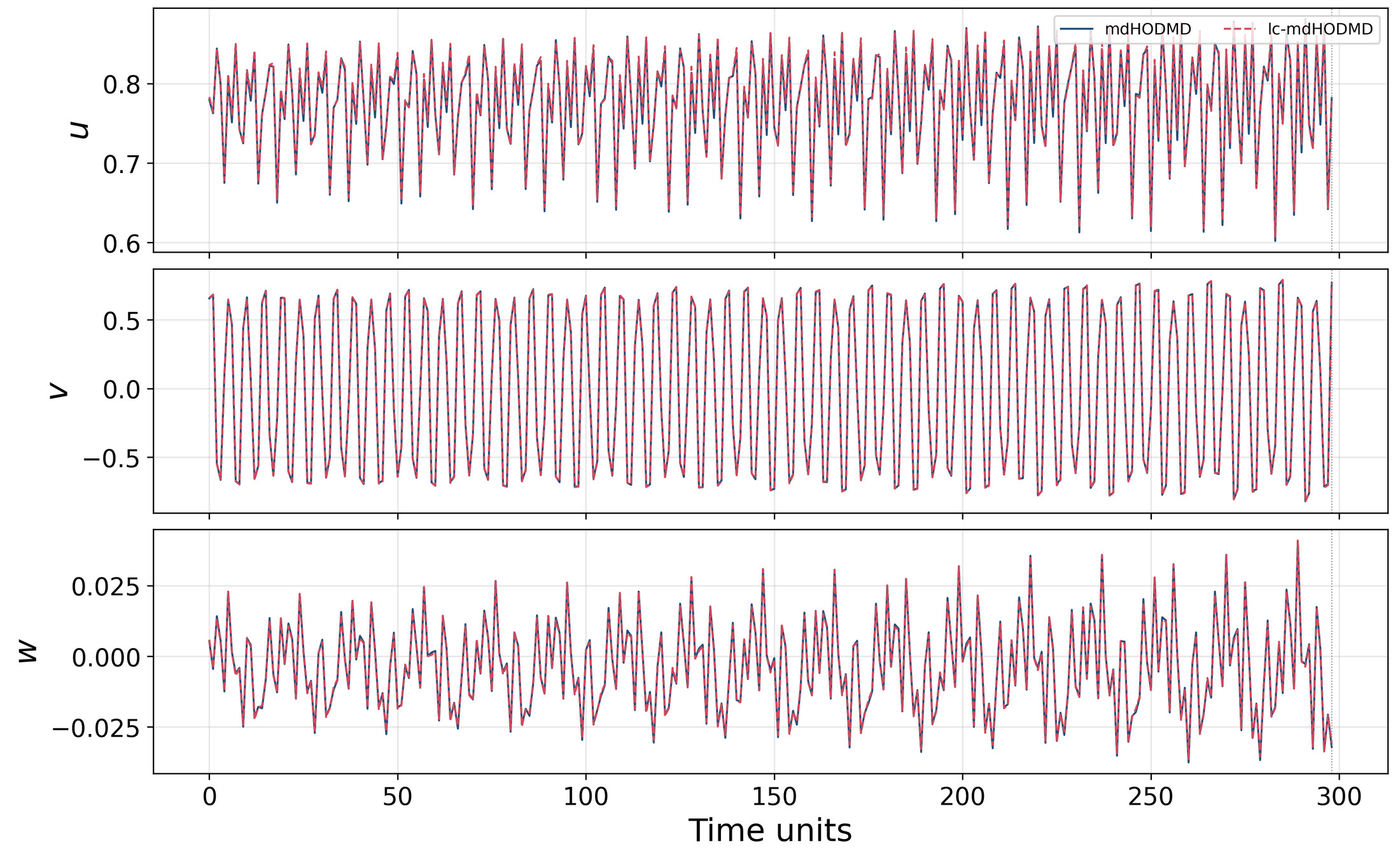}
    \caption{Tensor formulation: mdHODMD and lc-mdHODMD.}
  \end{subfigure}
  \caption{Velocity components at the tracer point $(4.95, -0.05, 0.82)$ in the wake of the three-dimensional cylinder. Solid lines: full-data methods. Dashed lines: low-cost methods.}
  \label{fig:tracer_cyl}
\end{figure}

\begin{figure}[h!]
  \centering
  \begin{subfigure}{\linewidth}
    \centering
    \includegraphics[width=0.85\linewidth]{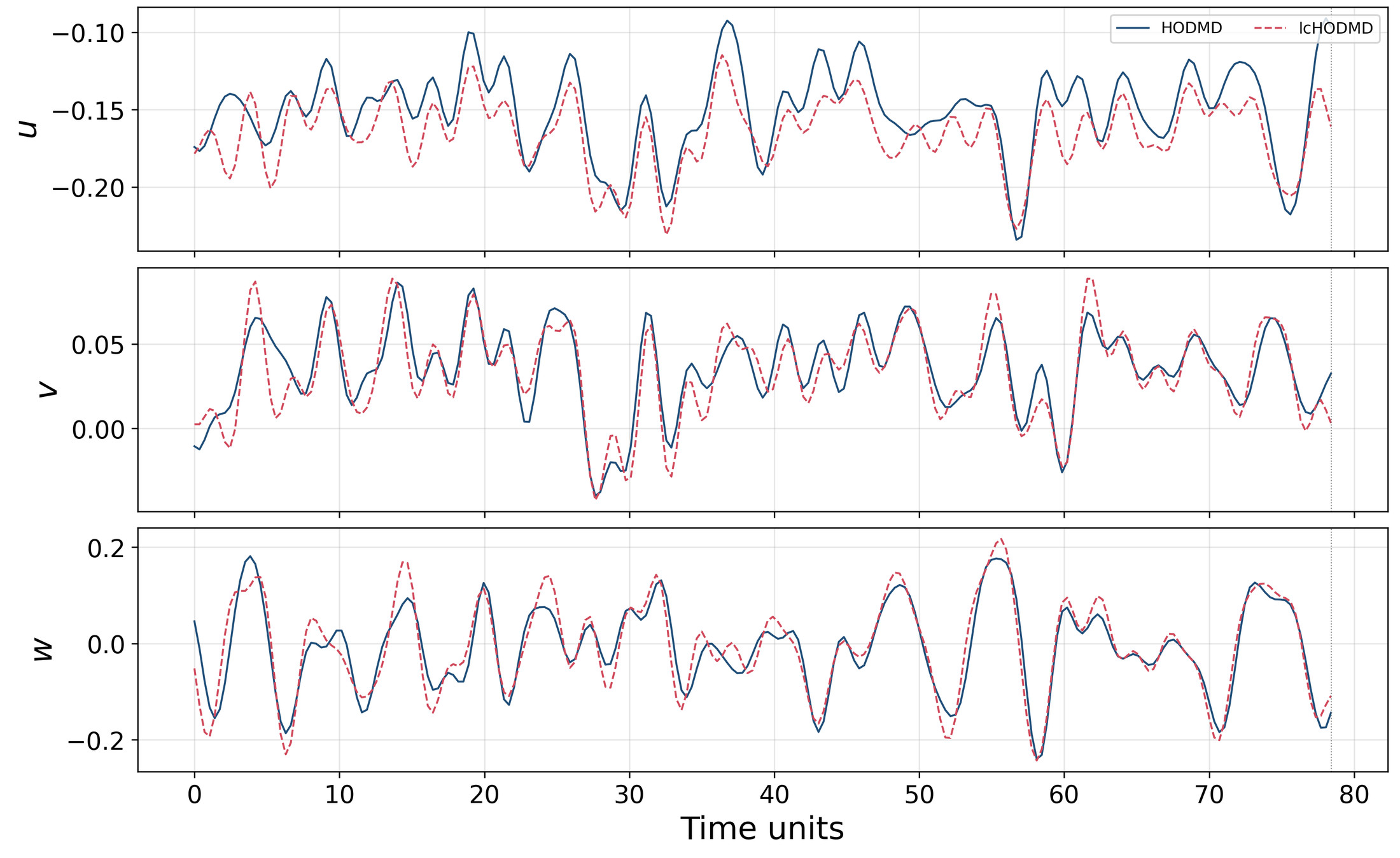}
    \caption{Matrix formulation: HODMD and lcHODMD.}
  \end{subfigure}\\[4pt]
  \begin{subfigure}{\linewidth}
    \centering
    \includegraphics[width=0.85\linewidth]{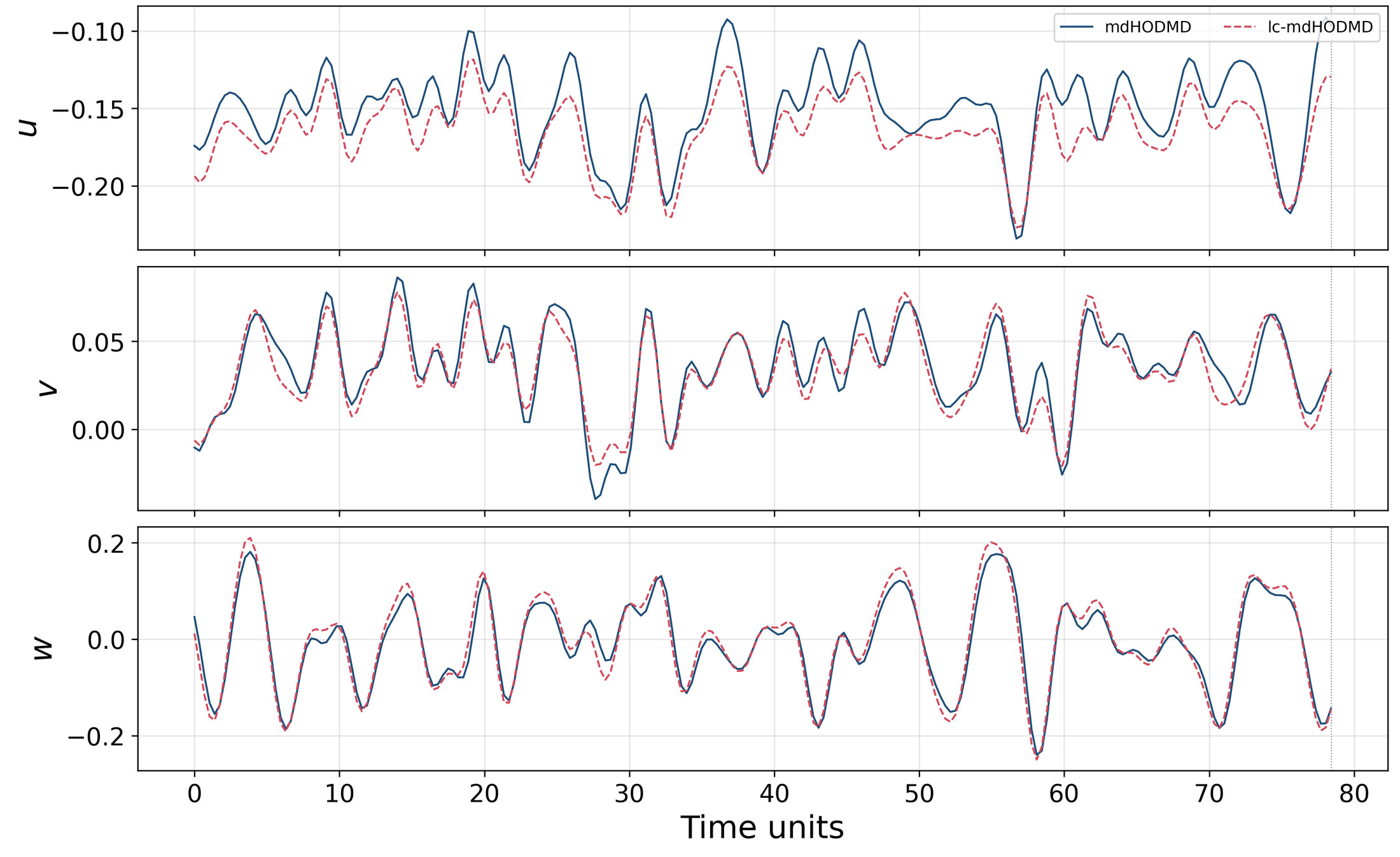}
    \caption{Tensor formulation: mdHODMD and lc-mdHODMD.}
  \end{subfigure}
  \caption{Velocity components at the tracer point $(2.03, 0.44, 0.01)$ behind the second building in the two-building case. Solid lines: full-data methods. Dashed lines: low-cost methods.}
  \label{fig:tracer_bld}
\end{figure}

The time signals at a random tracer point are shown in Fig.~\ref{fig:tracer_cyl} for the cylinder and in Fig.~\ref{fig:tracer_bld} for the two buildings. For the cylinder, the point lies in the wake at $(4.95, -0.05, 0.82)$. The curves of mdHODMD and lc-mdHODMD lie on top of each other for all three components. lcHODMD also matches HODMD for $u$ and $v$. Small differences appear only in $w$, in which lcHODMD performs worse with extended peaks and troughs compared to that of lc-mdHODMD.

For the two buildings, the tracer point lies close to the ground behind the second building, at $(2.03, 0.44, 0.01)$, where $u$ is negative because of the recirculation. Both low-cost methods follow the full-data signals and follow the evolution trend. lc-mdHODMD reproduces $v$ and $w$ closely, while its $u$ is shifted slightly below the mdHODMD curve for most of the time. lcHODMD also behaves in a similar way, and these differences fit the higher errors of this case.

\subsection{Qualitative comparison}

Other than the error numbers, a qualitative comparison of snapshots is required to determine what the low-cost methods actually recover. Three views are used: a reconstructed snapshot on a plane, the three-dimensional structures of the velocity fluctuations, and the leading POD modes of the reconstructed fields. Only the first two POD modes are shown, since they carry most of the dynamics and energy.

\subsubsection{Reconstructed snapshots}

\begin{figure}[h!]
  \centering
  \begin{subfigure}{\linewidth}
    \centering
    \includegraphics[width=0.85\linewidth]{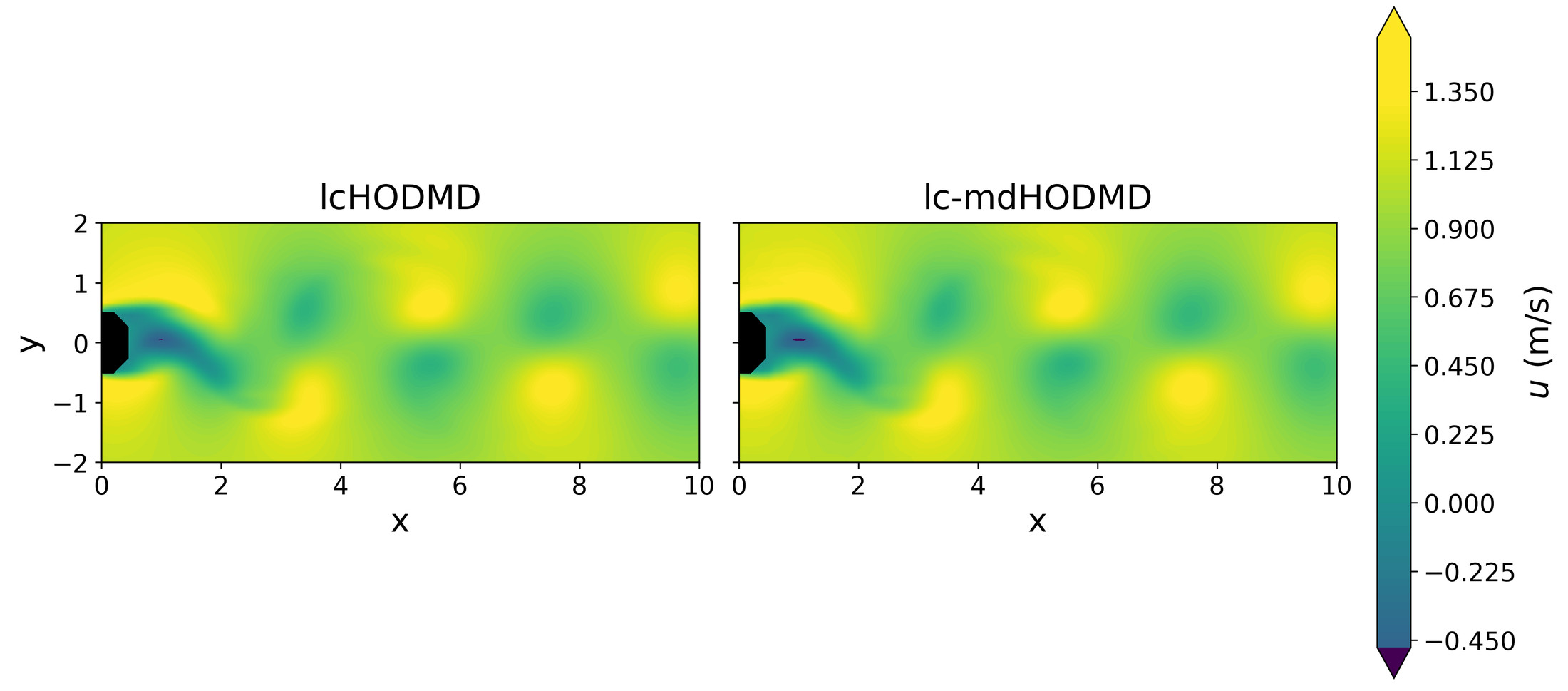}
    \caption{Streamwise velocity $u$}
  \end{subfigure}\\[4pt]
  \begin{subfigure}{\linewidth}
    \centering
    \includegraphics[width=0.85\linewidth]{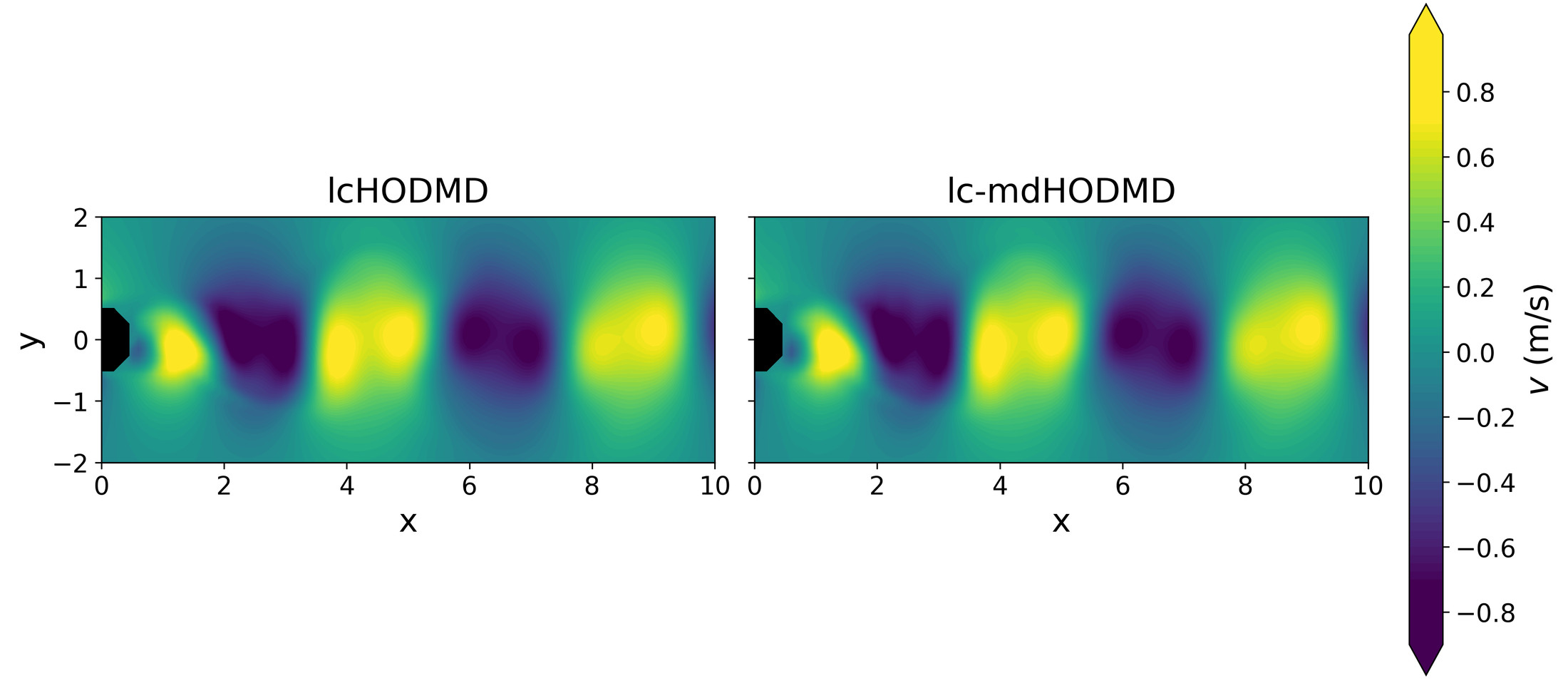}
    \caption{Wall-normal velocity $v$}
  \end{subfigure}\\[4pt]
  \begin{subfigure}{\linewidth}
    \centering
    \includegraphics[width=0.85\linewidth]{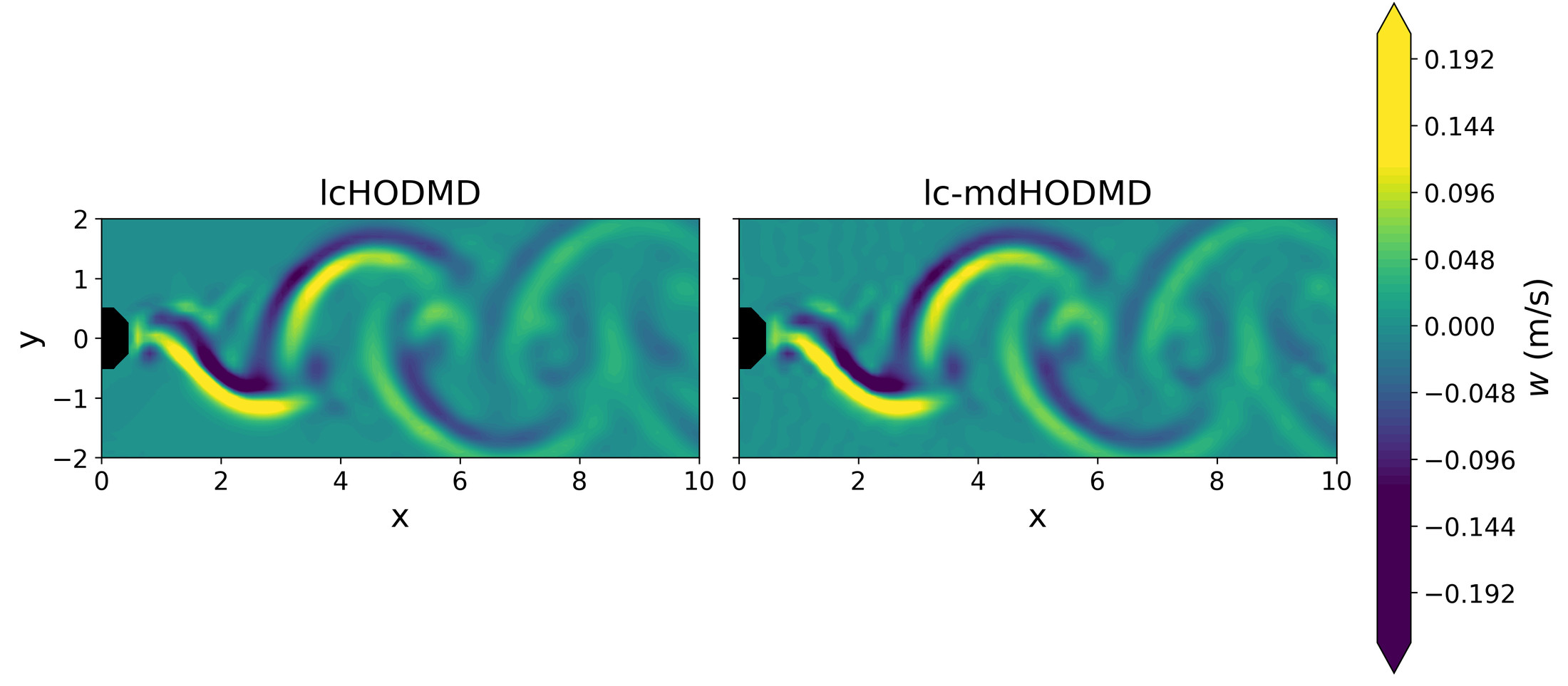}
    \caption{Spanwise velocity $w$}
  \end{subfigure}
  \caption{Reconstructed snapshot at $t = 298$ for the 3D cylinder wake, shown on the $x$--$y$ plane, comparing lcHODMD (left) and lc-mdHODMD (right) for each velocity component: (a) streamwise $u$, (b) wall-normal $v$ and (c) spanwise $w$.}
  \label{fig:snap_cyl}
\end{figure}

\begin{figure}[h!]
  \centering
  \begin{subfigure}{\linewidth}
    \centering
    \includegraphics[width=0.75\linewidth]{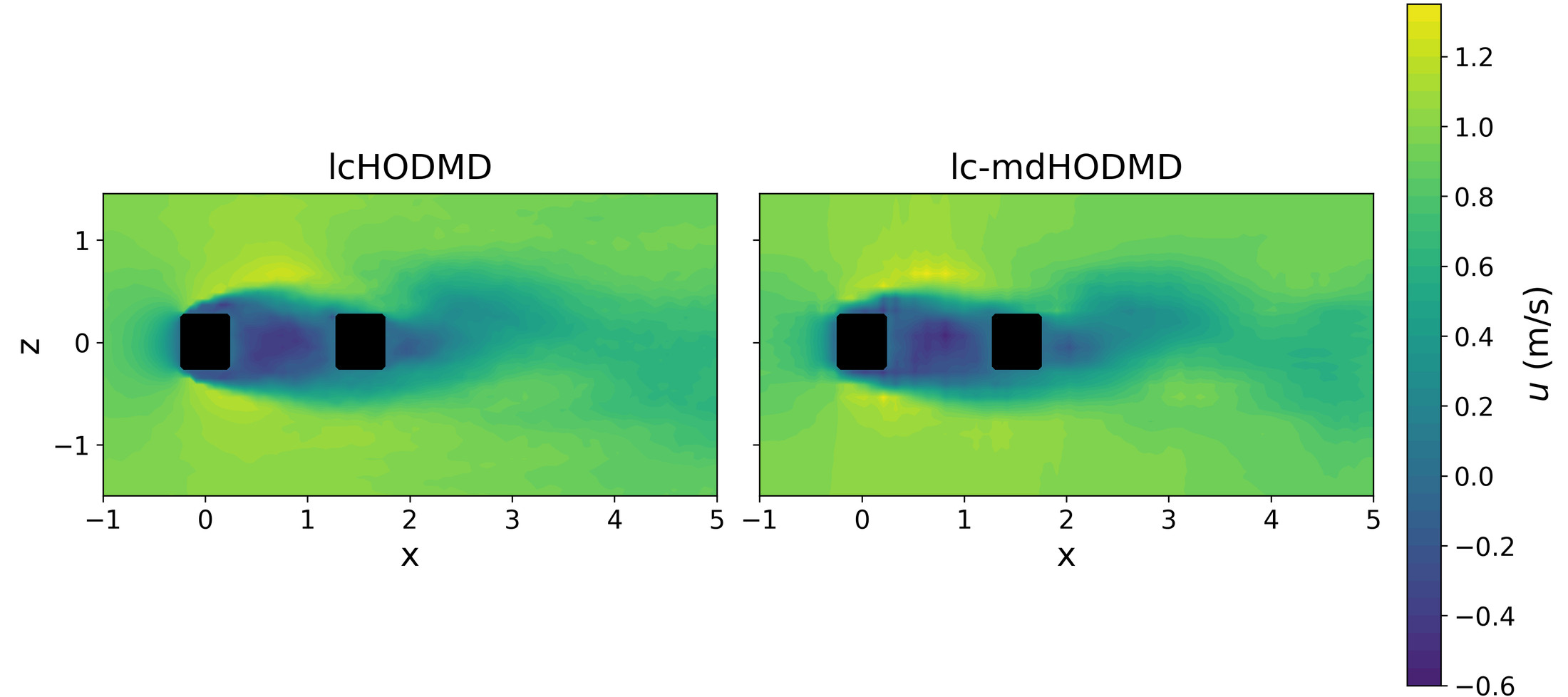}
    \caption{Streamwise velocity $u$}
  \end{subfigure}\\[4pt]
  \begin{subfigure}{\linewidth}
    \centering
    \includegraphics[width=0.75\linewidth]{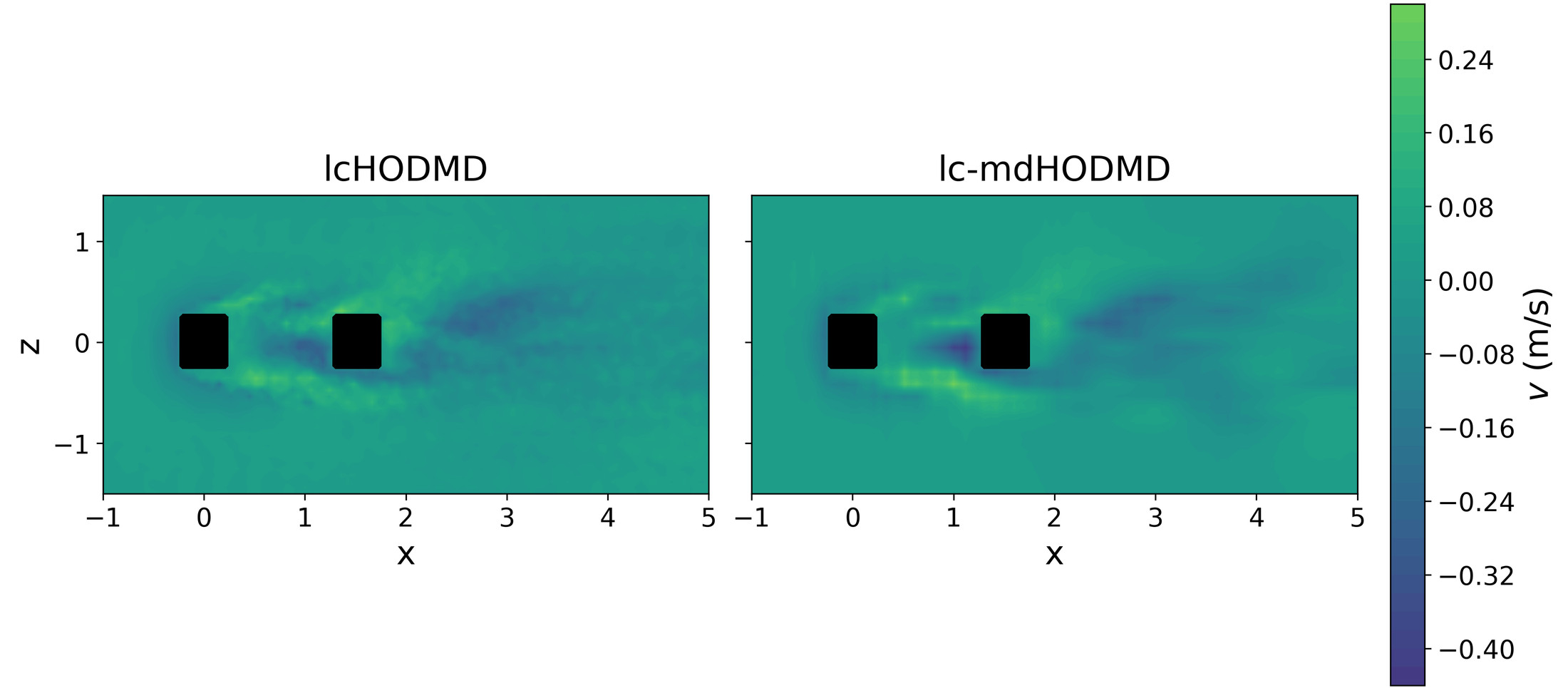}
    \caption{Wall-normal velocity $v$}
  \end{subfigure}\\[4pt]
  \begin{subfigure}{\linewidth}
    \centering
    \includegraphics[width=0.75\linewidth]{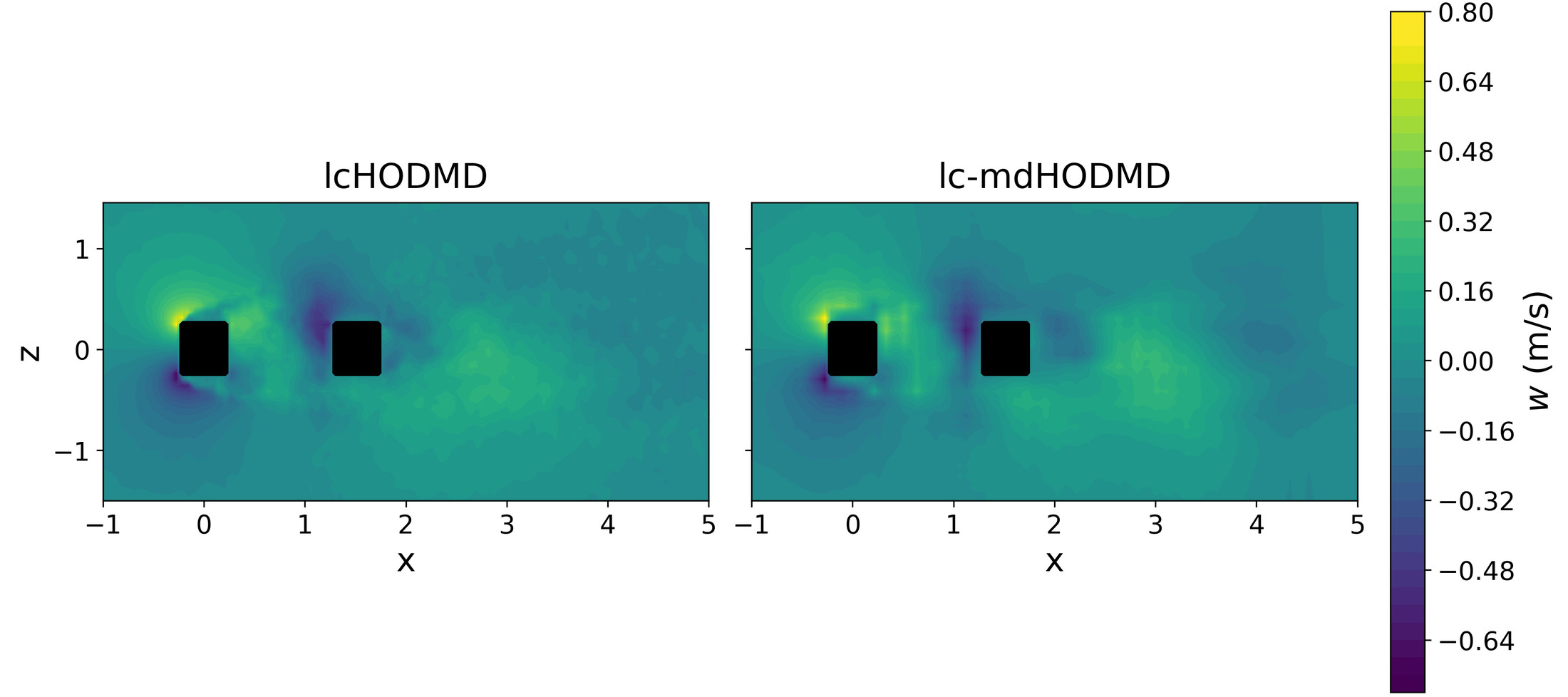}
    \caption{Spanwise velocity $w$}
  \end{subfigure}
  \caption{Reconstruction of the last snapshot for the two-building case, shown on the $x$--$z$ plane, comparing lcHODMD (left) and lc-mdHODMD (right) for each velocity component: (a) streamwise $u$, (b) wall-normal $v$ and (c) spanwise $w$.}
  \label{fig:snap_bld}
\end{figure}

The reconstructed snapshots at time, $t = 298$ and $224$ are shown in Fig.~\ref{fig:snap_cyl} for the cylinder wake and in Fig.~\ref{fig:snap_bld} for the two-building case,respectively, with both the low-cost methods placed side by side for each velocity component. Both low-cost methods perform almost identically, with the reconstructions close to each other across the board. For the cylinder wake (Fig.~\ref{fig:snap_cyl}), the methods are almost indistinguishable. The patterns are recovered cleanly in all three components, with the alternating positive and negative regions in the same place and at the same strength. The one exception is the spanwise component, where the lc-mdHODMD reconstruction carries visible but very faint stripes that the matrix method does not. In the two-building case (Fig.~\ref{fig:snap_bld}), both low-cost methods reproduce the low-speed wake behind the two obstacles and the faster flow on either side. As in the cylinder wake, the wall-normal fields of lc-mdHODMD show faint lines, which follow from sampling each axis independently. The difference is minor, and the overall pattern is reproduced in both.

\subsubsection{Three-dimensional flow structures}
\label{sec:struct3d}

The snapshots above show the flow on a single plane. To check that the low-cost methods also recover the flow in three dimensions, iso-surfaces of the velocity fluctuations are shown for both cases at the last snapshot. The fluctuation of each component is obtained by subtracting its time mean, and the same iso-level is used in all four reconstructions, so the panels can be compared directly. Red surfaces mark positive values and blue surfaces negative values.

\begin{figure}[h!]
  \centering
  \begin{subfigure}{\linewidth}
    \centering
    \includegraphics[width=\linewidth]{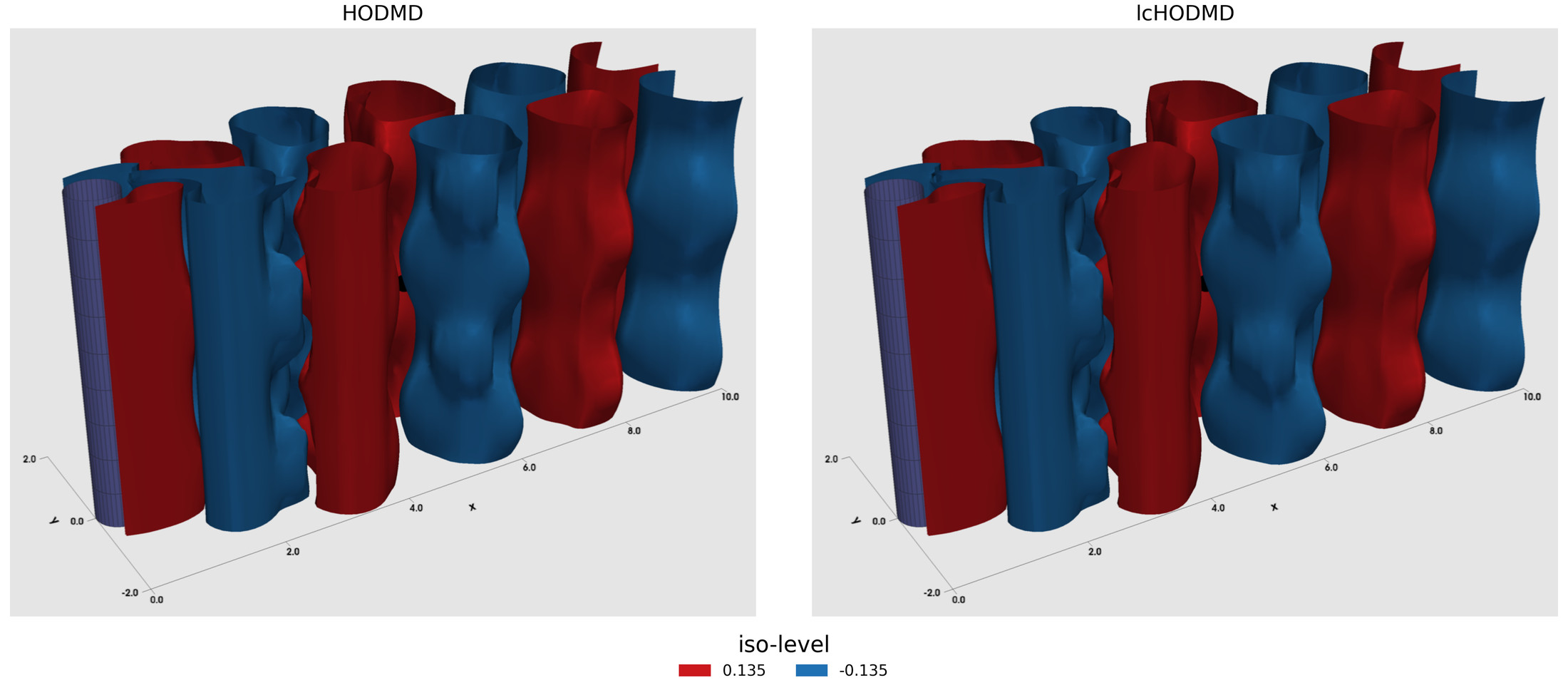}
    \caption{Matrix formulation: HODMD (left) and lcHODMD (right).}
  \end{subfigure}\\[4pt]
  \begin{subfigure}{\linewidth}
    \centering
    \includegraphics[width=\linewidth]{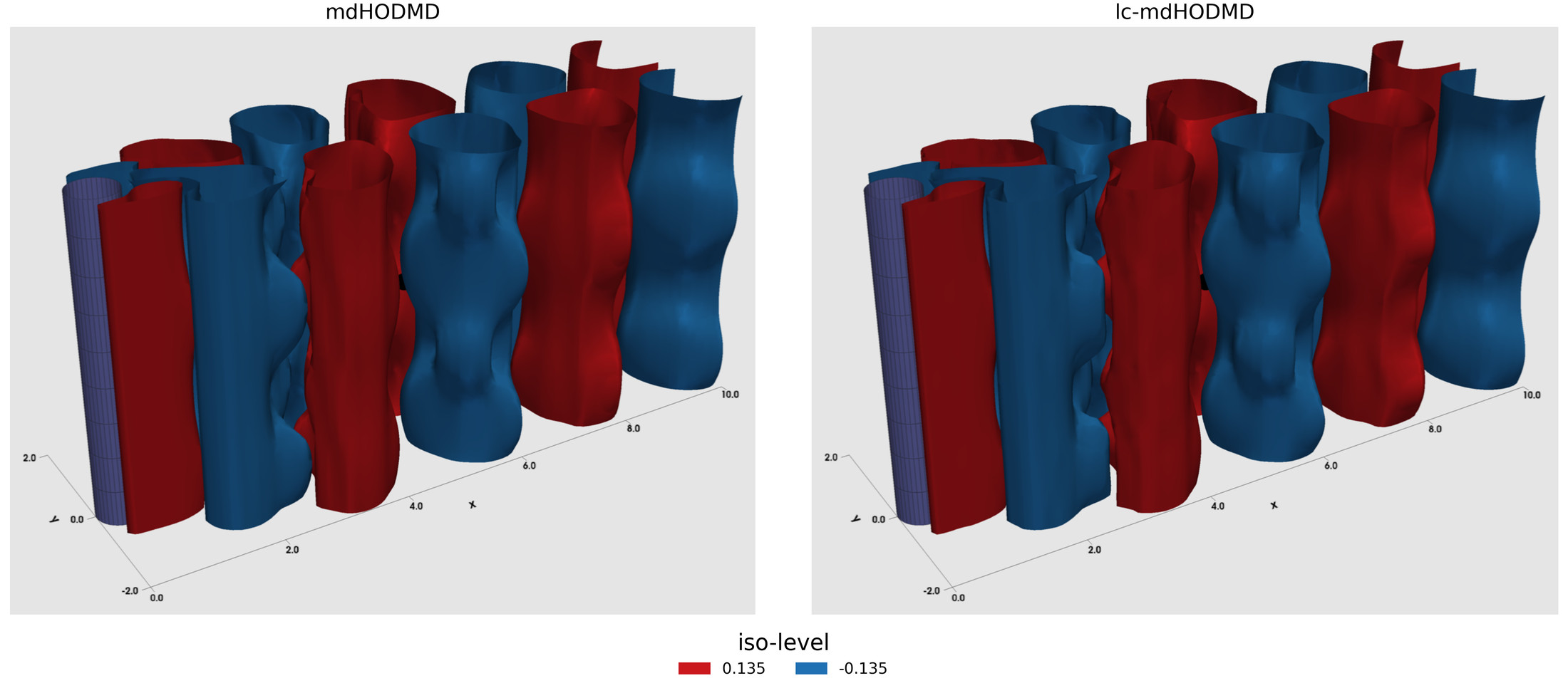}
    \caption{Tensor formulation: mdHODMD (left) and lc-mdHODMD (right).}
  \end{subfigure}
  \caption{Iso-surfaces of the streamwise velocity fluctuation $u' = \pm 0.135$ for the three-dimensional cylinder wake at the last snapshot. Red: positive, blue: negative. The cylinder is shown in purple.}
  \label{fig:iso_cyl_u}
\end{figure}

\begin{figure}[h!]
  \centering
  \begin{subfigure}{\linewidth}
    \centering
    \includegraphics[width=\linewidth]{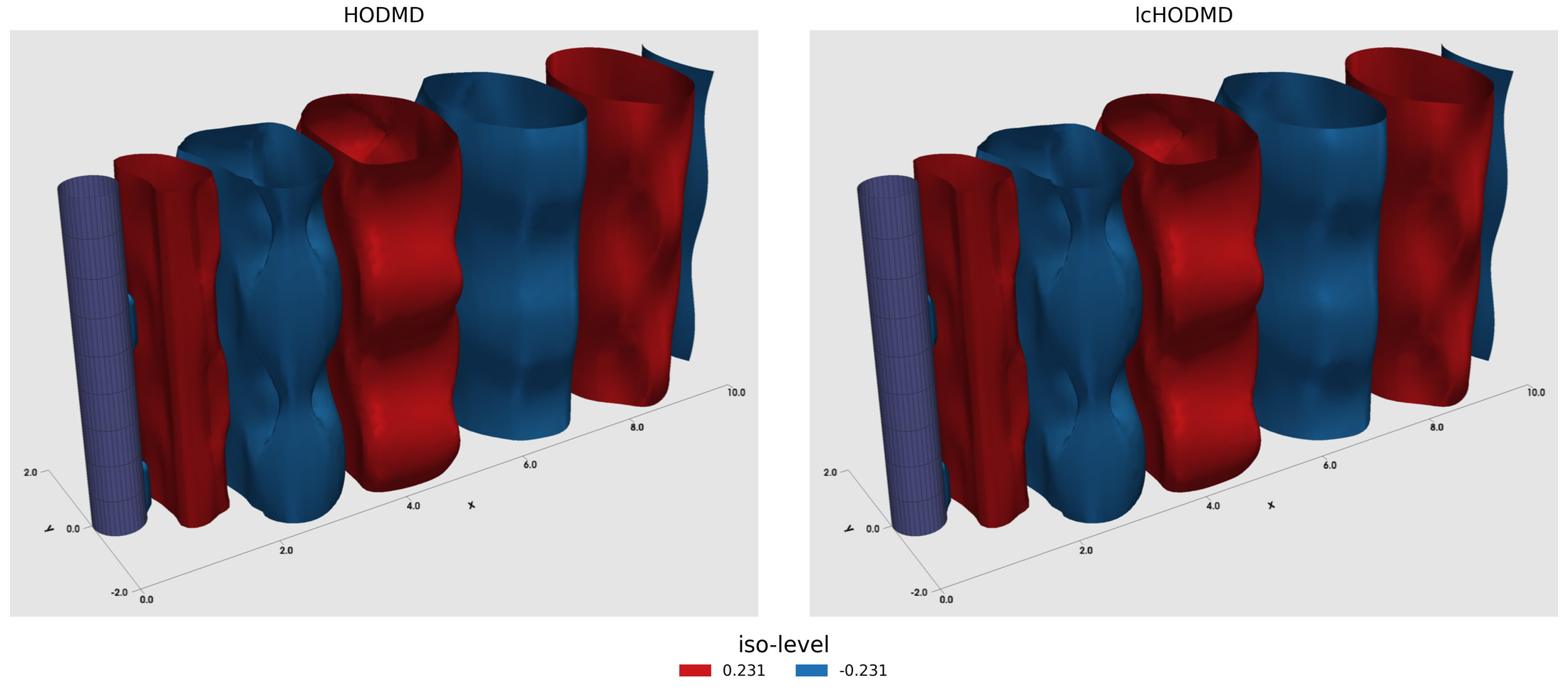}
    \caption{Matrix formulation: HODMD (left) and lcHODMD (right).}
  \end{subfigure}\\[4pt]
  \begin{subfigure}{\linewidth}
    \centering
    \includegraphics[width=\linewidth]{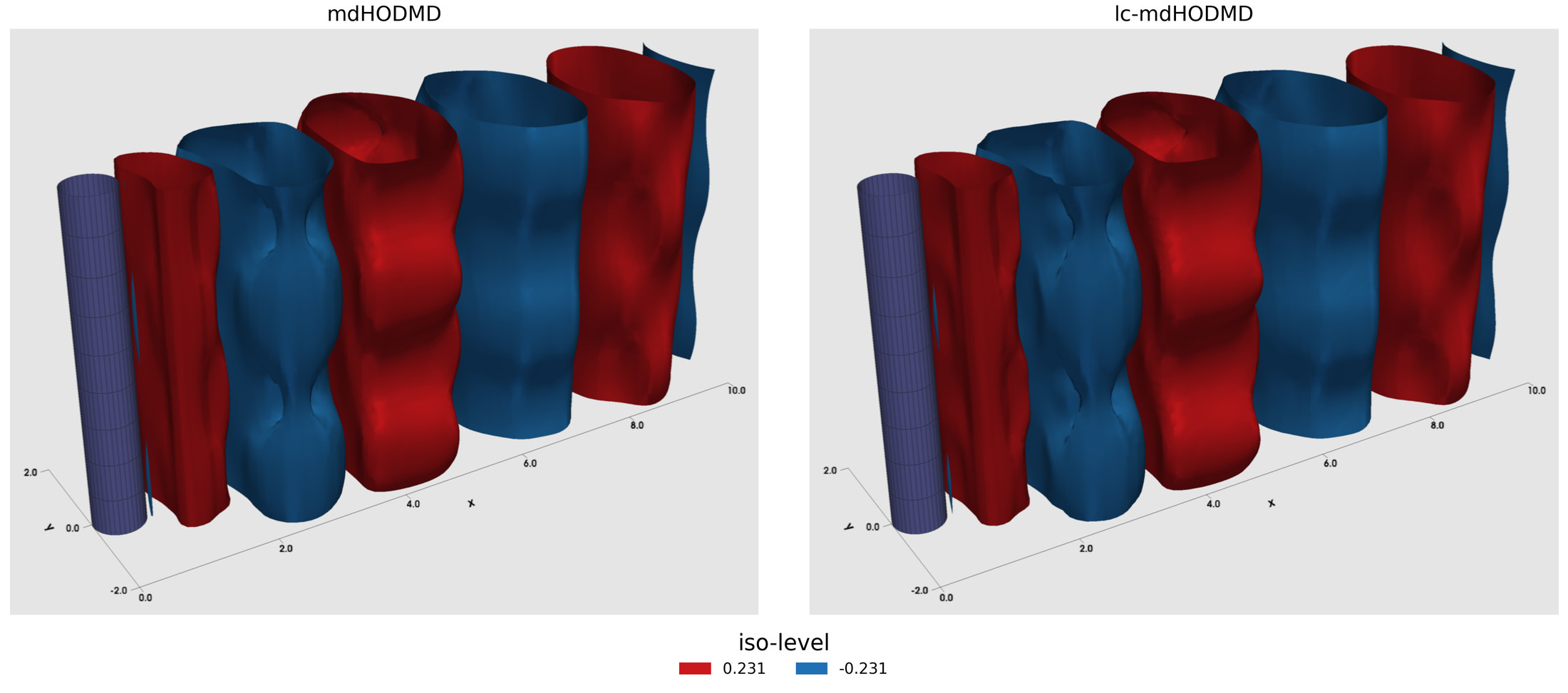}
    \caption{Tensor formulation: mdHODMD (left) and lc-mdHODMD (right).}
  \end{subfigure}
  \caption{Iso-surfaces of the normal velocity fluctuation $v' = \pm 0.231$ for the three-dimensional cylinder wake at the last snapshot. Same layout as Fig.~\ref{fig:iso_cyl_u}.}
  \label{fig:iso_cyl_v}
\end{figure}

\begin{figure}[h!]
  \centering
  \begin{subfigure}{\linewidth}
    \centering
    \includegraphics[width=\linewidth]{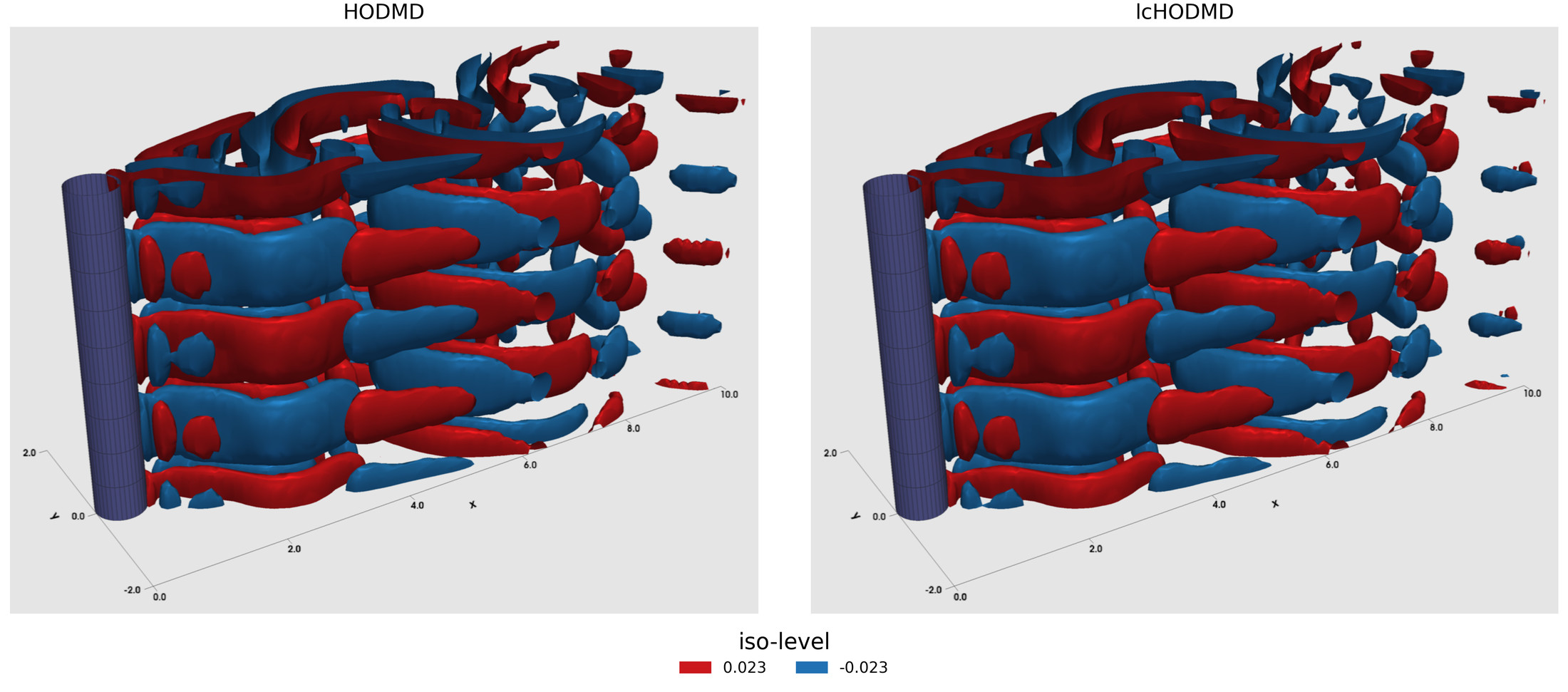}
    \caption{Matrix formulation: HODMD (left) and lcHODMD (right).}
  \end{subfigure}\\[4pt]
  \begin{subfigure}{\linewidth}
    \centering
    \includegraphics[width=\linewidth]{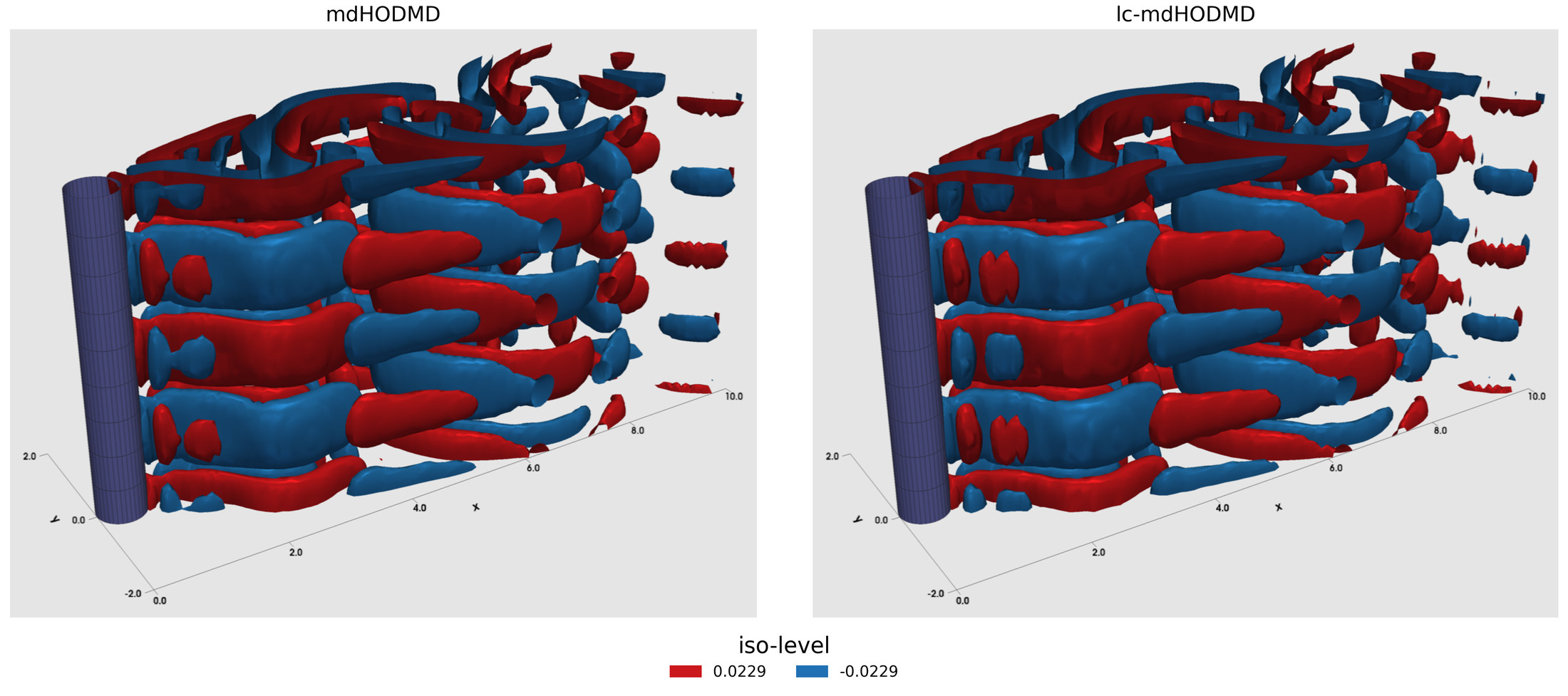}
    \caption{Tensor formulation: mdHODMD (left) and lc-mdHODMD (right).}
  \end{subfigure}
  \caption{Iso-surfaces of the spanwise velocity fluctuation $w' = \pm 0.023$ for the three-dimensional cylinder wake at the last snapshot. Same layout as Fig.~\ref{fig:iso_cyl_u}.}
  \label{fig:iso_cyl_w}
\end{figure}

For the cylinder wake (Figs.~\ref{fig:iso_cyl_u} to \ref{fig:iso_cyl_w}), the four methods give the same result. The streamwise ($u'$) and normal fluctuations ($v'$) form a row of vertical columns of alternating sign behind the cylinder. The spanwise fluctuation $w'$ is about ten times weaker than $u'$ and $v'$, and forms tubes aligned with the flow and stacked along the span. These are the spanwise structures that only start to grow late in the simulation. Both low-cost methods recover all three fields with the same shapes and positions as the full-data methods. They also capture the weak $w'$ structures. This agrees with the low errors of the cylinder case in Tables~\ref{tab:matrix} and~\ref{tab:tensor}.

\begin{figure}[h!]
  \centering
  \begin{subfigure}{\linewidth}
    \centering
    \includegraphics[width=\linewidth]{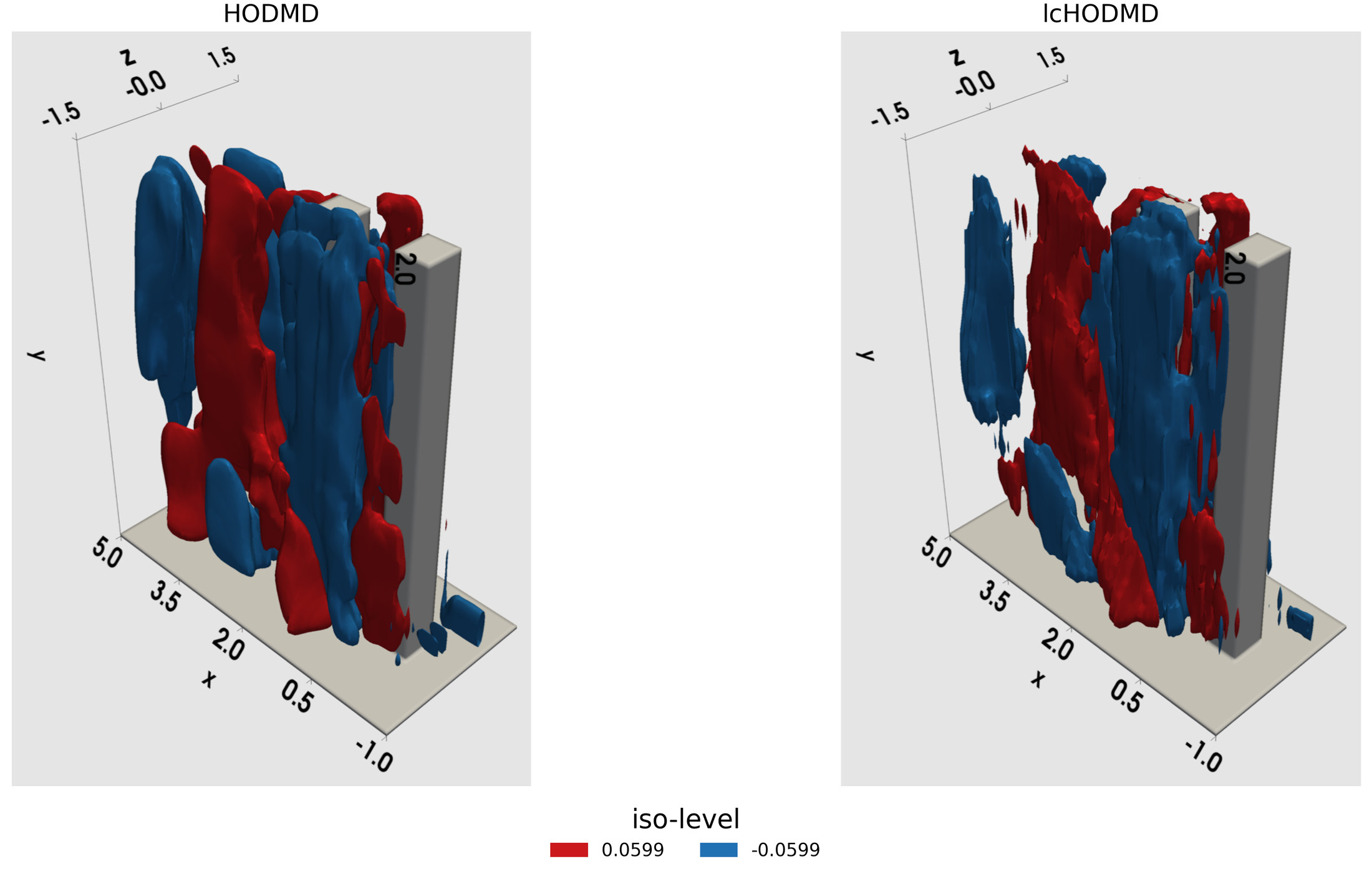}
    \caption{Matrix formulation: HODMD (left) and lcHODMD (right).}
  \end{subfigure}\\[4pt]
  \begin{subfigure}{\linewidth}
    \centering
    \includegraphics[width=\linewidth]{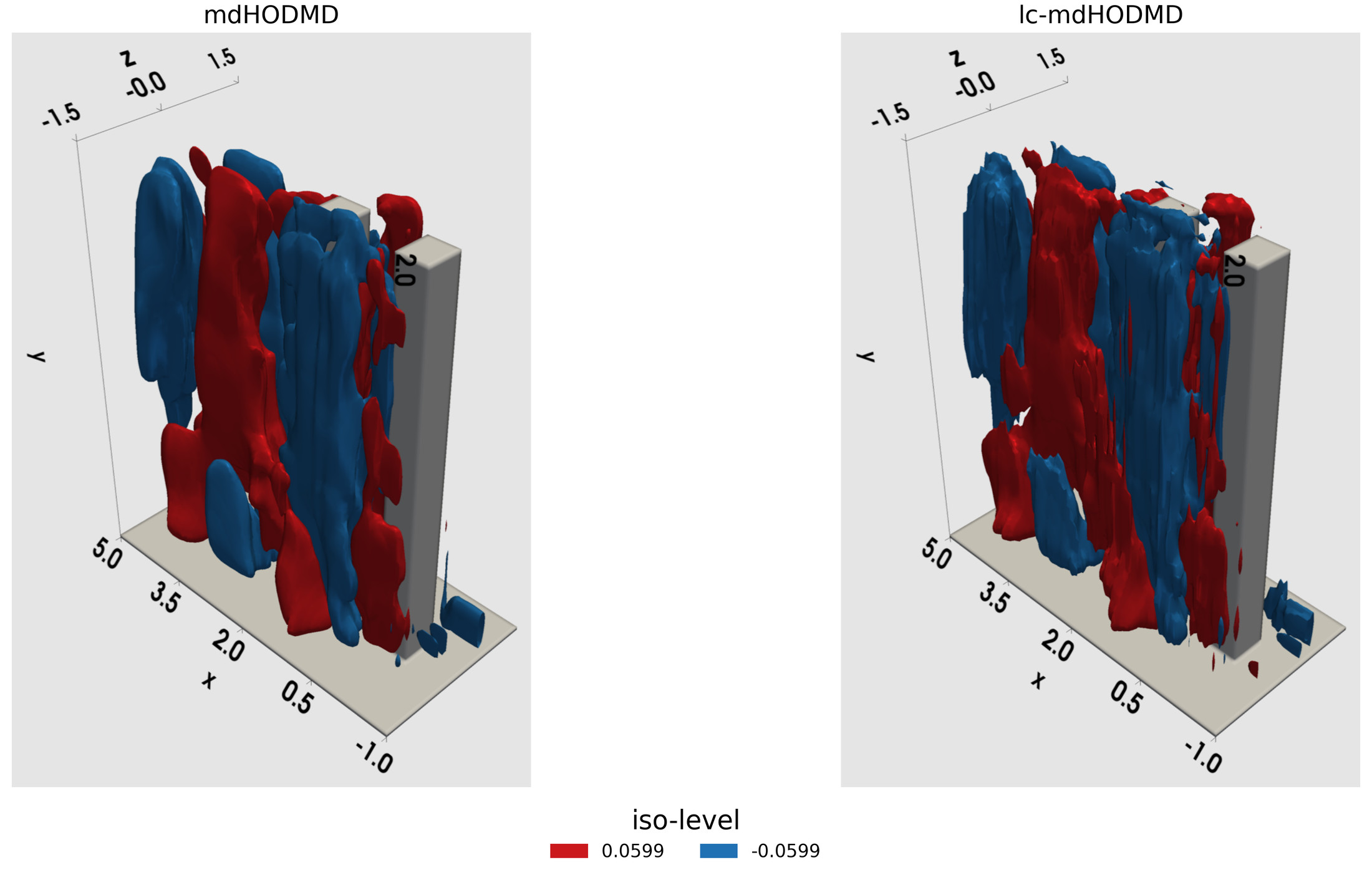}
    \caption{Tensor formulation: mdHODMD (left) and lc-mdHODMD (right).}
  \end{subfigure}
  \caption{Iso-surfaces of the streamwise velocity fluctuation $u' = \pm 0.0599$ for the two-building case at the last snapshot. Red: positive, blue: negative. The buildings are shown in grey. }
  \label{fig:iso_bld_u}
\end{figure}

\begin{figure}[h!]
  \centering
  \begin{subfigure}{\linewidth}
    \centering
    \includegraphics[width=\linewidth]{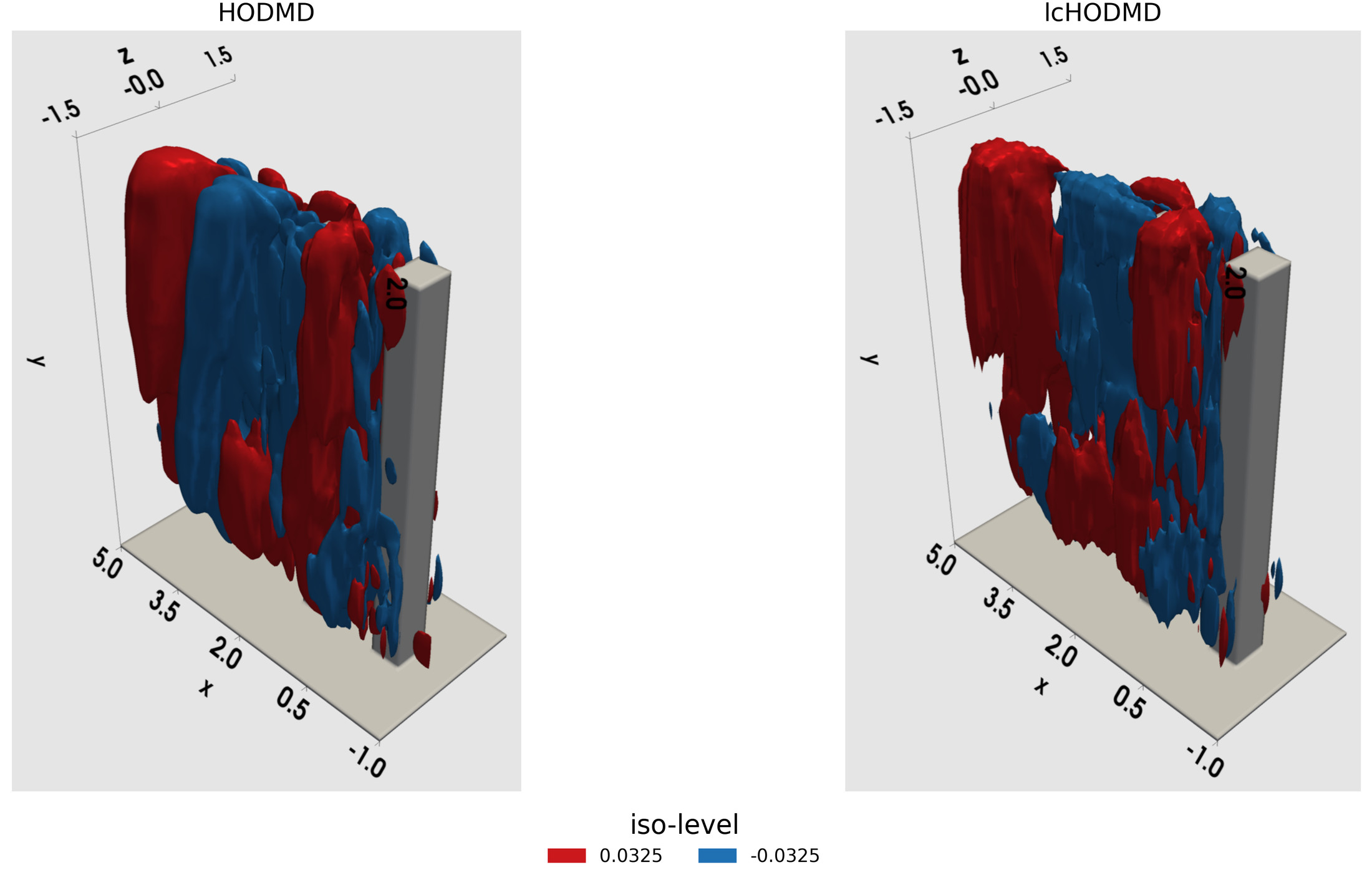}
    \caption{Matrix formulation: HODMD (left) and lcHODMD (right).}
  \end{subfigure}\\[4pt]
  \begin{subfigure}{\linewidth}
    \centering
    \includegraphics[width=\linewidth]{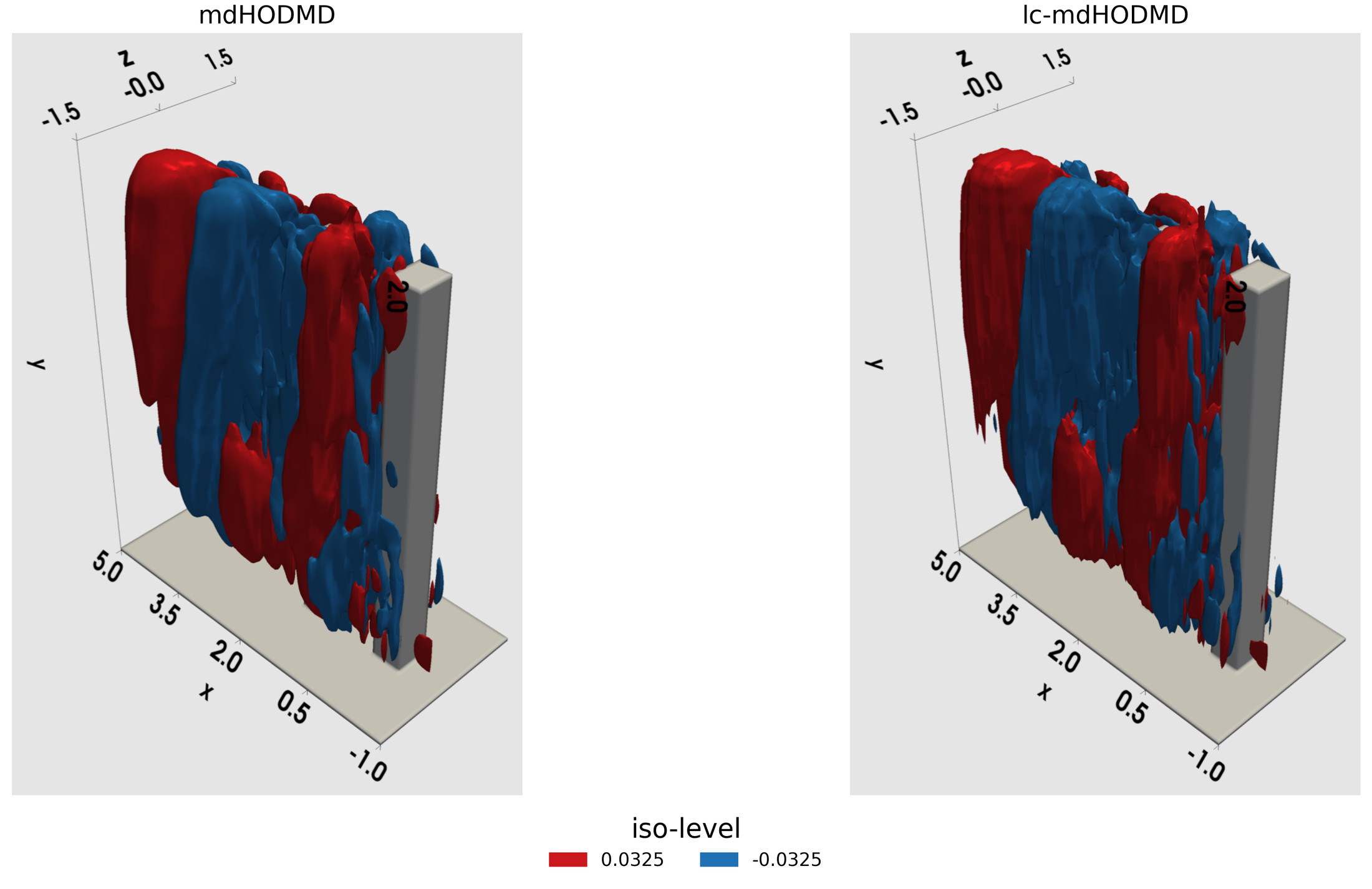}
    \caption{Tensor formulation: mdHODMD (left) and lc-mdHODMD (right).}
  \end{subfigure}
  \caption{Iso-surfaces of the normal velocity fluctuation $v' = \pm 0.0325$ for the two-building case at the last snapshot. Same layout as Fig.~\ref{fig:iso_bld_u}.}
  \label{fig:iso_bld_v}
\end{figure}

\begin{figure}[h!]
  \centering
  \begin{subfigure}{\linewidth}
    \centering
    \includegraphics[width=\linewidth]{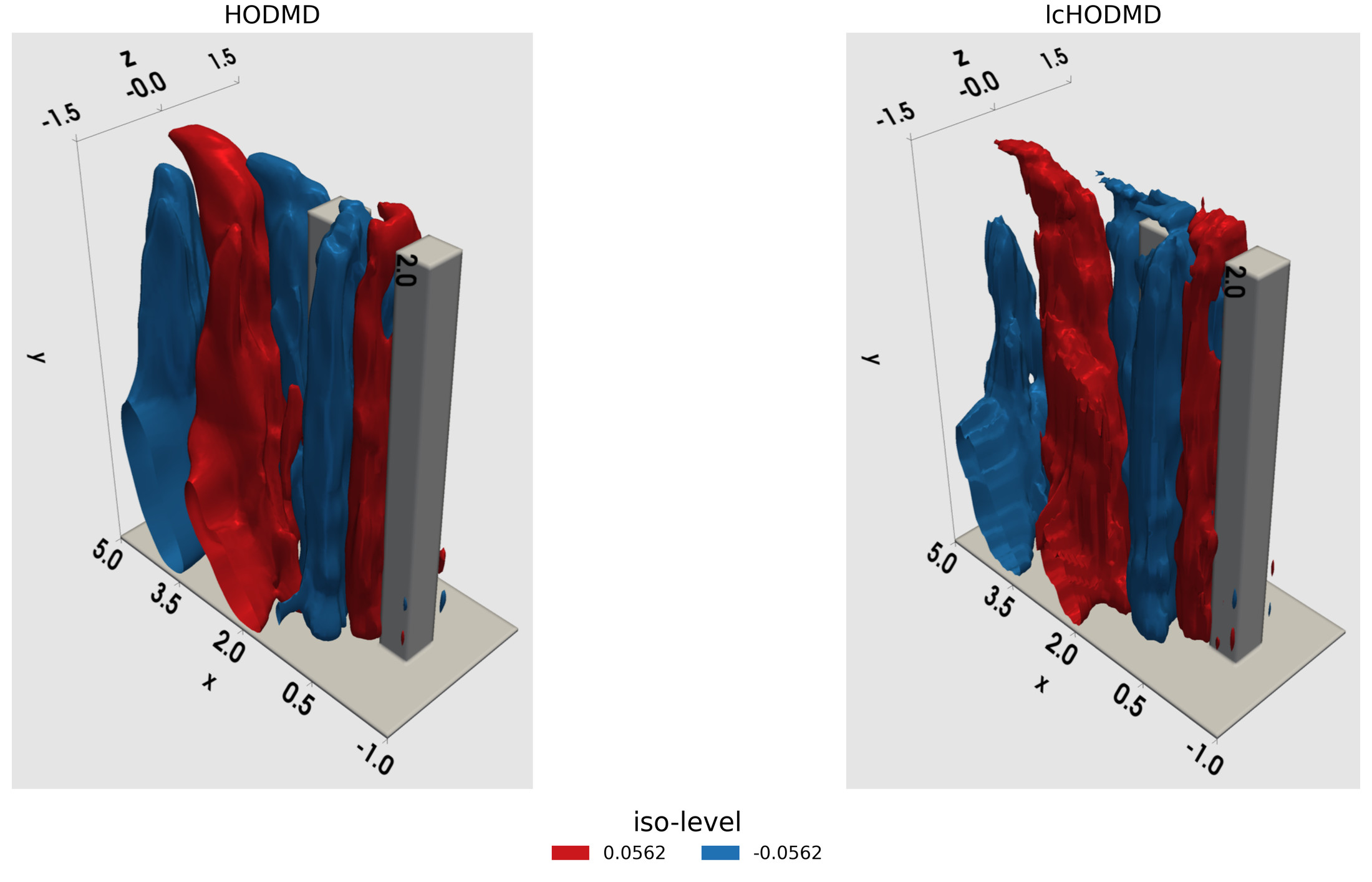}
    \caption{Matrix formulation: HODMD (left) and lcHODMD (right).}
  \end{subfigure}\\[4pt]
  \begin{subfigure}{\linewidth}
    \centering
    \includegraphics[width=\linewidth]{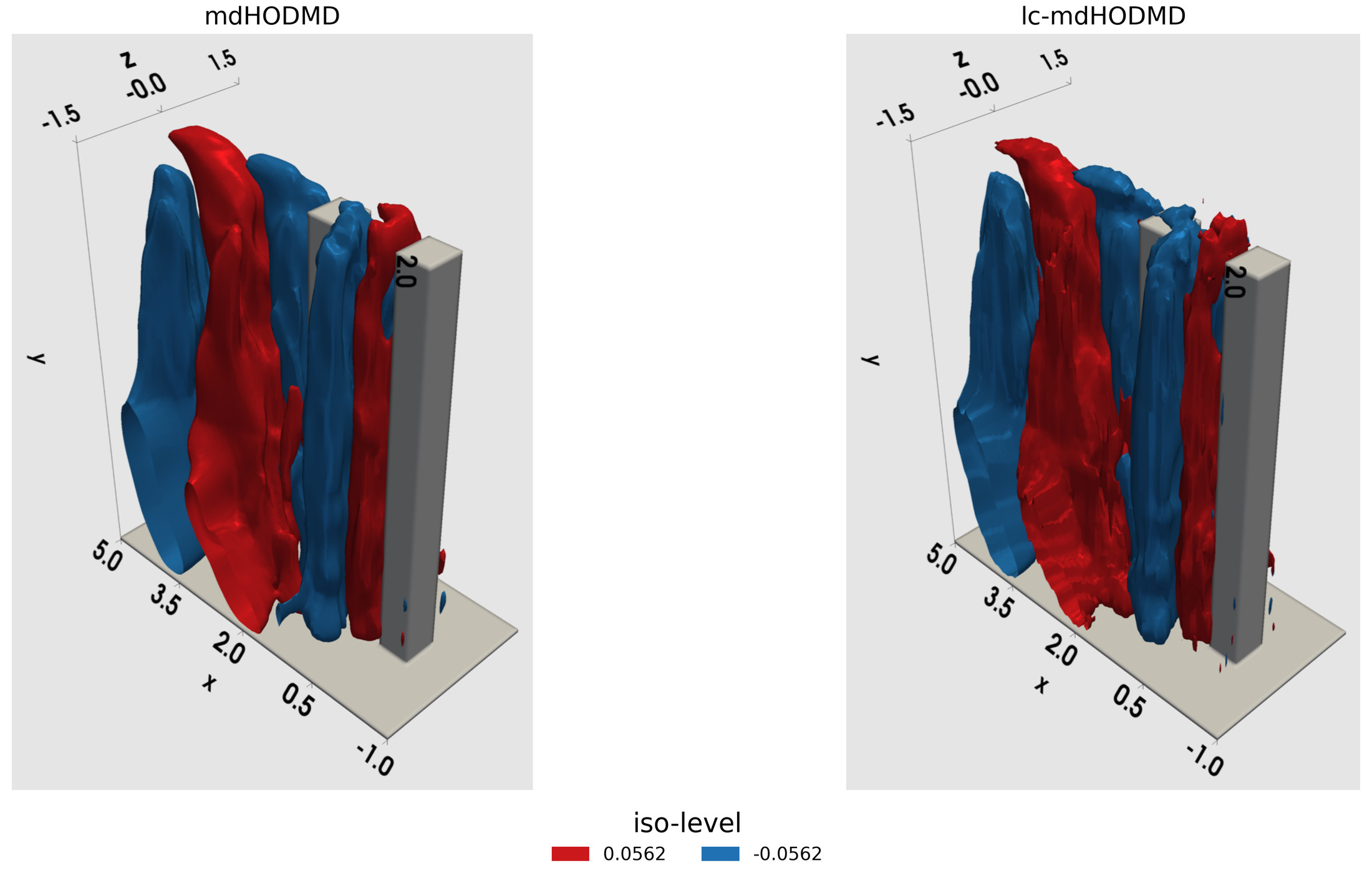}
    \caption{Tensor formulation: mdHODMD (left) and lc-mdHODMD (right).}
  \end{subfigure}
  \caption{Iso-surfaces of the spanwise velocity fluctuation $w' = \pm 0.0562$ for the two-building case at the last snapshot. Same layout as Fig.~\ref{fig:iso_bld_u}.}
  \label{fig:iso_bld_w}
\end{figure}

The two-building case is shown in Figs.~\ref{fig:iso_bld_u} to \ref{fig:iso_bld_w}, at the last snapshot. For the streamwise fluctuation $u'$ (Fig.~\ref{fig:iso_bld_u}), HODMD and mdHODMD show large positive and negative structures that alternate along $x$. Both low-cost methods place these structures in the same positions. lc-mdHODMD keeps them more complete than lcHODMD. The normal fluctuation $v'$ (Fig.~\ref{fig:iso_bld_v}) gives the same picture, where the large structures are recovered by both low-cost methods. The spanwise fluctuation $w'$ (Fig.~\ref{fig:iso_bld_w}) shows the clearest pattern, a row of vertical columns of alternating sign along the wake. All four methods recover these columns in the same order and with the same spacing. However, for all the three velocity components, parts of the iso-surfaces are missing or broken up for the reconstructions with lcHODMD. 

\subsubsection{Leading POD modes}

\begin{figure}[h!]
  \centering
  \includegraphics[width=0.85\linewidth]{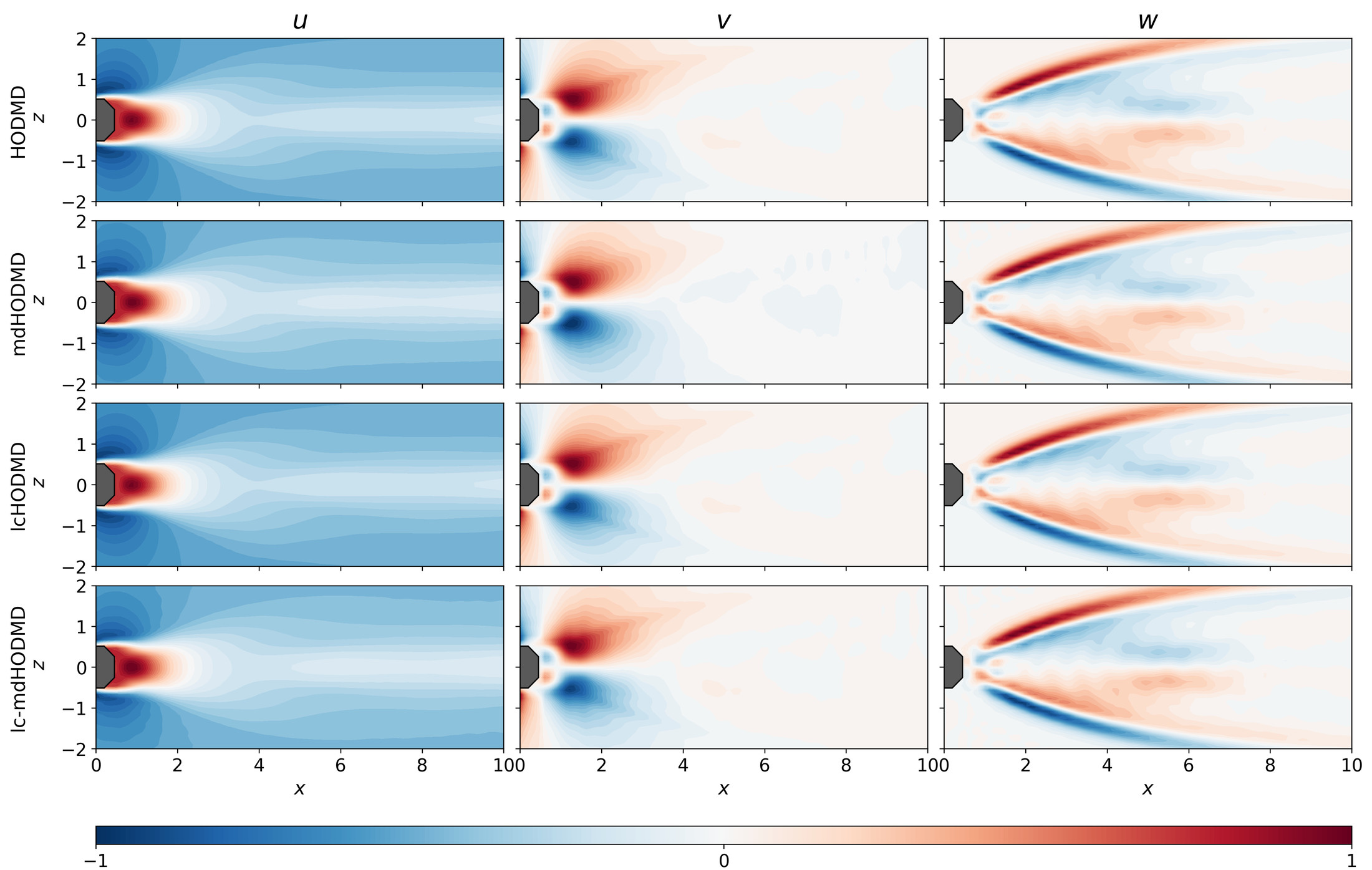}
  \caption{First POD mode of the reconstruction for the 3D cylinder wake. Rows, from top to bottom: HODMD, mdHODMD, lcHODMD, and lc-mdHODMD. Columns, from left to right: streamwise $u$, wall-normal $v$ and spanwise $w$.}
  \label{fig:pod_cyl}
\end{figure}

\begin{figure}[h!]
  \centering
  \includegraphics[width=0.85\linewidth]{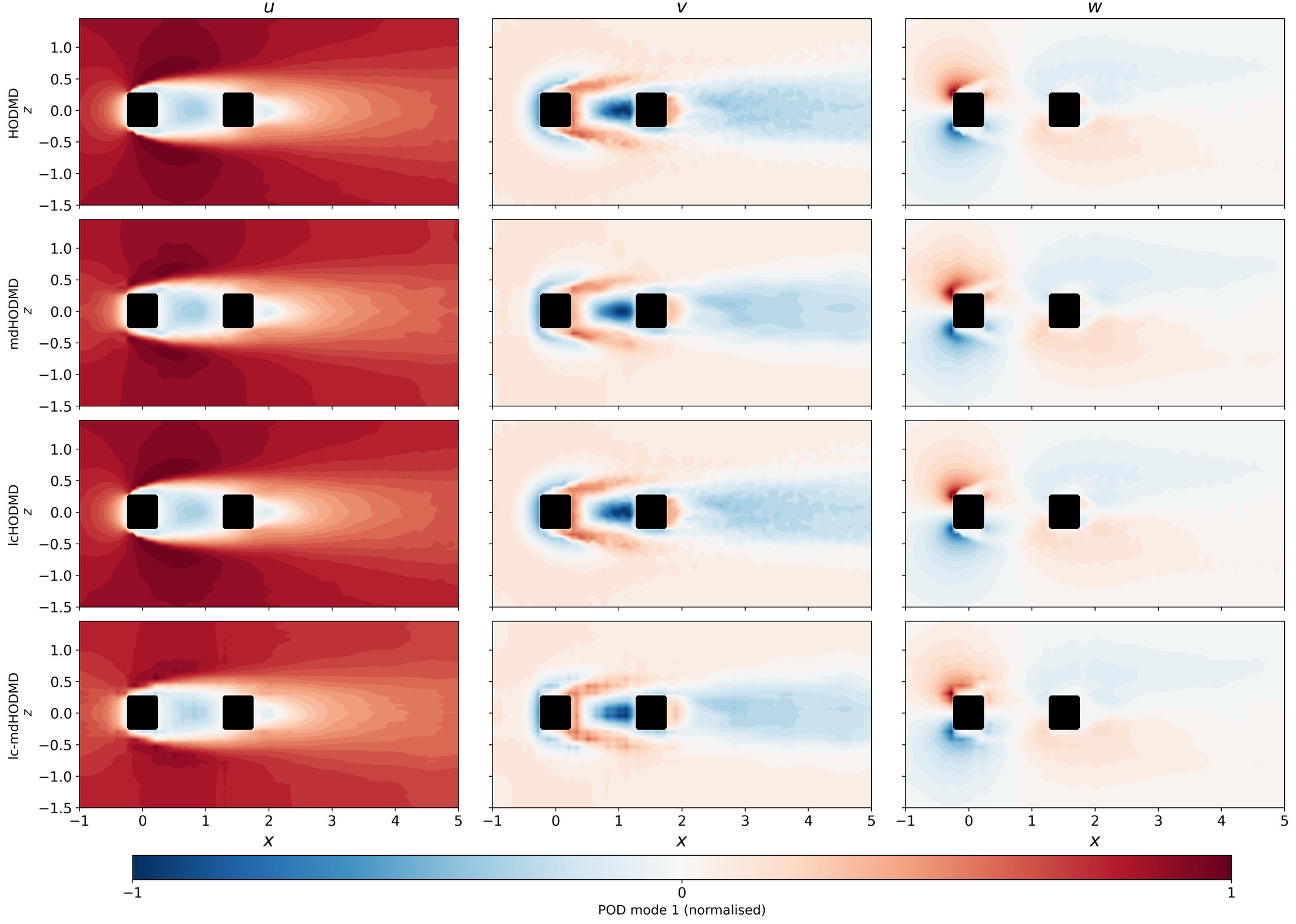}
  \caption{First POD mode of the reconstruction for the two-building case. Rows, from top to bottom: HODMD, mdHODMD, lcHODMD, and lc-mdHODMD. Columns, from left to right: streamwise $u$, wall-normal $v$ and spanwise $w$.}
  \label{fig:pod_bld}
\end{figure}

\begin{figure}[h!]
  \centering
  \includegraphics[width=0.85\linewidth]{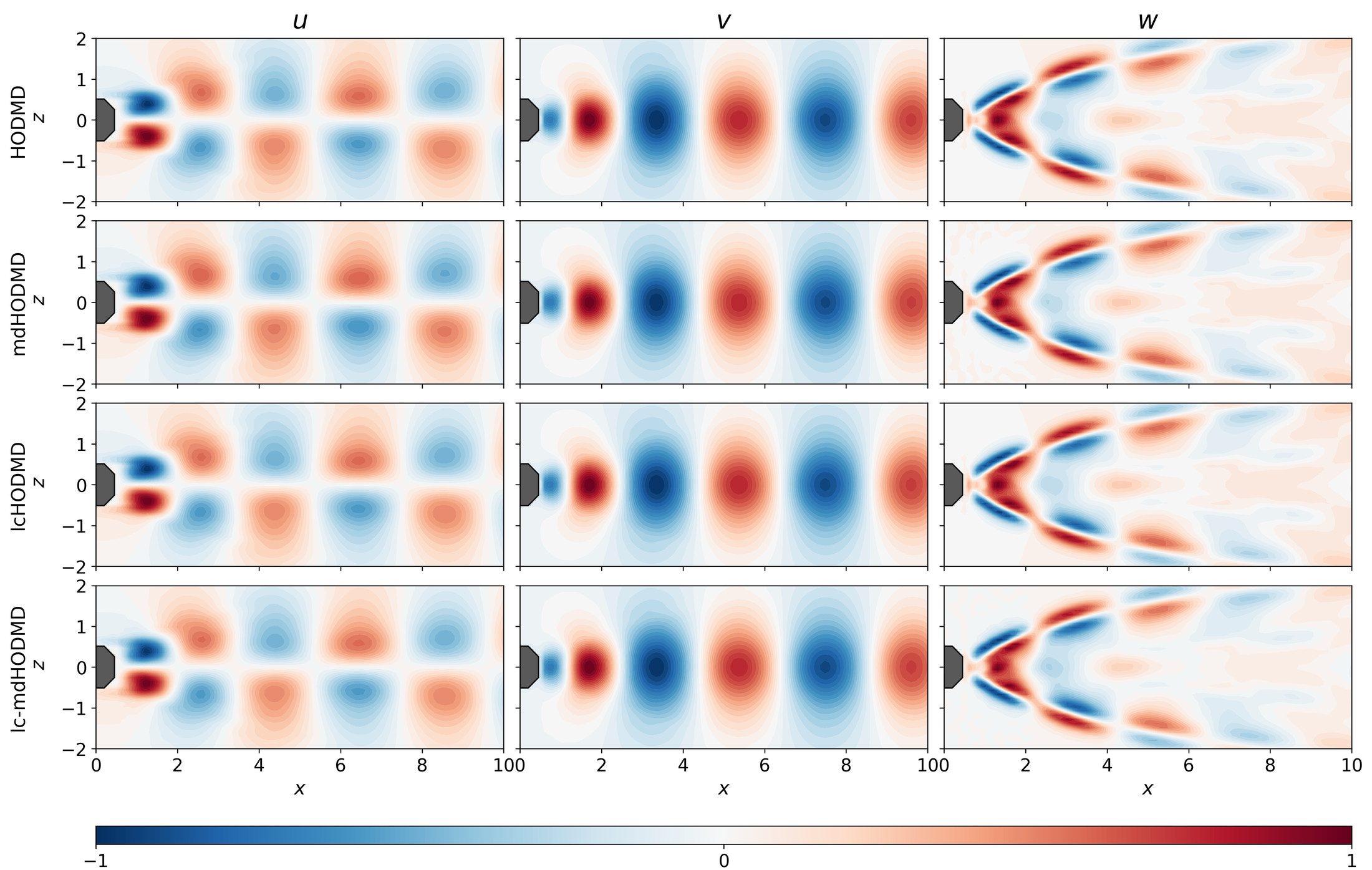}
  \caption{Second POD mode of the reconstruction for the 3D cylinder wake. Rows, from top to bottom: HODMD, mdHODMD, lcHODMD, and lc-mdHODMD. Columns, from left to right: streamwise $u$, wall-normal $v$ and spanwise $w$.}
  \label{fig:pod_cyl2}
\end{figure}

\begin{figure}[h!]
  \centering
  \includegraphics[width=0.85\linewidth]{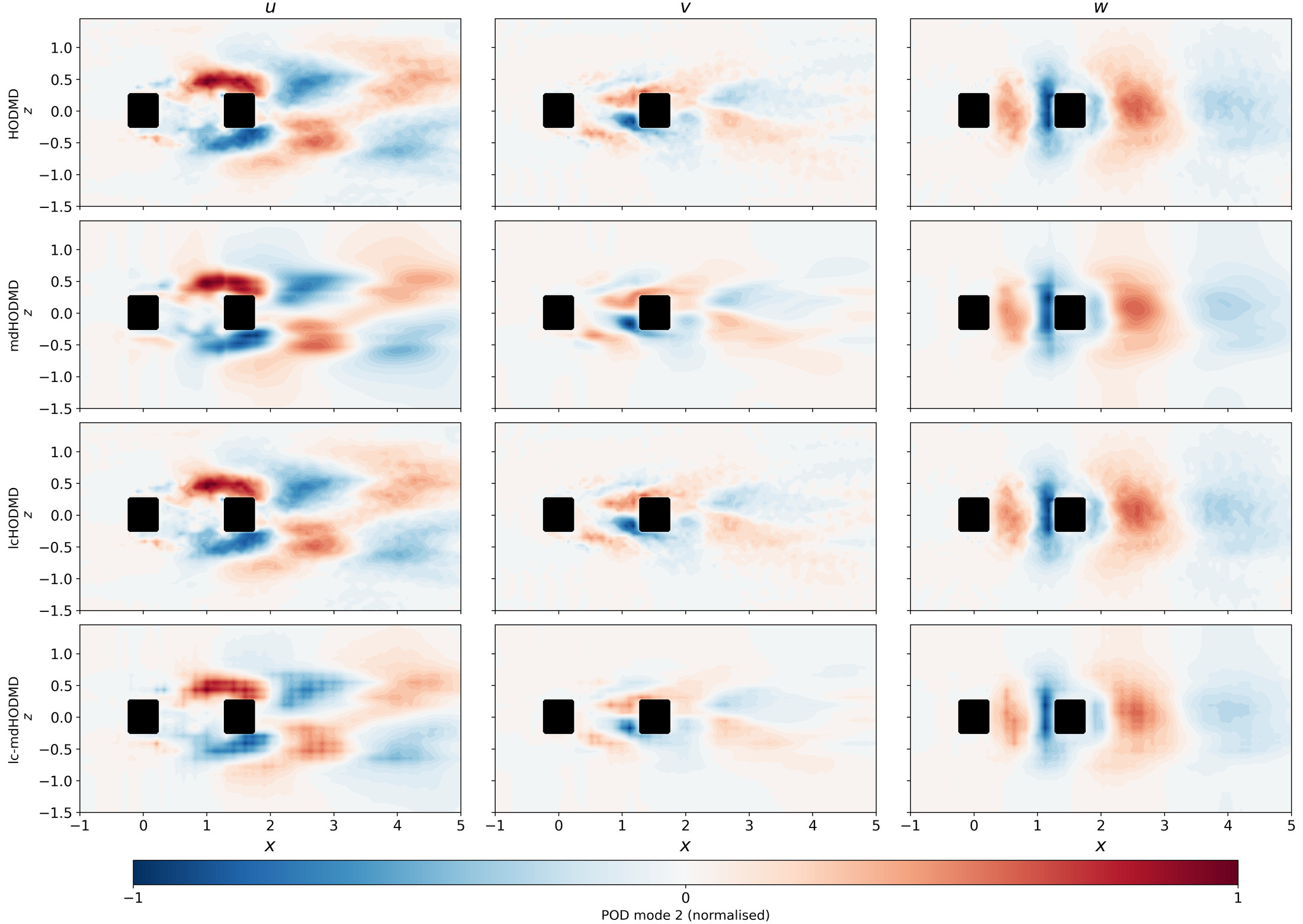}
  \caption{Second POD mode of the reconstruction for the two-building case. Rows, from top to bottom: HODMD, mdHODMD, lcHODMD, and lc-mdHODMD. Columns, from left to right: streamwise $u$, wall-normal $v$ and spanwise $w$.}
  \label{fig:pod_bld2}
\end{figure}

POD is used here as an extra diagnostic, and not as another reconstruction method. The question it answers is whether the four reconstructions preserve the dominant energetic spatial structures of the flow, which  RRMSE  does not show on its own. For each reconstructed field, the snapshots are arranged (Eq.~\eqref{eq:snapshot}) and the SVD is applied without removing the temporal mean, so the leading mode stays close to the mean flow, and the subsequent modes carry the fluctuations about it. Figures~\ref{fig:pod_cyl} to \ref{fig:pod_bld2} compare the two leading POD modes of the reconstructed fields for the two cases. The first mode carries most of the energy of the field and is close to the time-averaged flow. For the cylinder wake (Fig.~\ref{fig:pod_cyl}), all four rows show the same pattern. The sign of a POD mode is arbitrary, since the SVD fixes it only up to a common sign change of the spatial and temporal factors, so no claim is made about signs being reproduced. The modes are aligned to a common sign before plotting, and only the spatial structure is compared.

The two-building case (Fig.~\ref{fig:pod_bld}) behaves the same way for the matrix methods and for mdHODMD, while lc-mdHODMD carries a faint striping. The lobes remain in the right place, but small strips appear that the full-data mode does not have. The sensor planes along one axis are spaced more coarsely than along the others. The factor matrix lifted for that axis is built from fewer sampled planes than the rest and resolves that direction less smoothly. The second mode, shown in Figs.~\ref{fig:pod_cyl2} and \ref{fig:pod_bld2}, follows the same pattern, where the patterns are reproduced by all four methods. Given how few points the field is being rebuilt from, some imprint is unavoidable, and it stays well below the level of the structures being recovered.

\section{Conclusions}
\label{sec:conclusions}

This work introduced two low-cost forms of higher-order dynamic mode decomposition: a matrix-based version (lcHODMD), built on lcSVD, and a tensor-based version (lc-mdHODMD), built on lcHOSVD. Both compute the decomposition from a small set of sampled points and recover the full-resolution modes, amplitudes, and frequencies by projection, so the cost of standard HODMD is cut while its description of the flow dynamics is kept. The methods were tested on cases of different nature and complexities: a laminar three-dimensional cylinder wake and a turbulent flow through a two-building street. For both cases, the low-cost reconstructions stayed close to their full-data references, while working from only a small fraction of the domain. Both low-cost methods recovered the dominant frequencies of the full-data methods and the three-dimensional flow structures. The POD modes and the reconstructed snapshots were recovered accurately in every configuration, with the largest differences appearing only in the finest turbulent structures of the two-building wake, as expected when the field is rebuilt from so few points.

Both low-cost forms performed well, with clear differences between them. lcHODMD is the faster one, as its SVD reduction is applied once to a single small subsampled matrix. It reached speed-ups of about $21\times$ for the cylinder and $27\times$ for the two buildings, with an RRMSE of $1.02\%$ and $5.66\%$, respectively, with respect to its own full-data HODMD reconstruction. lc-mdHODMD is associated with more linear algebra, one decomposition per spatial direction plus the core projection, so its speed-up is smaller, between $1.5\times$ and $1.7\times$. Its error, measured against its own full-data mdHODMD reconstruction, is lower, at $0.92\%$ and $3.5\%$. The gain is small for both the cylinder and the two-building case. lc-mdHODMD also performed better in the other checks. Its DMD spectra are identical to those of mdHODMD, since both methods share the same temporal matrix. Whereas lcHODMD differs from HODMD in some of the modes of the two-building case. Its velocity signals at the tracer points lie on top of the full-data ones, and in the two-building case it keeps the three-dimensional structures behind the buildings more complete than lcHODMD. It also keeps the multi-way structure of the data and reaches a much higher parameter compression. The choice between the two should therefore be case-dependent. lcHODMD should be the choice when raw speed is the goal, and lc-mdHODMD when accuracy matters more or when the multi-dimensional structure has to be maintained, which is often the situation in real monitoring networks where the sensors are scattered.

In practice, sensors are seldom placed evenly in all directions. Access and cost often limit how many can be installed along one direction. This makes HOSVD preferable to SVD whenever the spatial directions behave differently, for instance when the noise level, the grid resolution or the amount of missing information is not the same in every direction. lcHODMD merges all directions into a single index and cannot distinguish between them, whereas lc-mdHODMD reduces each direction according to its own content. A sparse direction therefore affects only its own modes, as long as it still has at least as many sensor planes as modes kept. In the sweep of Tab.~\ref{tab:sweep_x}, the lc-mdHODMD error stays within a narrow band over the whole range of sensors tested. A wider sweep covering both methods is needed before we can say which to prefer as sampling becomes sparser. Since the aim of this study was to reduce the cost, the minimum number of sensors based on the chosen modes was used throughout.

The tensor form could also be extended to data assimilation. In the current method, the sensor values enter through the sensor-restricted unfoldings, and the full CFD fields are used to lift the resulting bases back to the whole domain. In other words, the method already combines point data with a full-field model. The same steps could be used if the restricted unfoldings were built from real measurements, or from measurements combined with the CFD values at the sensor locations. Since each direction keeps its own basis, the measured data and the model could then be weighted differently in each direction, which is not possible in the matrix form.

A couple of directions can be taken for future work. The first would be to place the low-cost HODMD framework inside data-assimilation and digital-twin settings for urban flow and air-quality forecasting, where the full field must be estimated from limited measurements. The second is to study optimal sensor-placement strategies for the tensor form and to use the low-cost modal representations as compact inputs for deep-learning models. Applications to larger multi-physics and environmental datasets will also be explored, along with developing the iterative versions of the low-cost models.

\section*{Conflicts of Interest} 
The authors declare no conflict of interest.


\section*{Code and Data Availability}
The code and data developed for this study are available at:  
\noindent\url{https://modelflows.github.io/modelflowsapp/}.
\section*{Acknowledgments}
The authors acknowledge the MODELAIR project that has received funding from the European Union’s Horizon Europe research and innovation programme under the Marie Sklodowska-Curie grant agreement No. 101072559. The results of this publication reflect only the author's view and do not necessarily reflect those of the European Union. The European Union cannot be held responsible for them. S.L.C. acknowledges the grant PID2023-147790OB-I00 funded by MCIU/AEI/10.13039 /501100011033 /FEDER, UE. The authors gratefully acknowledge the Universidad Politécnica de Madrid (www.upm.es) for providing computing resources on the Magerit Supercomputer.


\renewcommand\theequation{\Alph{section}\arabic{equation}} 
\counterwithin*{equation}{section} 
\renewcommand\thefigure{\Alph{section}\arabic{figure}} 
\counterwithin*{figure}{section} 
\renewcommand\thetable{\Alph{section}\arabic{table}} 
\counterwithin*{table}{section} 




\bibliography{jsbgf}

@article{ref_vinuesa2022,
  author  = {Vinuesa, R. and Brunton, S. L.},
  title   = {Enhancing computational fluid dynamics with machine learning},
  journal = {Nature Computational Science},
  volume  = {2}, number = {6}, pages = {358--366}, year = {2022},
  doi     = {10.1038/s43588-022-00264-7},
  note    = {\url{https://doi.org/10.1038/s43588-022-00264-7}}
}

@article{ref_brunton2020,
  author  = {Brunton, S. L. and Noack, B. R. and Koumoutsakos, P.},
  title   = {Machine learning for fluid mechanics},
  journal = {Annual Review of Fluid Mechanics},
  volume  = {52}, pages = {477--508}, year = {2020},
  doi     = {10.1146/annurev-fluid-010719-060214},
  note    = {\url{https://doi.org/10.1146/annurev-fluid-010719-060214}}
}

@article{ref_rowley2004,
  author  = {Rowley, C. W. and Colonius, T. and Murray, R. M.},
  title   = {Model reduction for compressible flows using {POD} and {Galerkin} projection},
  journal = {Physica D: Nonlinear Phenomena},
  volume  = {189}, number = {1--2}, pages = {115--129}, year = {2004},
  doi     = {10.1016/j.physd.2003.03.001},
  note    = {\url{https://doi.org/10.1016/j.physd.2003.03.001}}
}

@book{ref_holmes1996,
  author    = {Holmes, P. and Lumley, J. L. and Berkooz, G.},
  title     = {Turbulence, Coherent Structures, Dynamical Systems and Symmetry},
  publisher = {Cambridge University Press}, year = {1996},
  doi     = {10.1017/CBO9780511622700},
  note    = {\url{https://doi.org/10.1017/CBO9780511622700}}
}

@incollection{ref_lumley1967,
  author    = {Lumley, J. L.},
  title     = {The structure of inhomogeneous turbulent flows},
  booktitle = {Atmospheric Turbulence and Radio Wave Propagation},
  editor    = {Yaglom, A. M. and Tatarski, V. I.},
  pages     = {166--178}, publisher = {Nauka}, year = {1967},
  note    = {\url{https://cir.nii.ac.jp/crid/1573387449825294592}}
}

@incollection{ref_golub1971,
  author    = {Golub, G. H. and Reinsch, C.},
  title     = {Singular value decomposition and least squares solutions},
  booktitle = {Linear Algebra}, pages = {134--151},
  publisher = {Springer}, year = {1971},
  doi     = {10.1007/978-3-642-86940-2_10},
  note    = {\url{https://doi.org/10.1007/978-3-642-86940-2_10}}
}

@article{ref_sirovich1987,
  author  = {Sirovich, L.},
  title   = {Turbulence and the dynamics of coherent structures. {Parts} {I}--{III}},
  journal = {Quarterly of Applied Mathematics},
  volume  = {45}, number = {3}, pages = {561--590}, year = {1987},
  doi     = {10.1090/qam/910462},
  note    = {\url{https://doi.org/10.1090/qam/910462}, \url{https://doi.org/10.1090/qam/910463}, \url{https://doi.org/10.1090/qam/910464}}
}

@article{ref_berkooz1993,
  author  = {Berkooz, G. and Holmes, P. and Lumley, J. L.},
  title   = {The proper orthogonal decomposition in the analysis of turbulent flows},
  journal = {Annual Review of Fluid Mechanics},
  volume  = {25}, pages = {539--575}, year = {1993},
  doi     = {10.1146/annurev.fl.25.010193.002543},
  note    = {\url{https://doi.org/10.1146/annurev.fl.25.010193.002543}}
}

@article{ref_rowley2017,
  author  = {Rowley, C. W. and Dawson, S. T. M.},
  title   = {Model reduction for flow analysis and control},
  journal = {Annual Review of Fluid Mechanics},
  volume  = {49}, pages = {387--417}, year = {2017},
  doi     = {10.1146/annurev-fluid-010816-060042},
  note    = {\url{https://doi.org/10.1146/annurev-fluid-010816-060042}}
}

@article{ref_schmid2010,
  author  = {Schmid, P. J.},
  title   = {Dynamic mode decomposition of numerical and experimental data},
  journal = {Journal of Fluid Mechanics},
  volume  = {656}, pages = {5--28}, year = {2010},
  doi     = {10.1017/S0022112010001217},
  note    = {\url{https://doi.org/10.1017/S0022112010001217}}
}

@article{ref_tu2014,
  author  = {Tu, J. H. and Rowley, C. W. and Luchtenburg, D. M. and Brunton, S. L. and Kutz, J. N.},
  title   = {On dynamic mode decomposition: Theory and applications},
  journal = {Journal of Computational Dynamics},
  volume  = {1}, number = {2}, pages = {391--421}, year = {2014},
  doi     = {10.3934/jcd.2014.1.391},
  note    = {\url{https://doi.org/10.3934/jcd.2014.1.391}}
}

@article{ref_rowley2009,
  author  = {Rowley, C. W. and Mezi\'{c}, I. and Bagheri, S. and Schlatter, P. and Henningson, D. S.},
  title   = {Spectral analysis of nonlinear flows},
  journal = {Journal of Fluid Mechanics},
  volume  = {641}, pages = {115--127}, year = {2009},
  doi     = {10.1017/S0022112009992059},
  note    = {\url{https://doi.org/10.1017/S0022112009992059}}
}

@article{ref_leclainche2017hodmd,
  author  = {Le Clainche, S. and Vega, J. M.},
  title   = {Higher order dynamic mode decomposition},
  journal = {SIAM Journal on Applied Dynamical Systems},
  volume  = {16}, number = {2}, pages = {882--925}, year = {2017},
  doi     = {10.1137/15M1054924},
  note    = {\url{https://doi.org/10.1137/15M1054924}}
}

@article{ref_leclainche2017pof,
  author  = {Le Clainche, S. and Vega, J. M.},
  title   = {Higher order dynamic mode decomposition to identify and extrapolate flow patterns},
  journal = {Physics of Fluids},
  volume  = {29}, number = {8}, pages = {084102}, year = {2017},
  doi     = {10.1063/1.4997206},
  note    = {\url{https://doi.org/10.1063/1.4997206}}
}

@article{ref_leclainche2017jet,
  author  = {Le Clainche, S. and Vega, J. M. and Soria, J.},
  title   = {Higher order dynamic mode decomposition of noisy experimental data: The flow structure of a zero-net-mass-flux jet},
  journal = {Experimental Thermal and Fluid Science},
  volume  = {88}, pages = {336--353}, year = {2017},
  doi     = {10.1016/j.expthermflusci.2017.06.011},
  note    = {\url{https://doi.org/10.1016/j.expthermflusci.2017.06.011}}
}

@article{ref_corrochano2023,
  author  = {Corrochano, A. and D'Alessio, G. and Parente, A. and Le Clainche, S.},
  title   = {Higher order dynamic mode decomposition to model reacting flows},
  journal = {International Journal of Mechanical Sciences},
  volume  = {249}, pages = {108219}, year = {2023},
  doi     = {10.1016/j.ijmecsci.2023.108219},
  note    = {\url{https://doi.org/10.1016/j.ijmecsci.2023.108219}}
}

@article{ref_lazpita2022,
  author  = {Lazpita, E. and Mart\'{i}nez-S\'{a}nchez, \'{A}. and Corrochano, A. and Hoyas, S. and Le Clainche, S. and Vinuesa, R.},
  title   = {On the generation and destruction mechanisms of arch vortices in urban fluid flows},
  journal = {Physics of Fluids},
  volume  = {34}, number = {5}, pages = {051702}, year = {2022},
  doi     = {10.1063/5.0088305},
  note    = {\url{https://doi.org/10.1063/5.0088305}}
}

@article{ref_groun2022,
  author  = {Groun, N. and Villalba-Orero, M. and Lara-Pezzi, E. and Valero, E. and Garicano-Mena, J. and Le Clainche, S.},
  title   = {Higher order dynamic mode decomposition: From fluid dynamics to heart disease analysis},
  journal = {Computers in Biology and Medicine},
  volume  = {144}, pages = {105384}, year = {2022},
  doi     = {10.1016/j.compbiomed.2022.105384},
  note    = {\url{https://doi.org/10.1016/j.compbiomed.2022.105384}}
}

@book{ref_vega2020,
  author    = {Vega, J. M. and Le Clainche, S.},
  title     = {Higher Order Dynamic Mode Decomposition and Its Applications},
  publisher = {Academic Press}, year = {2020},
  doi     = {10.1016/C2019-0-00038-6},
  note    = {\url{https://doi.org/10.1016/C2019-0-00038-6}}
}

@article{ref_fukami2021,
  author  = {Fukami, K. and Fukagata, K. and Taira, K.},
  title   = {Machine-learning-based spatio-temporal super resolution reconstruction of turbulent flows},
  journal = {Journal of Fluid Mechanics},
  volume  = {909}, pages = {A9}, year = {2021},
  doi     = {10.1017/jfm.2020.948},
  note    = {\url{https://doi.org/10.1017/jfm.2020.948}}
}

@article{ref_erichson2020,
  author  = {Erichson, N. B. and Mathelin, L. and Yao, Z. and Brunton, S. L. and Mahoney, M. W. and Kutz, J. N.},
  title   = {Shallow neural networks for fluid flow reconstruction with limited sensors},
  journal = {Proceedings of the Royal Society A},
  volume  = {476}, number = {2238}, pages = {20200097}, year = {2020},
  doi     = {10.1098/rspa.2020.0097},
  note    = {\url{https://doi.org/10.1098/rspa.2020.0097}}
}

@article{ref_hetherington2025,
  author  = {Hetherington, A. and Le Clainche, S.},
  title   = {Low-cost singular value decomposition with optimal sensor placement},
  journal = {Physics of Fluids},
  volume  = {37}, number = {8}, year = {2025},
  doi     = {10.1063/5.0283590},
  note    = {\url{https://doi.org/10.1063/5.0283590}}
}

@article{ref_manohar2018,
  author  = {Manohar, K. and Brunton, B. W. and Kutz, J. N. and Brunton, S. L.},
  title   = {Data-driven sparse sensor placement for reconstruction: Demonstrating the benefits of exploiting known patterns},
  journal = {IEEE Control Systems Magazine},
  volume  = {38}, number = {3}, pages = {63--86}, year = {2018},
  doi     = {10.1109/MCS.2018.2810460},
  note    = {\url{https://doi.org/10.1109/MCS.2018.2810460}}
}

@article{ref_desilva2021,
  author  = {De Silva, B. M. and Manohar, K. and Clark, E. and Brunton, B. W. and Brunton, S. L. and Kutz, J. N.},
  title   = {{PySensors}: A {Python} package for sparse sensor placement},
  journal = {arXiv preprint arXiv:2102.13476}, year = {2021},
  doi     = {10.48550/arXiv.2102.13476},
  note    = {\url{https://doi.org/10.48550/arXiv.2102.13476}}
}

@article{ref_nav2026,
  author  = {Nav, F. M. and Snaiki, R. and Ding, F.},
  title   = {A hierarchical machine learning framework for real-time reconstruction of urban wind fields from sparse sensor networks},
  journal = {Building and Environment}, pages = {114875}, year = {2026},
  doi     = {10.1016/j.buildenv.2026.114875},
  note    = {\url{https://doi.org/10.1016/j.buildenv.2026.114875}}
}

@article{ref_vishwasrao2025,
  author  = {Vishwasrao, A. and Gutha, S. B. C. and Cremades, A. and Wijk, K. and Patil, A. and Gorl\'{e}, C. and McKeon, B. J. and Azizpour, H. and Vinuesa, R.},
  title   = {Diff-{SPORT}: Diffusion-based sensor placement optimization and reconstruction of turbulent flows in urban environments},
  journal = {arXiv preprint arXiv:2506.00214}, year = {2025},
  doi     = {10.48550/arXiv.2506.00214},
  note    = {\url{https://doi.org/10.48550/arXiv.2506.00214}}
}

@article{ref_pillai2025,
  author  = {Pillai, P. and Hetherington, A. I. and Saavedra, L. and Le Clainche, S.},
  title   = {A low-cost singular value decomposition-based data assimilation technique for analysis of heterogeneous combustion data},
  journal = {Physics of Fluids},
  volume  = {37}, number = {8}, year = {2025},
  doi     = {10.1063/5.0279612},
  note    = {\url{https://doi.org/10.1063/5.0279612}}
}

@article{ref_jeanney2025,
  author  = {Jeanney, P. and Hetherington, A. and Ahmed, S. E. and Lanceta, D. and Saiz, S. and Perez, J. M. and Le Clainche, S.},
  title   = {Ensemble {Kalman} filter for data assimilation coupled with low-resolution computations techniques applied in fluid dynamics},
  journal = {arXiv preprint arXiv:2507.00539}, year = {2025},
  doi     = {10.48550/arXiv.2507.00539},
  note    = {\url{https://doi.org/10.48550/arXiv.2507.00539}}
}

@article{ref_sengupta2026,
  author  = {Sengupta, A. and Jeanney, P. and Vinuesa, R. and P\'{e}rez, J. M. and Le Clainche, S.},
  title   = {Low-cost high-order singular value decomposition for tensor-based reconstruction from sparse sensor measurements: Urban flow and air-quality applications},
  journal = {arXiv preprint arXiv:2606.24989}, year = {2026},
  eprint  = {2606.24989},
  archivePrefix = {arXiv},
  doi     = {10.48550/arXiv.2606.24989},
  note    = {\url{https://doi.org/10.48550/arXiv.2606.24989}}
}

@article{ref_liu2023,
  author  = {Liu, Y. and Liu, C.-H. and Brasseur, G. P. and Chao, C. Y. H.},
  title   = {Proper orthogonal decomposition of large-eddy simulation data over real urban morphology},
  journal = {Sustainable Cities and Society},
  volume  = {89}, pages = {104324}, year = {2023},
  doi     = {10.1016/j.scs.2022.104324},
  note    = {\url{https://doi.org/10.1016/j.scs.2022.104324}}
}

@article{ref_xiao2019,
  author  = {Xiao, D. and Heaney, C. E. and Mottet, L. and Fang, F. and Lin, W. and Navon, I. M. and Guo, Y. and Matar, O. K. and Robins, A. G. and Pain, C. C.},
  title   = {A reduced order model for turbulent flows in the urban environment using machine learning},
  journal = {Building and Environment},
  volume  = {148}, pages = {323--337}, year = {2019},
  doi     = {10.1016/j.buildenv.2018.10.035},
  note    = {\url{https://doi.org/10.1016/j.buildenv.2018.10.035}}
}

@article{ref_choi2012,
  author  = {Choi, H. and Moin, P.},
  title   = {Grid-point requirements for large eddy simulation: {Chapman}'s estimates revisited},
  journal = {Physics of Fluids},
  volume  = {24}, number = {1}, pages = {011702}, year = {2012},
  doi     = {10.1063/1.3676783},
  note    = {\url{https://doi.org/10.1063/1.3676783}}
}

@article{ref_blocken2015,
  author  = {Blocken, B.},
  title   = {Computational fluid dynamics for urban physics: Importance, scales, possibilities, limitations and ten tips and tricks towards accurate and reliable simulations},
  journal = {Building and Environment},
  volume  = {91}, pages = {219--245}, year = {2015},
  doi     = {10.1016/j.buildenv.2015.02.015},
  note    = {\url{https://doi.org/10.1016/j.buildenv.2015.02.015}}
}

@article{ref_delathauwer2000,
  author  = {De Lathauwer, L. and De Moor, B. and Vandewalle, J.},
  title   = {A multilinear singular value decomposition},
  journal = {SIAM Journal on Matrix Analysis and Applications},
  volume  = {21}, number = {4}, pages = {1253--1278}, year = {2000},
  doi     = {10.1137/S0895479896305696},
  note    = {\url{https://doi.org/10.1137/S0895479896305696}}
}

@article{ref_modelflows,
  author  = {Hetherington, A. and Corrochano, A. and Abad\'{i}a-Heredia, R. and Lazpita, E. and Mu\~{n}oz, E. and D\'{i}az, P. and Maiora, E. and L\'{o}pez-Mart\'{i}n, M. and Le Clainche, S.},
  title   = {{ModelFLOWs-app}: Data-driven post-processing and reduced order modelling tools},
  journal = {Computer Physics Communications},
  volume  = {301}, pages = {109217}, year = {2024},
  doi     = {10.1016/j.cpc.2024.109217},
  note    = {\url{https://doi.org/10.1016/j.cpc.2024.109217}}
}

@article{martinezsanchez2023,
  author  = {Mart\'inez-S\'anchez, \'A. and Lazpita, E. and Corrochano, A. and Le Clainche, S. and Hoyas, S. and Vinuesa, R.},
  title   = {Data-driven assessment of arch vortices in simplified urban flows},
  journal = {International Journal of Heat and Fluid Flow},
  volume  = {100}, pages = {109101}, year = {2023},
  doi     = {10.1016/j.ijheatfluidflow.2022.109101},
  note    = {\url{https://doi.org/10.1016/j.ijheatfluidflow.2022.109101}}
}

@article{le2018spatio,
  author  = {Le Clainche, S. and P\'erez, J. M. and Vega, J. M.},
  title   = {Spatio-temporal flow structures in the three-dimensional wake of a circular cylinder},
  journal = {Fluid Dynamics Research},
  volume  = {50}, number = {5}, pages = {051406}, year = {2018},
  doi     = {10.1088/1873-7005/aab2f1},
  note    = {\url{https://doi.org/10.1088/1873-7005/aab2f1}}
}

@article{sengupta2026hybrid,
  author  = {Sengupta, A. and Abad\'{i}a-Heredia, R. and P\'{e}rez, J. M. and Le Clainche, S.},
  title   = {Flow field predictions using hybrid autoregressive reduced-order models: A critical assessment},
  journal = {Physics of Fluids},
  volume  = {38}, number = {7}, pages = {078106}, year = {2026},
  doi     = {10.1063/5.0318083},
  note    = {\url{https://doi.org/10.1063/5.0318083}}
}

@article{parente2013principal,
  title={Principal component analysis of turbulent combustion data: Data pre-processing and manifold sensitivity},
  author={Parente, Alessandro and Sutherland, James C},
  journal={Combustion and flame},
  volume={160},
  number={2},
  pages={340--350},
  year={2013},
  publisher={Elsevier},
  doi     = {10.1016/j.combustflame.2012.09.016},
  note    = {\url{https://doi.org/10.1016/j.combustflame.2012.09.016}}
}

@article{van2006centering,
  title={Centering, scaling and transformations: improving the biological},
  author={van den Berg, RA and Hoefsloot, HCJ and Westerhuis, JA and Smilde, AK and others},
  year={2006},
  publisher={Citeseer},
  doi     = {10.1186/1471-2164-7-142},
  note    = {\url{https://doi.org/10.1186/1471-2164-7-142}}
}

@misc{modelflows_db,
  author       = {{ModelFLOWs}},
  title        = {{ModelFLOWs-app}: Databases},
  year         = {2023},
  howpublished = {\url{https://modelflows.github.io/modelflowsapp/databases}},
  note         = {Accessed: 2026-12-06}
}

@misc{nek5000,
  author       = {Fischer, P. F. and Lottes, J. W. and Kerkemeier, S. G.},
  title        = {nek5000 Web page},
  howpublished = {\url{http://nek5000.mcs.anl.gov}},
  year         = {2008}
}
\end{document}